\documentclass{article}

\usepackage[preprint]{neurips_2026}
\usepackage[utf8]{inputenc}
\usepackage[T1]{fontenc}
\usepackage{hyperref}
\usepackage{url}
\usepackage{booktabs}
\usepackage{amsfonts}
\usepackage{nicefrac}
\usepackage{microtype}
\usepackage{xcolor}
\usepackage{amsmath}
\usepackage{amssymb}
\usepackage{amsthm}
\usepackage{graphicx}
\IfFileExists{fontawesome5.sty}
  {\usepackage{fontawesome5}\newcommand{\githubicon}{\faGithub}}
  {\newcommand{\githubicon}{\texttt{</>}}}
\usepackage{doi}

\newtheorem{theorem}{Theorem}
\newtheorem{lemma}[theorem]{Lemma}
\newtheorem{proposition}[theorem]{Proposition}
\newtheorem{corollary}[theorem]{Corollary}

\theoremstyle{definition}
\newtheorem{definition}[theorem]{Definition}
\theoremstyle{remark}

\newcommand{\cells}{\mathrm{cells}}
\newcommand{\D}{\mathrm{D}}
\newcommand{\Rp}{\mathrm{ripple}}
\newcommand{\Deq}{D_{\mathrm{eq}}}
\newcommand{\Dmin}{D_{\min}}
\newcommand{\Dmax}{D_{\max}}
\newcommand{\Drip}{D_{\mathrm{ripple}}}
\newcommand{\emin}{e_{\min}}
\newcommand{\Cmax}{C_{\max}}
\newcommand{\sexact}{s}
\newcommand{\sbudget}{s_{\le}}
\newcommand{\defm}{\mathrm{def}}
\newcommand{\last}{\operatorname{last}}

\newcommand{\codeurl}{https://github.com/sarmnv/real-prefix-fronts}
\definecolor{linkamber}{HTML}{D97706}
\newcommand{\reslink}[3]{%
  \href{#3}{\textcolor{black}{#1}\,\textcolor{linkamber}{\textbf{#2}}}}
\newcommand{\resourcelinks}{%
  \begingroup
  \centering\small
  \vspace{-17pt}\par
  \reslink{\githubicon}{Code}{\codeurl}
  \par\vspace{6pt}
  \endgroup}

\title{Zonal Decomposition and Polynomial-Time Algorithms for
Size--Delay Fronts of Prefix Networks with Real Arrival Times}

\author{%
  Sergei Romanov \\
  Intelligent Devices Institute \\
  Saint Petersburg Electrotechnical University "LETI" \\
  \texttt{saromanov@etu.ru}
  \And
  Dmitrii Kaplun \\
  Intelligent Devices Institute \\
  Saint Petersburg Electrotechnical University "LETI" \\
  China University of Mining and Technology \\
  \texttt{dikaplun@etu.ru}
}

\hypersetup{
  pdftitle={Zonal Decomposition and Polynomial-Time Algorithms for Size--Delay Fronts of Prefix Networks with Real Arrival Times},
  pdfsubject={Computer-Aided Design of Integrated Circuits and Systems},
  pdfauthor={Sergei Romanov, Dmitrii Kaplun},
  pdfkeywords={Parallel prefix circuits, prefix networks, nonuniform arrival times, real-valued arrival times, size--delay tradeoffs, zero-deficiency networks},
}

\begin{document}
\maketitle

\resourcelinks

\begin{abstract}
Designing parallel prefix circuits with nonuniform input arrival times
requires trading off circuit size against delay. We study exact-delay
and budget fronts, which give minimum circuit size at an achievable
delay and under a delay bound, respectively. We decompose the delay
spectrum into a deficiency band, an equality interval, and a strict
tail, and develop specialized algorithms for each zone. 
For fixed or logarithmic arrival-time span, and under an explicit
exactness premise for the integer dynamic program, this zonal approach
yields polynomial-time computation of the complete exact-delay and
budget fronts for integer profiles and of the complete budget front
for real profiles. The algorithms also recover
optimal attaining networks, allowing the computed fronts to be used directly
for prefix-network synthesis.
\end{abstract}

\section{Introduction}

Parallel prefix networks form the basis of fast adders
and, more generally, prefix computation over associative
operators~\cite{sklansky1960,koggestone1973,brentkung1982}. The main
characteristics of a network are its size, defined as the total number of
computational nodes, and its depth, defined as the number of levels of such
nodes on a critical path. Depth, however, captures timing only when all
inputs arrive simultaneously. In practice, adder inputs often arrive at
different times. For example, partial products arrive at the final adder of
a multiplier at different times, and signals traversing logic cones of
different depths likewise have different arrival times. In these settings,
the relevant timing metric is the network delay, which depends on the input
arrival profile, rather than the network depth.

Existing synthesis methods for prefix networks with nonuniform arrivals
typically assume integer arrival times or address selected delay
constraints~\cite{lindac2024,roy2014journal}. However, arrival times induced by
preceding combinational paths need not align with the unit delay of a
prefix node, making real-valued arrival profiles a natural model. Rounding
changes the optimization problem rather than merely simplifying the input.
A network optimized for a rounded profile may be suboptimal for the
original profile, and its actual delay may differ from the predicted value.
These effects motivate optimization methods that preserve the original
real-valued timing constraints, either by direct computation or by
reductions that preserve the relevant feasible networks. 

Timing constraints may change as the surrounding datapath is refined, and
different design points may require different trade-offs between size and
delay. A network optimized for a single target therefore provides only
limited information. For a fixed real arrival profile, the exact-delay
front gives the minimum network size at every achievable delay. The budget
front instead gives the minimum size among networks whose delay does not
exceed a specified bound $D$, making it natural for constraint-driven
design. These fronts are not interchangeable because a network optimized
for the bound $D$ may have actual delay strictly below $D$. 
Consequently, budget optimization alone does not, in general, establish
exact-delay feasibility or recover the exact-delay front. For synthesis,
these numerical values must also be accompanied by networks that attain
them. Computing a front value and constructing such a network are related
but distinct tasks. General algorithms for computing both fronts
for arbitrary real profiles were presented in~\cite{DAC1}. They combine
verifiable certificates with complete fallback search, which can require
exponential time in the worst case. However, they do not describe the
internal structure of the fronts or identify regions where specialized
methods can replace the general search. 

The generalized Snir bound for real arrival profiles~\cite{DAC2}
relates network size and delay and defines a natural equality class.
It does not by itself describe the achievable delays within this class
or the minimum sizes outside it. Nor does it identify which front
computations require general search. The problem addressed here is
therefore to describe the front structure induced by this bound and to
develop exact specialized algorithms for the resulting regions,
including their attaining networks.

Our main contributions are as follows.

\begin{itemize}
    \item \textbf{Zonal structure for nonuniform real profiles.} We
    generalize the classical equality--deficiency decomposition known for
    uniform profiles to nonuniform real arrival profiles. We identify a
    deficiency band, an equality interval, and a strict tail, and establish
    relations between their boundary delays.

    \item \textbf{Boundary of the equality zone.} We characterize the
    networks that determine the lower boundary of the equality zone and
    propose a polynomial-time algorithm that computes this boundary
    exactly and recovers an attaining network, without invoking the
    general exponential-time search over networks.

    \item \textbf{Fronts in the equality zone.} We prove that the delays of
    the equality class form a unit-spaced lattice between its lower and
    upper boundaries. At the lattice points, we obtain an explicit formula
    for the exact-delay front. We also give a complete description of the
    budget front over the entire equality interval and show how to recover
    the corresponding optimal networks.

    \item \textbf{Deficiency band.} We establish a weak monotonicity
    property of the exact-delay front for general real arrival profiles.

    \item \textbf{Strict tail.} For integer arrival profiles, we derive
    an explicit formula for the strict tail and propose an algorithm
    that evaluates it in $O(N^3)$ time using $O(N^2)$ working space.
    For general real profiles, we prove a tree characterization of the
    exact-delay front and give dynamic programs that evaluate one tail
    delay in $O(N^4)$ time and all tail candidates in $O(N^5)$ time,
    using $O(N^3)$ memory and recovering optimal networks.

    \item \textbf{Polynomial computation at bounded arrival span.}
    We give an exact reduction of a real budget query to an integer
    budget query that preserves all feasible networks and their sizes.
    Under an explicit exactness premise for the integer dynamic
    program on nonuniform profiles~\cite{lindac2024}, we prove that complete integer
    exact-delay and budget fronts, together with optimal networks, are
    computable in polynomial time for fixed arrival-time span and
    uniformly for logarithmic span. For real profiles, the same
    guarantee holds for the complete budget front and its optimal
    networks. The reduction does not extend to real exact-delay
    optimization.
    
\end{itemize}

\section{Preliminaries}
\label{sec:preliminaries}

\subsection{Prefix Networks}

A prefix network of width $N\ge2$ computes all prefixes
$x_{0,i}=x_0\circ\dots\circ x_i$, $i=0,\dots,N-1$, for an associative
operation $\circ$. The inputs $x_i$ are indexed by $0,\dots,N-1$, where
index $0$ corresponds to the least significant input and $N-1$ to the
most significant one. The nodes of the network are $\circ$-operators.
Each node computes the associative composition over an interval of
input positions. Classical prefix networks include the Sklansky,
Kogge--Stone, and Brent--Kung constructions
\cite{sklansky1960,koggestone1973,brentkung1982}.

A prefix network can be represented by the set of computed intervals,
encoded by a lower-triangular binary matrix $M$ of size $N\times N$
\cite{zimmermann1998}. The entry $M_{xy}$, where
$0\le y\le x\le N-1$, corresponds to the interval $[y,x]$. It equals
$1$ if and only if the network computes
\[
x_{y,x}=x_y\circ\dots\circ x_x.
\]
In this case, the cell $(x,y)$ is called \emph{active}, written as
$(x,y)\in M$. In graph terms, an active cell $(x,y)$ is a node that
computes the prefix over $[y,x]$. Its incoming edges connect it to the
two cells corresponding to a partition of this interval.

The inputs of the network correspond to singleton intervals and hence
to the diagonal cells $(x,x)$. The outputs are the cells $(x,0)$ in
column zero. Inputs and outputs are always active. The remaining cells,
namely $(x,y)$ with $1\le y<x$, are called \emph{internal}. They
determine the network topology.

The active positions in row $x$ form an ordered list of
\emph{sources}
\[
S(x)=(0=y_0<y_1<\dots<y_k=x).
\]
A cell $(x,y)$ with $y<x$ reads two signals corresponding to a
partition of $[y,x]$. Let $z=\last(x,y)$ be the next source after $y$
in row $x$. Then
\[
[y,x]=[y,z-1]\sqcup[z,x].
\]
The right part is computed by the cell $(x,z)$, and the left part by
the cell $(z-1,y)$. If $z=y+1$, the left part is the singleton
interval $\{y\}$, computed by the diagonal cell $(y,y)$. Since a node
can read only computed signals, for any two consecutive sources $u<z$
in row $x$, the cell $(z-1,u)$ must be active whenever $z-1>u$. This
cell is called the \emph{companion} of the cell $(x,u)$ with source
$u$.

A lower-triangular matrix $M$ with an active diagonal and an active
zero column represents a \emph{valid network} if, for every active
cell $(x,y)$ with $1\le y<x$, either $\last(x,y)-1=y$ or the cell
$(\last(x,y)-1,y)$ is active.

\begin{figure}[t!]
    \centering
    \includegraphics[width=\linewidth]{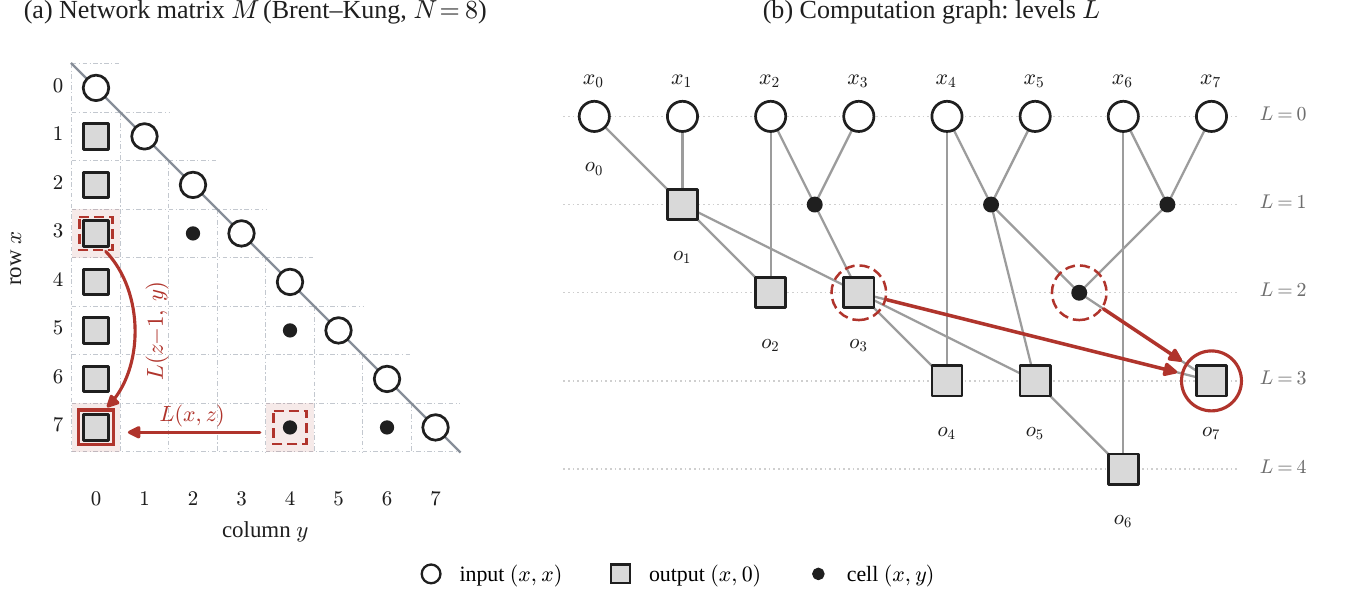}
    \caption{Interval representation of a Brent--Kung prefix network.}
    \label{fig:prefixnet}
\end{figure}

The size $\cells(M)$ is the number of active cells below the diagonal.
Since the zero column is active, $\cells(M)\ge N-1$.
Figure~\ref{fig:prefixnet} shows the interval representation of a
Brent--Kung network.

\subsection{Arrival Times and Delay}
\label{subsec:arrival-delay}

The input arrival times are specified by a \emph{profile}
$a=(a_0,\dots,a_{N-1})\in\mathbb{R}_{\ge0}^N$, where input $x$ becomes
available at time $a_x$. The \emph{arrival-time span} of a profile is
$R(a):=\max_i a_i-\min_i a_i$.

We use the unit-delay model, in which every computational cell adds
one unit of delay regardless of the input through which the critical
signal arrives. The \emph{level} $L(x,y)$ of an active cell $(x,y)$ is
the time at which its signal becomes available. The levels satisfy
\begin{equation}
L(x,x)=a_x,\qquad
L(x,y)=1+\max\{L(x,z),L(z-1,y)\},
\label{eq:levels}
\end{equation}
where $z=\last(x,y)$.

Equivalently, the level of an active cell $u=(x,y)$ can be expressed
through paths from the diagonal:
\begin{equation}
L(u)=\max_{y\le t\le x}\bigl(a_t+\ell_t(u)\bigr),
\label{eq:pathform}
\end{equation}
where $\ell_t(u)$ is the maximum number of edges in a path from the
diagonal cell $(t,t)$ to $u$, with each successive cell reading the
signal produced by the preceding one.

The level of output $x$ is denoted by $o_x=L(x,0)$. The overall network
delay is
\begin{equation}
\D(M,a)=\max_{0\le x<N}o_x.
\label{eq:network-delay}
\end{equation}

The computation of output $x$ can be expanded into an ordered full
binary tree $T_x(M)$. If $d_T(t)$ denotes the depth of leaf $t$ in a
tree $T$, the root delay of the tree is
\[
D_T(a)=\max_t(a_t+d_T(t)).
\]
Consequently,
\[
o_x=D_{T_x(M)}(a),\qquad
\D(M,a)=\max_{0\le x<N}D_{T_x(M)}(a).
\]

If $a\le a'$ componentwise, then $\D(M,a)\le\D(M,a')$. Adding a common
constant to all arrival times shifts all levels by the same constant:
\begin{equation}
\D(M,a+K\mathbf1)=\D(M,a)+K.
\label{eq:additive-shift}
\end{equation}
Multiplicative scaling does not provide an analogous reduction,
because it scales the arrival times but not the unit cell delay.

\subsection{Ripple Network}
\label{subsec:ripple}

The ripple network $\Rp$ computes the prefixes sequentially and
contains exactly $N-1$ cells. For every $x>0$, its output $x$ combines
input $x$ with output $x-1$.

Let $\ell[x]$ denote the \emph{ripple level} of output $x$, that is,
the time at which the ripple network produces the prefix over
$0,\dots,x$. These levels satisfy
\begin{equation}
\ell[0]=a_0,\qquad
\ell[x]=1+\max\{a_x,\ell[x-1]\}.
\label{eq:ripple-recurrence}
\end{equation}
The ripple delay is
\begin{equation}
\Drip(a)=\ell[N-1]=N-1+e_{\min}(a),
\label{eq:ripple-delay}
\end{equation}
where
\begin{equation}
e_{\min}(a)=
\max\left\{
a_0,\ \max_{1\le v<N}(a_v-v+1)
\right\}.
\label{eq:emin}
\end{equation}
We call $e_{\min}(a)$ the \emph{excess} of the profile. The identity
$e_{\min}(a)=\D_{\Rp}(a)-(N-1)$ measures the additional ripple delay
relative to the zero arrival profile.

The ripple network has the minimum possible size. It also provides one
of the boundaries of the zonal structure introduced below.

\subsection{Achievable Delays}
\label{subsec:delays}

The \emph{delay spectrum} of a profile $a$ is the set
\[
\mathcal D(a):=
\{\D(M,a):M\text{ is a valid network of width }N\}.
\]
It is finite and nonempty, since there are finitely many valid matrices
$M$ of a fixed width.

The following lattice property of the delay spectrum is used
throughout the paper~\cite{DAC1}.

\begin{lemma}[Candidate delay lattices]
\label{lem:delay-lattice}
For every profile $a$,
\begin{equation}
\mathcal D(a)\subseteq\widehat{\mathcal D}(a):=
\{a_v+r:0\le v<N,\ 0\le r<N,\ r\in\mathbb Z\}.
\label{eq:delay-candidates}
\end{equation}
\end{lemma}

Indeed, the critical-path decomposition in
Lemma~\ref{lem:app-critical-path} expresses the delay as $a_v+r+q$,
where $r\le v$ and $q\le N-1-v$. Thus $r+q\le N-1$. The candidate set
contains at most $N^2$ values lying on at most $N$ shifted integer
lattices $a_v+\mathbb Z$. It may contain values that are not
achievable. Thus, membership in $\widehat{\mathcal D}(a)$ is necessary
but not sufficient.

The minimum achievable delay can be computed by interval dynamic
programming~\cite{DAC1}:
\begin{equation}
\Dmin(a)=\max_{0\le x<N}G(0,x)=G(0,N-1),
\label{eq:dmin-dp}
\end{equation}
where
\[
G(i,j)=
\begin{cases}
a_i, & i=j,\\[4pt]
1+\min\limits_{i\le k<j}
  \max\bigl(G(i,k),G(k+1,j)\bigr), & i<j.
\end{cases}
\]
The value $G(i,j)$ is the minimum root delay of an ordered full binary
tree computing the composition of inputs $i,\ldots,j$. For a single
output, this is the alphabetic-tree problem with unit combination cost
studied by Golumbic~\cite{golumbic1976}.

The table $G$ can be computed in $O(N^3)$ time using $O(N^2)$ memory.
The minimizing splits recover a minimum-level full-output tree. The
union of the cells of all its prefix prunings, obtained by deleting
later leaves and contracting unary nodes, forms a valid network of
delay $\Dmin(a)$~\cite{DAC1}.

\subsection{Minimum-Size Fronts}
\label{subsec:fronts}

For every real $D$, the exact-delay size function is defined
as~\cite{DAC1}
\begin{equation}
\sexact(D)=
\min\{\cells(M):\D(M,a)=D\},
\label{eq:exact-front}
\end{equation}
where the minimum over the empty set is $+\infty$. Thus,
$\sexact(D)$ is finite exactly when $D\in\mathcal D(a)$.

The \emph{exact-delay front}, or simply the \emph{exact front}, is
\[
\mathcal F(a)=
\{(D,\sexact(D)):D\in\mathcal D(a)\}.
\]
It describes the complete trade-off between delay and minimum size,
including dominated points.

For design-space exploration, it is often sufficient to compute the
\emph{Pareto front} $\mathcal P(a)$. It consists of the pairs
$(D,s)\in\mathcal F(a)$ for which no other pair
$(D',s')\in\mathcal F(a)$ satisfies $D'\le D$ and $s'\le s$, with at
least one strict inequality.

A convenient tool for computing this front is the budget
function~\cite{DAC1}
\begin{equation}
s_\le(D)=
\min\{\cells(M):\D(M,a)\le D\}.
\label{eq:budget-front}
\end{equation}
The minimum over the empty set is again $+\infty$.
It is related to the exact-delay front by
\begin{equation}
s_\le(D)=
\min_{\substack{d\in\mathcal D(a)\\d\le D}}\sexact(d).
\label{eq:budget-prefix-minimum}
\end{equation}

The budget function is nonincreasing in $D$ and gives the minimum size
of a network whose delay does not exceed $D$. We call the set of pairs
$(D,s_\le(D))$ at its strict decreases the \emph{budget front}. This set
coincides with the Pareto front $\mathcal P(a)$. Thus, the budget
function specifies the optimal size for every delay budget, while the
budget front records only the budgets at which this optimum strictly
decreases.

An \emph{exact-delay witness} for a delay $D$ is a valid network $M$
with $\D(M,a)=D$. It is an \emph{optimal exact-delay witness} if
$\cells(M)=\sexact(D)$. Similarly, a \emph{budget witness} for a bound
$D$ satisfies $\D(M,a)\le D$ and is an \emph{optimal budget witness}
if $\cells(M)=\sbudget(D)$. A witness establishes feasibility and
gives an upper bound on the corresponding minimum size. Optimality
additionally requires the lower bound or structural argument
establishing the front value.

\section{Related Work}
\label{sec:relatedwork}

For the uniform profile $a=0$, the front is well understood. Every
achievable delay is integer, and the achievable delays form the
interval from $\lceil\log_2N\rceil$ to $N-1$. Snir's classical
bound~\cite{snir1986} states that
\begin{equation}
\cells+\D\ge 2N-2.
\label{eq:snir}
\end{equation}

Networks attaining equality are called \emph{zero-deficiency}
(ZD) networks. Zhu et al.~\cite{zhu2006} established the
\emph{Fibonacci bound}: the minimum depth of a ZD-network of width $N$
is
\begin{equation}
d_{\min}(N)=\min\{t:F(t)\ge N+1\}-3,
\label{eq:dmin}
\end{equation}
where $F(1)=F(2)=1$ and $F(t)=F(t-1)+F(t-2)$. ZD-networks exist for
every depth from $d_{\min}(N)$ to $N-1$. Several algorithms for their
construction are known, including those in
\cite{zhu2006,linshih1999,linhung2009}.

Consequently, no separate size-optimization problem needs to be solved
for each depth in this interval. The remaining front points with
$\lceil\log_2N\rceil\le D<d_{\min}(N)$ can be computed by the
algorithm in~\cite{lindac2024}. Its published bounded-depth complexity
theorem concerns problem $P1$ with zero input arrival times.

For nonuniform arrival times, many studies focus on delay minimization
and the construction of individual networks with useful practical
properties~\cite{rautenbach2007,roy2014journal,held2017fast}. Liu et al.~\cite{liu2007optimum}
use integer linear programming to optimize prefix adders under timing,
area, and power constraints, including position-specific arrival and
required times. Brenner and G{\"o}rg~\cite{brenner2024delayoptimum}
construct delay-optimum adder circuits with linear or subquadratic size
for prescribed arrival times. Search-based and learning-based methods
broaden the range of available constructions, but do not guarantee minimum
size at every achievable
delay~\cite{moto2018prefixsequence,kaneko2021minimum,roy2021prefixrl,lai2024scalableeffectivearithmetictree,ding2026prefixgpt}.

Work~\cite{matsunaga2007area} minimized the number
of nodes in a prefix graph for integer input arrival times and
individual output deadlines. Their dynamic-programming method finds
the exact minimum only within a restricted graph class. For arbitrary
graphs, they proposed a heuristic without a global optimality
guarantee.

For integer profiles, the dynamic program of Lin et al.~\cite{lindac2024},
hereafter referred to as \emph{Lin-DP}, addresses a problem corresponding
to a single budget query
$\sbudget(D)$. We use its nonuniform integer version under the
explicit exactness premise stated in Section~\ref{sec:bounded-span}.
Its running time grows exponentially with the depth parameter. The
published bounded-depth complexity theorem concerns problem $P1$ with
zero input arrival times, whereas nonuniform integer profiles
correspond to $P2$. In~\cite{DAC1}, the idea of~\cite{lindac2024} was generalized to
arbitrary real arrival times. That particular generalization addresses only
the budget front and therefore does not determine the complete delay spectrum,
decide exact-delay feasibility, or compute the exact-delay front. Specialized
bounds for uniform profiles do not directly extend to arbitrary real
profiles or to the computation of complete fronts.

For arbitrary real profiles, \cite{DAC1} computes inner and outer
sets for the delay spectrum in polynomial time. Every delay in the
inner set is accompanied by an attaining network. An empty residual
between the two sets certifies the complete spectrum. Otherwise,
complete finite search resolves the remaining candidates. The same
work gives an exact front algorithm combining certifiable bounds,
verifiable networks, and complete fallback search. Its worst-case
running time remains exponential.

\section{Zonal Structure of the Front}
\label{sec:zones}

For real profiles, the generalized Snir bound was obtained
in~\cite{DAC2}. A self-contained proof is also given by
Theorem~\ref{thm:app-z-snir-l1s}:
\begin{equation}
\cells(M)+\D(M,a)\ge f(a),
\label{eq:generalized-snir}
\end{equation}
where
\begin{equation}
f(a)=(N-1)+\Drip(a)=2N-2+e_{\min}(a).
\label{eq:f-definition}
\end{equation}

For a network $M$ and a profile $a$, we define the \emph{network
deficiency} as
\begin{equation}
\defm(M,a)=\cells(M)+\D(M,a)-f(a).
\label{eq:network-defect}
\end{equation}
The generalized Snir bound implies that $\defm(M,a)\ge0$. Networks
attaining equality form the \emph{equality class}
\begin{equation}
\mathcal Z(a)=\{M:\defm(M,a)=0\}.
\label{eq:equality-class}
\end{equation}
The ripple network belongs to this class, so $\mathcal Z(a)$ is
nonempty for every profile.

For each achievable delay $D\in\mathcal D(a)$, we define the
\emph{front deficiency} as
\begin{equation}
\delta(D)=\sexact(D)+D-f(a).
\label{eq:front-defect}
\end{equation}
We have $\delta(D)=0$ if and only if there exists an equality-class
network with delay $D$. The set of all such delays is
\begin{equation}
\mathcal E(a)=
\{D\in\mathcal D(a):\delta(D)=0\}.
\label{eq:equality-delays}
\end{equation}
This set is nonempty for every profile because it contains the ripple
delay $\Drip(a)$.

For the zero profile, it follows from~\eqref{eq:snir}
and~\eqref{eq:dmin} that the front splits into two regions. The
equality zone contains every achievable delay from $d_{\min}(N)$ to
$N-1$, and $\delta(D)=0$ throughout this zone. For
$D<d_{\min}(N)$, the front lies in the deficiency region, where
$\delta(D)>0$.

For a nonuniform profile, the situation is different. A late input may
traverse a path longer than the corresponding ripple path. Consequently,
some networks can have delays greater than the ripple delay.

\begin{theorem}[Maximum achievable delay]
\label{thm:dmax}
For every profile $a$,
\begin{equation}
\Dmax(a)=(N-1)+\max_i a_i.
\label{eq:maximum-delay}
\end{equation}
\end{theorem}

\begin{proof}
Let $A=\max_i a_i$. Any path from a diagonal cell to a cell $(x,y)$
contains at most $x-y$ computational cells, since the length of the
computed interval strictly increases at each step. It therefore follows
from~\eqref{eq:pathform} that
\[
L(x,y)\le A+(x-y).
\]
In particular, $o_x=L(x,0)\le A+x\le A+(N-1)$. Hence,
$\D(M,a)\le A+(N-1)$ for every network $M$.

To prove that this bound is achievable, choose $v^*\in\arg\max_v a_v$. Add to the
ripple network all cells $(v^*,y)$ with $0<y<v^*$, and denote the
resulting network by $M^{\max}_{v^*}$. The network remains valid. In
the fully populated row $v^*$, each cell $(v^*,y)$ uses the partition
with $z=y+1$, whose left operand is a diagonal cell.

Following the right operands gives a path from the diagonal cell
$(v^*,v^*)$ to the output $(v^*,0)$ containing $v^*$ computational
cells. The subsequent ripple cells $v^*+1,\ldots,N-1$ extend this path
by another $N-1-v^*$ cells. Therefore,
\[
o_{N-1}\ge
a_{v^*}+v^*+(N-1-v^*)=A+(N-1).
\]
Together with the upper bound, this proves~\eqref{eq:maximum-delay}.
\end{proof}

\subsection{Three Regions of the Spectrum}
\label{subsec:three-zones}

Let
\begin{equation}
\Deq(a)=
\min\{\D(M,a):M\in\mathcal Z(a)\}
\label{eq:deq-definition}
\end{equation}
be the minimum delay within the equality class. The definitions imply
\begin{equation}
\Dmin(a)\le\Deq(a)\le\Drip(a)\le\Dmax(a).
\label{eq:threshold-chain}
\end{equation}
These thresholds define three regions of the spectrum.

The \emph{deficiency band} is the interval
\begin{equation}
[\Dmin(a),\Deq(a)).
\label{eq:deficiency-band}
\end{equation}
Every achievable delay in this interval satisfies $\delta(D)>0$.

The \emph{equality interval} is
\begin{equation}
I_{\mathrm{eq}}(a)=[\Deq(a),\Drip(a)].
\label{eq:equality-interval}
\end{equation}
Both endpoints belong to $\mathcal E(a)$. In
Section~\ref{sec:equality-front}, we prove that all equality-class
delays form a unit-spaced lattice between these endpoints.

The continuous interval $I_{\mathrm{eq}}(a)$ should not be identified
with the set $\mathcal E(a)$. As shown in
Section~\ref{sec:equality-front}, for an arbitrary real profile, other
achievable delays with positive deficiency may occur between
consecutive equality-class delays.

The \emph{strict tail} is the interval
\begin{equation}
(\Drip(a),\Dmax(a)].
\label{eq:strict-tail}
\end{equation}
It exists only if some networks are slower than the ripple network and
is empty for the zero profile.

Thus, unlike the uniform case, positive deficiency is not confined to
the deficiency band. It may also occur between equality-class delays
within $I_{\mathrm{eq}}(a)$. Moreover, every achievable delay in the
strict tail has positive deficiency.

\begin{figure}[t]
    \centering
    \includegraphics[width=0.95\linewidth]
        {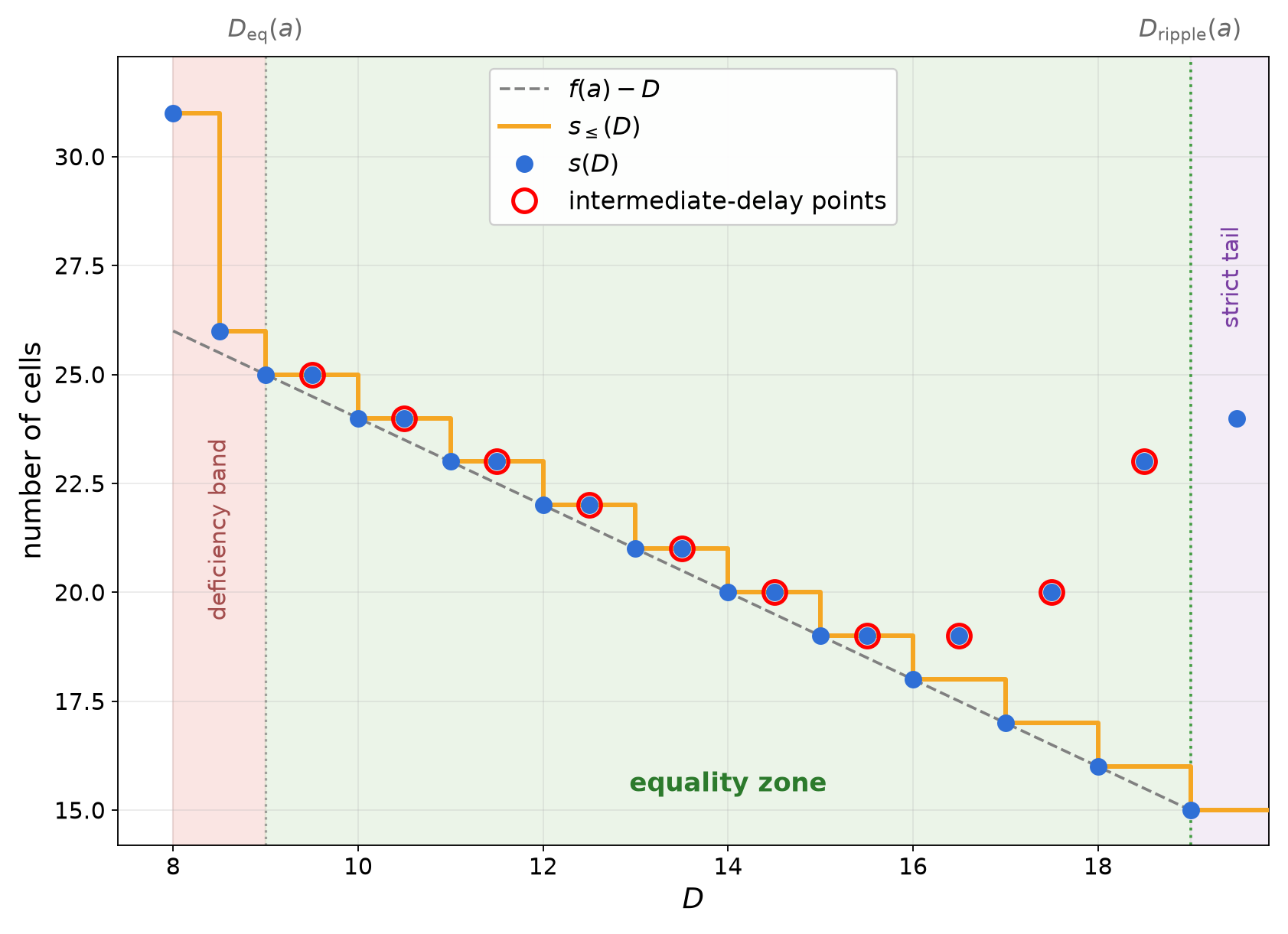}
    \caption{Zonal decomposition of an exact-delay front for a
    nonuniform real arrival profile 
    $a = \bigl(4, \tfrac{1}{2}, \tfrac{3}{2}, 4, 1, \tfrac{5}{2}, \tfrac{5}{2}, \tfrac{3}{2}, 4, 4, \tfrac{9}{2}, 4, \tfrac{9}{2},\tfrac{5}{2}, 0, 1\bigr)$.}
    \label{fig:zone-structure}
\end{figure}

Figure~\ref{fig:zone-structure} illustrates an exact-delay front and
its decomposition into these regions.

\section{Computing the Equality-Zone Boundary}
\label{sec:boundary}

The thresholds $\Dmin(a)$, $\Drip(a)$, and $\Dmax(a)$ can be computed
efficiently, as shown above. This section addresses the computation of
the lower boundary $\Deq(a)$ of the equality zone.

We define the \emph{maximum capacity} of a profile as the largest size
of an equality-class network:
\begin{equation}
C_{\max}(a)=
\max\{\cells(M):M\in\mathcal Z(a)\}.
\label{eq:cmax}
\end{equation}
Every equality-class network satisfies
$\D(M,a)=f(a)-\cells(M)$. Therefore, its minimum delay is attained by
a network of maximum size, and
\begin{equation}
\Deq(a)=f(a)-C_{\max}(a).
\label{eq:deq-cmax}
\end{equation}
Thus, computing $\Deq(a)$ is equivalent to computing $C_{\max}(a)$.
The delay $\Deq(a)$ may be real-valued, whereas $C_{\max}(a)$ is always
an integer.

Thus, the boundary computation reduces to a membership query. Given a
real $d$, we need to decide whether there exists an equality-class
network of overall delay $d$. Equivalently, for an integer $C$, we can
ask whether there exists an equality-class network of size $C$. The two
queries correspond to each other under $d=f(a)-C$.

Since the ripple network belongs to the equality class,
$C_{\max}(a)\ge N-1$. On the other hand,
\[
\Deq(a)\ge\Dmin(a)\ge\max_i a_i+1\ge e_{\min}(a)+1.
\]
The second inequality holds because every leaf of the last-output tree
has depth at least one. The last inequality follows from
$e_{\min}(a)\le\max_i a_i$. Substitution into~\eqref{eq:deq-cmax}
gives
\begin{equation}
N-1\le C_{\max}(a)\le 2N-3.
\label{eq:cmax-bounds}
\end{equation}

Let $K=C_{\max}(a)-(N-1)$. From~\eqref{eq:deq-cmax} and
$\Drip(a)=f(a)-(N-1)$, we obtain
\begin{equation}
\Deq(a)=\Drip(a)-K,
\qquad 0\le K\le N-2.
\label{eq:deq-ripple-lattice}
\end{equation}
Consequently, $\Deq(a)$ belongs to the shifted integer lattice
$\Drip(a)+\mathbb Z$. Instead of all candidates in
$\widehat{\mathcal D}(a)$, it therefore suffices to consider only
$N-1$ values:
\begin{equation}
\Deq(a)\in
\{\Drip(a)-k:\ k=0,\ldots,N-2\}.
\label{eq:deq-candidates}
\end{equation}

Thus, the boundary can be sought either among the delays
in~\eqref{eq:deq-candidates} or among the corresponding integer
capacities in~\eqref{eq:cmax-bounds}. For a given $d$, the required
subroutine decides whether an equality-class network of overall delay
$d$ exists.

\subsection{Exact Recursion}

Our membership algorithm decomposes a network along its last row. Let
$m$ denote the network width in the current subproblem, where
$1\le m\le N$. The initial subproblem has width $N$ and profile $a$.
Recursive subproblems concern its prefixes
$(a_0,\ldots,a_{m-1})$. For $m=1$, the answer follows directly.

For $m>1$, every network of width $m$ decomposes uniquely into a
network of width $m-1$ and a last row. We call the smaller network the
\emph{residual network}. The existence of a required network can be
checked by enumerating the finitely many admissible last rows and
checking whether a suitable residual network exists for each of them.

The overall delay of the residual network alone is insufficient for
this decomposition. Each cell in the new last row reads either an
output of the residual network or a partial result within the last row
itself. If their levels are $u$ and $v$, the level of the new cell is
$1+\max(u,v)$. The overall residual delay determines only the maximum
level among its outputs. Two residual networks with the same overall
delay can therefore produce different delays after the same last row
is appended.

To capture this distinction, we introduce auxiliary recursive
subproblems. In addition to the overall delay, they record the delay of
the last output and constraints on the levels of outputs read by cells
in the appended last row. Formally, each subproblem is a triple
$(m,P,d)$, where $m$ is the width, $d$ is the required overall delay,
and $P$ specifies the network family and additional constraints. 
The initial membership query corresponds to $(N,\mathsf D,d)$, where
$P=\mathsf D$ denotes the equality class without additional
constraints.

Let $\textsc{Check}(m,P,d)$ return true if and only if the prefix
$(a_0,\ldots,a_{m-1})$ admits a network of overall delay $d$ satisfying
$P$. Thus, the initial membership query is
$\textsc{Check}(N,\mathsf D,d)$.

Let $R$ be an admissible last-row option. The level constraints
determine whether $R$ can occur in a network for the subproblem
$(m,P,d)$. If so, $R$ induces residual requirements $(Q_R,d'_R)$.
These requirements are constructed so that a network for the original
subproblem with last row $R$ exists if and only if a residual network
for $(m-1,Q_R,d'_R)$ exists. We call the replacement
\[
(m,P,d)\longmapsto(m-1,Q_R,d'_R)
\]
the \emph{recursive transition} associated with $R$.

Let $\operatorname{Term}(m,P,d)$ denote immediate terminal acceptance,
and let $\mathcal R(m,P,d)$ be the set of admissible nonterminal
last-row options. The general recursion is
\begin{align}
\textsc{Check}(m,P,d)
={}&\operatorname{Term}(m,P,d)\notag\\
&{}\lor\bigvee_{R\in\mathcal R(m,P,d)}
\textsc{Check}(m-1,Q_R,d'_R).
\label{eq:direct-check-recurrence}
\end{align}

The complete recursive formulas for all types $P$ are given in
Theorem~\ref{thm:app-z-spectrum-rec}. They directly yield the terminal
conditions, admissible last-row options, and residual subproblems.
Soundness and completeness follow by induction on $m$.

This recursion can be evaluated in different ways. We consider two
implementations with different guarantees.

\subsection{Direct Implementation}
\label{subsec:direct-implementation}

In the direct implementation, we examine the candidates
in~\eqref{eq:deq-candidates} in increasing order of delay:
\[
d=\Drip(a)-k,\qquad k=N-2,N-3,\ldots,0.
\]
The first accepted candidate gives $\Deq(a)$ and
$C_{\max}(a)=f(a)-\Deq(a)$. The last candidate corresponds to the
ripple network and is always accepted, which guarantees termination.

We memoize the answer to every visited subproblem $(m,P,d)$. Stored
answers are reused for repeated recursive calls and when subsequent
candidates are examined after earlier candidates have been rejected.
The outer search stops after the first accepted candidate.

To recover a network, we also store an accepting last-row option $R$
and its residual subproblem $(Q_R,d'_R)$ for every positive answer.
Unpacking these records reconstructs an equality-class network of size
$C_{\max}(a)$ and delay $\Deq(a)$.

We use this implementation as our main practical method because it
visits only subproblems arising during the search. No polynomial
worst-case bound is known for it, and the explicit state representation
permits exponentially many states.

\subsection{Polynomial Pushdown Implementation}
\label{subsec:pushdown}

To obtain a polynomial-time algorithm, we change the representation of
the conditions $P$ in auxiliary subproblems. When a chain of internal
cells in the last row is processed, $P$ acquires upper bounds on the
levels of its vertices:
\[
L_j\le d-s_j,\qquad 1\le j\le t,
\]
where $L_j$ is the level of the $j$-th vertex in the chain. Thus, $P$
may contain a nondecreasing integer vector $(s_1,\ldots,s_t)$
satisfying $s_j\ge\varepsilon+t+j$, where $\varepsilon$ is the
boundary parameter. Repeated components are allowed. Explicitly storing
these vectors leads to an exponential bound on the number of recursive
states.

We replace this vector by its last component $L=s_t$ and a stack of
gaps
\[
g_j=s_{j+1}-s_j,\qquad 1\le j<t.
\]
The original components are recovered by
\[
s_j=L-\sum_{r=j}^{t-1}g_r.
\]
Under this representation, every recursive transition modifies only
the top of the stack. It pops or replaces the top symbol or pushes new
symbols above it. Consequently, long parameter vectors need not be
stored or enumerated explicitly.

The resulting representation forms a pushdown system with finitely
many control states and stack symbols. We check a query by saturation
with reachability summaries. A summary records that the control state
can change while the top stack symbol is popped, independently of the
remaining stack contents. This avoids enumerating configurations with
stacks of different heights and yields a polynomial bound in terms of
the numbers of states, symbols, and transitions.
Lemma~\ref{lem:app-z-pushdown-equivalence} establishes the equivalence
of the pushdown system, and Lemma~\ref{lem:app-z-summary-correct}
proves the soundness and completeness of saturation.

To compute $C_{\max}(a)$, we need to check every capacity
in~\eqref{eq:cmax-bounds}. We include the initial configurations for
all these capacities in one pushdown system and perform a shared
saturation.

For an equality-class network, $\cells(M)+d=f(a)$. Hence, the initial
delay for capacity $C$ is $f(a)-C$. Along recursive branches, the
delay either remains unchanged or decreases by one at each recursion step.
All arising delays therefore have the form
\[
f(a)-(C+r),\qquad 0\le r\le N,\quad r\in\mathbb Z.
\]
Although there are $O(N^2)$ pairs $(C,r)$, the delay depends only on
their sum. Since $C+r$ takes only $O(N)$ distinct values, combining
the queries increases neither the asymptotic number of states nor the
cost of saturation. After saturation, we select the largest capacity
$C$ whose initial configuration is accepted. This capacity equals
$C_{\max}(a)$.

\begin{theorem}[Polynomial boundary computation and witness recovery]
\label{thm:pushdown-boundary}
For an arbitrary profile $a$, the proposed pushdown system computes
$C_{\max}(a)$ and $\Deq(a)$ using $O(N^{19})$ exact arithmetic
operations and comparisons and $O(N^{13})$ memory. The same saturation
recovers one equality-class network for every accepted candidate
capacity. Hence it recovers an optimal exact-delay witness for every
equality-lattice point within the same asymptotic bounds. For a
rational profile, the bit complexity is also polynomial.
\end{theorem}

Theorem~\ref{thm:app-z-membership-cost} establishes the cost of an
individual membership query. Lemma~\ref{lem:app-z-summary-witness}
shows how summary backpointers recover a network, and
Theorem~\ref{thm:app-z-pushdown-poly} analyzes the shared computation
for all capacities. Recovery selects one network per accepted capacity,
rather than enumerating all networks of that capacity. The polynomial
bound is independent of the magnitude and spread of the arrival times.
Practical computations use the direct memoized recursion.

\section{Equality Zone}
\label{sec:equality-front}

For every equality-class network, the generalized Snir bound becomes
the identity
\begin{equation}
\cells(M)+\D(M,a)=f(a).
\label{eq:equality-identity}
\end{equation}
Thus, the delay of such a network is determined by its size. To
describe the front, we also need to characterize the integer sizes
attained by equality-class networks.

We show that these sizes fill the integer interval from $N-1$ to
$C_{\max}(a)$. Equivalently, the equality-class delays form a finite
unit-spaced lattice.

\subsection{Lattice of Equality-Class Delays}
\label{subsec:equality-lattice}

For the symmetric real-arrival model considered here, we establish the
following deletion property. A related connectivity result for the
logic model was given in~\cite{DAC2}.

\begin{lemma}[Deletion while preserving equality]
\label{lem:equality-deletion}
For every equality-class network $M$ other than the ripple network,
there exists an internal cell $c$ such that
\[
M\setminus\{c\}\in\mathcal Z(a).
\]
\end{lemma}

Thus, deleting this cell preserves both validity and membership in the
equality class. The size decreases by exactly one cell, and the delay
increases by exactly one. A self-contained proof is given in
Appendix~\ref{app:z-structure}.

Recall from~\eqref{eq:deq-ripple-lattice} that
\[
K=C_{\max}(a)-(N-1),\qquad
\Deq(a)=\Drip(a)-K.
\]
For every integer $j$ from $0$ to $K$, let
\begin{equation}
D_j:=\Deq(a)+j.
\label{eq:equality-lattice-points}
\end{equation}
In particular,
\[
D_0=\Deq(a),\qquad D_K=\Drip(a).
\]

\begin{theorem}[Lattice of equality-class delays]
\label{thm:equality-lattice}
For every profile $a$,
\begin{equation}
\mathcal E(a)=\{D_j:0\le j\le K\}.
\label{eq:equality-lattice}
\end{equation}
The proof in Appendix~\ref{app:z-structure} combines
Lemma~\ref{lem:equality-deletion} with the equality identity.
\end{theorem}

\subsection{Exact Front at the Lattice Points}

\begin{theorem}[Exact front on the equality lattice]
\label{thm:equality-exact-front}
For every $0\le j\le K$,
\begin{equation}
\sexact(D_j)=f(a)-D_j=C_{\max}(a)-j.
\label{eq:equality-exact-front}
\end{equation}
\end{theorem}

\begin{proof}
By Theorem~\ref{thm:equality-lattice}, there exists an equality-class
network with delay $D_j$. Its size is $f(a)-D_j$. For any network with
the same delay, the generalized Snir bound gives
\[
\cells(M)\ge f(a)-D_j.
\]
Hence, the equality-class network has the minimum possible size.
\end{proof}

In particular, $\sexact(D_{j+1})=\sexact(D_j)-1$, $\sexact(\Deq)=C_{\max}(a)$ and $\sexact(\Drip)=N-1$.

Once $C_{\max}(a)$ has been computed by the algorithms in
Section~\ref{sec:boundary}, all $K+1$ pairs
$(D_j,\sexact(D_j))$ can be enumerated in $O(K+1)$ time.

Every lattice point is Pareto-optimal. For $D<D_j$, the Snir bound
gives $\sexact(D)>C_{\max}(a)-j$, whereas a point with $D>D_j$ cannot
dominate $(D_j,\sexact(D_j))$ in delay.

\subsection{Intermediate Real Delays}

For real profiles, the continuous interval
\[
I_{\mathrm{eq}}(a)=[\Deq(a),\Drip(a)]
\]
may contain achievable delays that do not belong to the equality
lattice $\mathcal E(a)$.

\begin{proposition}[Intermediate point in the equality zone]
\label{prop:intermediate-delay}
Let $0\le j<K$, and let an achievable delay $D$ satisfy
\[
D_j<D<D_{j+1}.
\]
Define
\[
C:=C_{\max}(a)-j,\qquad x:=D-D_j.
\]
Then $0<x<1$ and
\begin{equation}
\sexact(D)\ge C.
\label{eq:intermediate-lower-bound}
\end{equation}
Moreover, if $\sexact(D)=C+r$ for some $r\in\mathbb Z_{\ge0}$, then
\begin{equation}
\delta(D)=r+x>0.
\label{eq:intermediate-defect}
\end{equation}
\end{proposition}

\begin{proof}
The Snir bound gives
\[
\sexact(D)\ge f(a)-D=C-x.
\]
Since the size is an integer, $\sexact(D)\ge C$. Substituting
$\sexact(D)=C+r$ into the definition of deficiency yields
\[
\delta(D)=C+r+D-f(a)=r+D-D_j=r+x.
\]
\end{proof}

Every such point $(D,\sexact(D))$ is dominated by the lattice point
$(D_j,C)$, since
\[
D_j<D,\qquad C\le\sexact(D).
\]
Consequently, intermediate delays within the equality zone add no new
points to the Pareto front.

\subsection{Budget Front over the Equality Interval}

\begin{theorem}[Budget front in the equality zone]
\label{thm:equality-budget-front}
For every real $D\in[\Deq(a),\Drip(a)]$,
\begin{equation}
\sbudget(D)=\left\lceil f(a)-D\right\rceil.
\label{eq:equality-budget-front}
\end{equation}
\end{theorem}

\begin{proof}
The Snir bound and the integrality of network size give
\[
\sbudget(D)\ge\left\lceil f(a)-D\right\rceil.
\]

Choose the largest lattice point $D_j\le D$. Such a point exists
because $D_0=\Deq(a)\le D$. Let $x=D-D_j$. Then $0\le x<1$. For $j<K$,
this follows from the maximality of $j$. For $j=K$, we have $D=D_K$
and $x=0$.

Since $f(a)-D_j=C_{\max}(a)-j$ is an integer,
\[
\left\lceil f(a)-D\right\rceil
=
\left\lceil C_{\max}(a)-j-x\right\rceil
=
C_{\max}(a)-j.
\]
By Theorem~\ref{thm:equality-lattice}, there exists an equality-class
network $M_j$ of delay $D_j$. It satisfies $D_j\le D$ and, by the
equality identity, has size
\[
\cells(M_j)=f(a)-D_j=C_{\max}(a)-j.
\]
Thus, it satisfies the delay budget and attains the lower bound.
\end{proof}

Therefore, on every half-open interval $[D_j,D_{j+1})$, the budget
function is constant and equals $C_{\max}(a)-j$. At the right endpoint,
$\sbudget(D_K)=N-1$.

\subsection{Recovery of Optimal Networks}

By Theorem~\ref{thm:equality-exact-front}, every lattice point admits
an optimal network $M_j$ such that
\begin{equation}
\D(M_j,a)=D_j,\qquad
\cells(M_j)=C_{\max}(a)-j.
\label{eq:optimal-witness}
\end{equation}

The shared pushdown saturation contains an accepting initial state for
every achievable equality-class capacity. By
Lemma~\ref{lem:app-z-summary-witness}, decoding the summary for
$C=C_{\max}(a)-j$ gives a network $M_j$
satisfying~\eqref{eq:optimal-witness}. All lattice witnesses are thus
recovered directly in $O(N^3)$ additional time. For every
$D\in[\Deq(a),\Drip(a)]$, the largest index $j$ with $D_j\le D$ selects
an optimal budget witness $M_j$.

Our practical implementation instead uses the direct memoized recursion
from Section~\ref{sec:boundary} to recover a network $M_0$ of maximum
capacity. It then repeatedly applies Lemma~\ref{lem:equality-deletion}.
Each step removes one cell and increases the delay by one, producing
the chain
\[
M_0,M_1,\ldots,M_K,
\]
where $M_K$ is the ripple network. A suitable cell can be found by
enumerating the internal cells and checking validity and the equality
identity after deletion. No polynomial worst-case bound is known for
this direct alternative. The polynomial guarantee comes from pushdown
summary reconstruction.

\section{Structural Properties Outside the Equality Zone}
\label{sec:outside}

\subsection{Deficiency Band}

The \emph{deficiency band} is the half-open interval
$[\Dmin(a),\Deq(a))$. Every achievable delay in this interval has
positive deficiency $\delta(D)>0$.

\begin{figure}[t]
    \centering
    \includegraphics[width=\columnwidth]{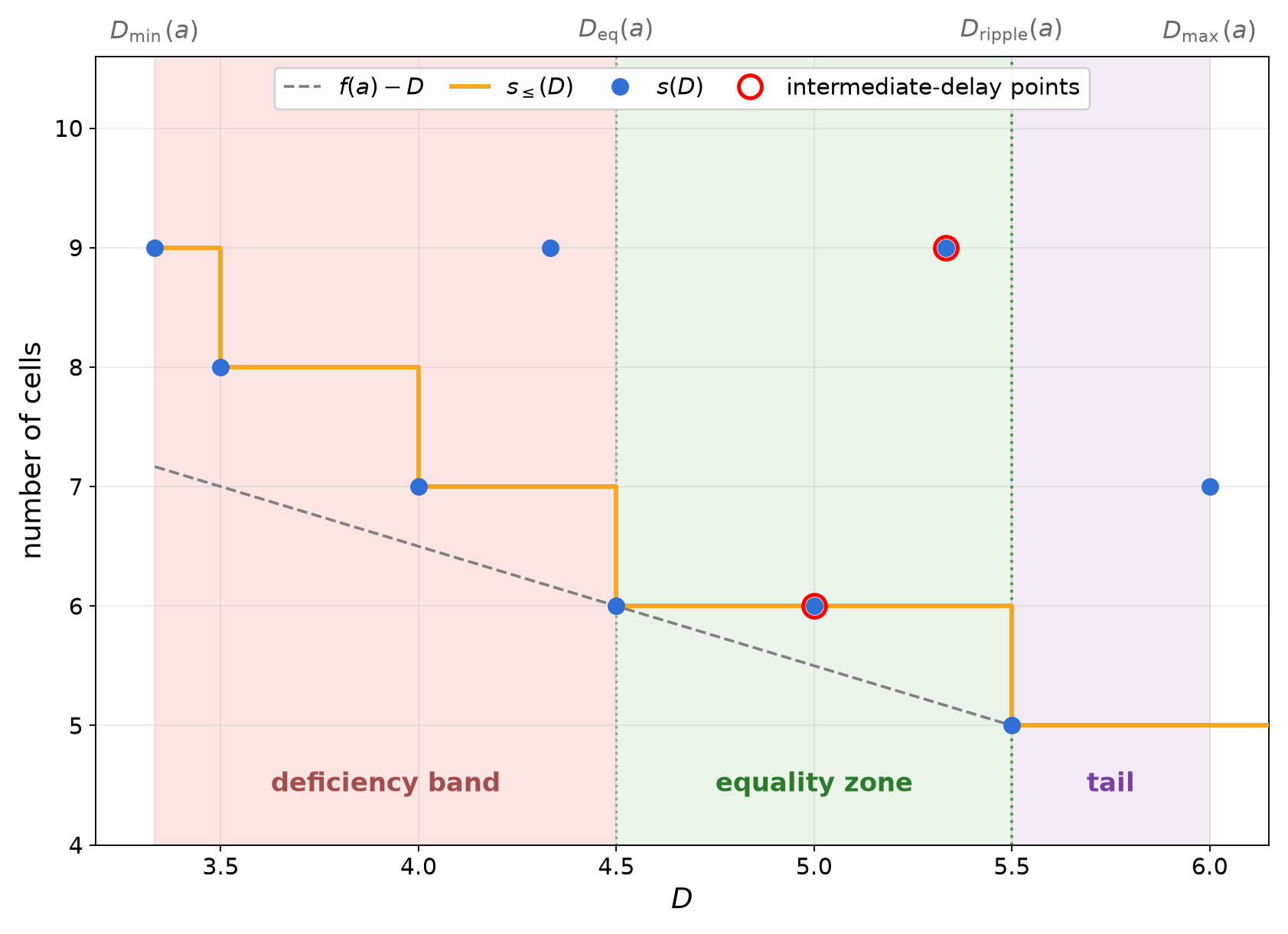}
    \caption{Nonmonotonicity of the exact front in the deficiency band
    for the profile $a=(\frac12,0,0,1,\frac13,0)$:
    $\sexact(13/3)>\sexact(4)$.}
    \label{fig:weak-deficiency-monotonicity}
\end{figure}

As illustrated in Figure~\ref{fig:weak-deficiency-monotonicity}, the
exact front need not be monotonically decreasing. Nevertheless, it
satisfies a weak monotonicity property along a suitably chosen
subsequence of delays.

\begin{theorem}[Weak monotonicity in the deficiency band]
\label{thm:real-deficiency-monotonicity}
If a delay $D\in[\Dmin(a),\Deq(a))$ is achievable, then there exists
an achievable delay $D_1$ such that
\begin{equation}
D<D_1\le D+1,
\qquad
\sexact(D_1)\le\sexact(D)-1.
\label{eq:real-deficiency-monotonicity}
\end{equation}
Moreover, $\delta(D_1)\le\delta(D)$.
\end{theorem}

The complete proof is given in Appendix~\ref{app:bounded-jump}. It uses
a budget-optimal network, since a bounded-jump deletion may decrease
the delay. Budget optimality ensures that the delay after deletion is
strictly greater than $D$.

For an integer profile, all achievable delays are integers. In
Theorem~\ref{thm:real-deficiency-monotonicity}, the condition
$D<D_1\le D+1$ then implies $D_1=D+1$. Repeated application of the
theorem shows that every integer delay from $\Dmin(a)$ to $\Deq(a)$
is achievable and that, for every integer
$D\in[\Dmin(a),\Deq(a))$,
\begin{equation}
\sexact(D)\ge\sexact(D+1)+1.
\label{eq:integer-deficiency-monotonicity}
\end{equation}
Thus, for integer profiles, the size decreases by at least one cell
whenever the delay increases by one within the deficiency band. The
deficiency does not increase, since
inequality~\eqref{eq:integer-deficiency-monotonicity} is equivalent to
$\delta(D+1)\le\delta(D)$.

For any integer $d<D$ in the deficiency band, iterating this
inequality yields
\[
\sexact(d)\ge\sexact(D)+(D-d)>\sexact(D).
\]
Consequently, the minimum size among networks with delay at most $D$
is attained at delay $D$, that is,
\begin{equation}
\sbudget(D)=\sexact(D)
\qquad
\text{for integer }D\in[\Dmin(a),\Deq(a)).
\label{eq:integer-deficiency-budget}
\end{equation}
Moreover, the strict decrease in size implies that all points of the
exact front in the deficiency band are Pareto-optimal for integer
profiles.

\subsection{Strict Tail}

The strict tail is nonempty if and only if
\begin{equation}
\max_i a_i>e_{\min}(a).
\label{eq:tail-nonempty}
\end{equation}
This follows from
\[
\Dmax(a)-\Drip(a)=\max_i a_i-e_{\min}(a).
\]

Every tail point $(D,\sexact(D))$ is dominated by the ripple network.
Indeed, the ripple network has delay $\Drip(a)<D$ and size $N-1$,
whereas every network contains at least $N-1$ cells. Consequently,
the strict tail contains no Pareto-optimal points. Evaluating
$\sexact(D)$ in the tail is necessary for constructing the complete
exact front.

For an integer profile, the tail delays are exactly
\[
\begin{gathered}
\left\{\Drip(a)+j:1\le j\le j_{\max}\right\},\\
j_{\max}=\max_i a_i-\emin(a).
\end{gathered}
\]

For $1\le j\le j_{\max}$, define
\[
\mathcal I_a(j)=
\{1\le t<N:\ a_t\ge e_{\min}(a)+j\}
\]
and let
\begin{equation}
\Delta_a(j)=j-1+
\min_{t\in\mathcal I_a(j)}
\bigl(e_{\min}(a)+t-a_t\bigr).
\label{eq:tail-delta}
\end{equation}

For $0\le c<x<N$, let $R(x,c)$ be the network in which row $x$ has
sources
\[
S(x)=\{0\}\cup\{c,c+1,\ldots,x\},
\]
and all other rows are identical to those of the ripple network.

\begin{theorem}[Explicit integer tail]
\label{thm:integer-tail}
For every $1\le j\le j_{\max}$,
\begin{equation}
\sexact(\Drip(a)+j)=N-1+\Delta_a(j).
\label{eq:integer-tail-front}
\end{equation}
Moreover, for every such delay, some optimal network has the form
$R(x,c)$.
The complete proof is given in Appendix~\ref{app:strict-tail} using
Lemmas~\ref{lem:app-critical-path} and~\ref{lem:app-one-row-threshold}.
\end{theorem}

For $1\le j<j_{\max}$,
\[
\Delta_a(j+1)\ge\Delta_a(j)+1.
\]
Hence, each successive tail delay increases the minimum network size
by at least one cell. Since
\[
\delta(\Drip(a)+j)=\Delta_a(j)+j,
\]
the deficiency increases by at least two at each step. The delay of
each candidate $R(x,c)$ can be computed in $O(N)$ operations.
Enumerating all $O(N^2)$ pairs $(x,c)$ yields optimal exact-delay
witnesses for all points of the integer tail in $O(N^3)$ operations and
$O(N^2)$ working space. Both claims are proved in
Proposition~\ref{prop:app-integer-tail-growth}.

For an ordered full binary tree $T$ on $N$ inputs, let
$D_T(a)$ denote its delay and $d_T(0)$ the depth of its leftmost leaf.
The \emph{canonical network} $M_T$ consists of all cells corresponding
to internal nodes of $T$ together with every required output cell.

\begin{theorem}[Tree characterization of the real tail]
\label{thm:real-tail-tree}
Let $D>\Drip(a)$. The delay $D$ is achievable if and only if there
exists a tree $T$ with $D_T(a)=D$. For an achievable delay,
\begin{equation}
\sexact(D)=
2N-2-\max_{\substack{T\\D_T(a)=D}}d_T(0).
\label{eq:real-tail-tree}
\end{equation}
For every tree $T$ attaining the maximum, its canonical network has
overall delay exactly $D$ and size $2N-2-d_T(0)$.
\end{theorem}

The complete proof is given in Appendix~\ref{app:real-tail-proof}.
It combines exact-delay tree extension with a normal-form theorem for
maximizing trees.

Theorem~\ref{thm:app-real-tail-dp} gives an interval dynamic program
that evaluates the maximum in~\eqref{eq:real-tail-tree}, and hence
$\sexact(D)$, for one delay in $O(N^4)$ time and $O(N^3)$ memory,
including reconstruction of a maximizing tree $T$. Its canonical
network $M_T$ has delay exactly $D$ and optimal size, so it is an
optimal exact-delay witness.

By Lemma~\ref{lem:delay-lattice}, every achievable tail delay has the
form
\[
D=a_v+j,\qquad 1\le j\le N-1.
\]
Theorem~\ref{thm:app-grouped-tail-dp} groups these candidates by their
fractional parts and computes all exact-front values in the real tail
in $O(N^5)$ total time and $O(N^3)$ working memory. The same
backpointer reconstruction supplies an optimal exact-delay witness for
every achievable candidate.

\section{Polynomial Front Computation at Bounded Arrival Span}
\label{sec:bounded-span}

The preceding sections provide polynomial-time constructions for the
equality lattice and the strict tail. For integer profiles, no
intermediate equality-zone points exist. Consequently, for both integer
exact-delay and integer budget fronts, the only remaining optimization
problem lies in the deficiency band. For real budget fronts, the equality lattice and strict tail are
likewise covered by specialized constructions, leaving only the
deficiency band. The complete real exact-delay front remains outside
the scope of this section because its equality zone can additionally
contain intermediate points.

For integer profiles, we evaluate deficiency-band budget queries using
Lin-DP, the AP2 dynamic program of Lin et al.~\cite{lindac2024}. Its
state space grows exponentially with the depth bound but is polynomial
in the network width when the depth is bounded. We use Lin-DP only for
this remaining component, rather than as a standalone front algorithm.
For real budget fronts, the exact reduction presented below transforms
each deficiency-band query into an integer query. Bounding the arrival
span bounds the depth of these queries and yields polynomial-time
computation of the integer exact-delay, integer budget, and real budget
fronts.

The published complexity theorem for Lin-DP concerns the bounded-depth
case of problem $P1$, which assumes zero input arrival times. Nonuniform
integer profiles correspond to problem $P2$, for which this result does
not establish global optimality of Lin-DP. We therefore introduce the
following \emph{nonuniform exactness premise for Lin-DP}: for every
nonuniform integer profile and every integer budget $D$, Lin-DP returns
the exact value $\sbudget(D)$ and an optimal budget witness. This premise
concerns the optimality of the returned networks. The state-count
analysis below establishes the computational complexity independently
of this premise.

If the premise fails, the construction still yields feasible networks
and upper bounds on the optimal budget sizes. For the fronts considered
here, optimality is then no longer guaranteed in the deficiency band,
whereas the equality-lattice and strict-tail results are unaffected.

\subsection{Exact Reduction of Real Budget Queries}

Let $a$ be a real profile, and let $D$ be a real delay budget. Define
\begin{equation}
H=\lfloor D\rfloor,
\qquad
b_v=H+\left\lceil a_v-D\right\rceil .
\label{eq:rounded-instance}
\end{equation}
Both $H$ and the entries of $b$ are integers. Let $\ell_c(M,a)$ denote
the level of an interval signal $c$ in a network $M$.

\begin{theorem}[Level preservation under budget rounding]
\label{thm:budget-level-rounding}
For every network $M$ and every interval signal $c$ in it,
\begin{equation}
\ell_c(M,b)
=H+\left\lceil\ell_c(M,a)-D\right\rceil .
\label{eq:level-rounding}
\end{equation}
\end{theorem}

The proof is given in Appendix~\ref{app:bounded-span-proofs}.
Theorem~\ref{thm:budget-level-rounding} implies
\begin{equation}
\D(M,b)\le H
\quad\Longleftrightarrow\quad
\D(M,a)\le D .
\label{eq:same-feasible-networks}
\end{equation}
Thus the two instances have the same budget-feasible networks and
\begin{equation}
\sbudget(a,D)=\sbudget(b,H).
\label{eq:same-budget-optimum}
\end{equation}
An optimal network for $(b,H)$ is therefore also optimal for $(a,D)$.
If nonnegative arrivals are required, a common integer shift of $b$ and
$H$ makes all entries nonnegative without changing the result.

The reduction does not extend to exact-delay optimization. Indeed,
\[
o_x(M,b)=H
\quad\Longleftrightarrow\quad
D-1<o_x(M,a)\le D ,
\]
which is not equivalent to $o_x(M,a)=D$.

\subsection{A Span-Dependent Boundary Horizon}

Recall that $d_{\min}(N)$ is the minimum depth of a classical
zero-deficiency network of width $N$.

\begin{theorem}[Span-dependent equality boundary]
\label{thm:deq-span}
For every real profile $a$, with $A=\max_v a_v$ and $e=\emin(a)$,
\begin{equation}
\Deq(a)
\le d_{\min}(N)+e+\left\lceil A-e\right\rceil
\le d_{\min}(N)+A+1 .
\label{eq:deq-span-real}
\end{equation}
For an integer profile, the sharper bound
\begin{equation}
\Deq(a)\le d_{\min}(N)+A
\label{eq:deq-span-integer}
\end{equation}
holds.
\end{theorem}

The proof in Appendix~\ref{app:bounded-span-proofs} starts with a
minimum-depth zero-deficiency network and applies canonical clean
deletions. A potential on the last-output tree decreases sufficiently
at every step, which bounds the number of deletions by
$\lceil A-e\rceil$.

After normalizing the profile to $\min_v a_v=0$ and $\max_v a_v=R$,
these estimates become
\[
\Deq(a)\le d_{\min}(N)+R+1
\]
for real profiles and
\[
\Deq(a)\le d_{\min}(N)+R
\]
for integer profiles. Every input-to-last-output path contains at least
one cell, so $\Dmin(a)\ge R+1$. Consequently, the deficiency band of an
integer profile contains at most $d_{\min}(N)-1=O(\log N)$ integer
delays.

\subsection{Bounded-Span Front Computation}

\begin{theorem}[Polynomial front computation at bounded span]
\label{thm:bounded-span-budget}
Under the exactness premise for the nonuniform integer Lin-DP,
the following computations, including reconstruction of all optimal
networks, are polynomial in $N$ for every fixed arrival-time span and
uniformly for span $R=O(\log N)$:
\begin{enumerate}
\item the complete exact-delay and budget fronts for an integer
profile;
\item the complete budget front for a real profile.
\end{enumerate}
\end{theorem}

For a normalized integer profile, put $U=R+d_{\min}(N)$. The total
bounds are
\[
O\!\left(N^{19}+N^3(U+1)^2 2^U\log N\right)
\]
time and
\[
O\!\left(N^{13}+N^2(U+1)^2 2^U\right)
\]
working memory, apart from the stored witnesses.

For a normalized real profile, put
$U=\lceil R\rceil+d_{\min}(N)+1$. There are $O(NU)$ candidate delays
through $\Deq$. Their exact integer reductions give total bounds
\[
O\!\left(N^{19}+N^4(U+1)^3 2^U\right)
\]
time and
\[
O\!\left(N^{13}+N^2(U+1)^2 2^U\right)
\]
working memory when witnesses are recovered sequentially.

Theorem~\ref{thm:bounded-span-budget} is proved in
Appendix~\ref{app:bounded-span-proofs}. The pushdown algorithm computes
$\Deq$ and recovers the equality-zone witnesses directly from summary
backpointers.

In summary, the zonal decomposition confines the use of Lin-DP to the
deficiency band. The equality lattice and strict tail are handled by
specialized constructions, and real budget queries are reduced to
integer ones. Consequently, the integer exact-delay, integer budget,
and real budget fronts are computable in polynomial time at bounded
arrival span under the stated Lin-DP exactness premise. No such claim
is made for the complete real exact-delay front, whose deficiency-band
and intermediate equality-zone points still require the general method,
or for profiles with $R=\omega(\log N)$.

\section{Structural Evaluation of Front Computation}
\label{sec:experiments}

\subsection{Benchmarks and Computing Environment}
\label{sec:benchmarks}

We evaluate the algorithms on five integer and nine real profile
families. Table~\ref{tab:profiles} lists their definitions and the
structures that they exercise. The main widths are
$N\in\{8,16,32,64,128\}$. For every random family, the seed is fixed for each width $N$,
so all methods receive the same profile. For \texttt{rand\_q} and
\texttt{bell\_q}, the integers $n_i$ and $d_i$ are sampled independently
from $1\le n_i\le127$ and $2\le d_i\le128$. Each fraction $n_i/d_i$ is
reduced to lowest terms.

\begin{table}[!tb]
\centering
\caption{Arrival-profile families. Superscripts on profile entries
denote repetition.}
\label{tab:profiles}
\begin{tabular}{ll}
\toprule
Family & Arrival times $a_i$ \\
\midrule
\multicolumn{2}{l}{\emph{Integer profiles}}\\
\texttt{uniform} & $(0)^N$ \\
\texttt{head} & $(4,0^{N-1})$ \\
\texttt{bell} & $\min\{i,N-1-i,4\}$ \\
\texttt{late} & $(0^{3N/4},3^{N/4})$ \\
\texttt{rand} & i.i.d.\ draws from $\{0,1,2,3\}$ \\
\addlinespace
\multicolumn{2}{l}{\emph{Real profiles with a shared fractional offset}}\\
\texttt{uniform\_h} & $(\frac12)^N$ \\
\texttt{single\_h} & $(0^{N-1},\frac12)$ \\
\texttt{single\_t} & $(0^{N-1},\frac13)$ \\
\texttt{bell\_h} & \texttt{bell}$+\frac12$ \\
\texttt{rand\_h} & \texttt{rand}$+\frac12$ \\
\texttt{first\_h} & $(\frac12,0^{N-1})$ \\
\texttt{early\_h} & $(\frac12,\frac12,0^{N-2})$ \\
\addlinespace
\multicolumn{2}{l}{\emph{Real profiles with heterogeneous fractions}}\\
\texttt{rand\_q} & \texttt{rand}$+n_i/d_i$ \\
\texttt{bell\_q} & \texttt{bell}$+n_i/d_i$ \\
\bottomrule
\end{tabular}
\end{table}

All experiments were conducted sequentially on a single machine with an
Intel Core i5-10600KF processor (4.10~GHz, 6 cores and 12 hardware
threads) and 32~GB of RAM. The implementation used Python~3.12.3 and
HiGHS~1.16.0 through its \texttt{highspy} interface. All computations
were single-threaded. A point query had a $60$-s limit. For real exact
fronts, this was a soft limit that did not interrupt an atomic LP solve,
and a hard $420$-s limit was imposed on the complete run.

\subsection{Equality-Boundary Computation}
\label{sec:boundary-experiments}

Section~\ref{sec:boundary} presented two algorithms for computing the
equality-zone boundary. The pushdown algorithm of
Theorem~\ref{thm:pushdown-boundary} has a polynomial worst-case
guarantee, while the direct memoized algorithm of
Section~\ref{subsec:direct-implementation} does not, since its explicit
state representation can have exponentially many states. The two
algorithms therefore differ in both worst-case guarantees and practical
performance. Table~\ref{tab:boundary-methods} reports their measured
running times.

\begin{table}[!tb]
\centering
\caption{Boundary-computation times on the \texttt{uniform} profile,
in seconds. A dash denotes not run.}
\label{tab:boundary-methods}
\begin{tabular}{lrrrr}
\toprule
Method & $N{=}16$ & $N{=}32$ & $N{=}64$ & $N{=}128$ \\
\midrule
Pushdown & $0.23$  & $101.1$ & ---    & --- \\
Direct   & $0.006$ & $0.037$ & $0.26$ & $1.50$ \\
\bottomrule
\end{tabular}
\end{table}

This difference is illustrated by the measurements at $N=32$, the
largest width for which both methods were run: the direct method is substantially faster
despite its exponential worst case. The pushdown implementation was not
run at larger widths, and its high cost is associated with summary
saturation and Python data-structure overhead. We therefore use the
direct method for the larger boundary experiments. Its stored
backpointers also recover an equality-class network of delay $\Deq$ and
size $\Cmax$, which yields an optimal exact-delay witness at the
boundary.

Across the benchmark profiles, direct boundary computation at $N=128$
took approximately $1.6$~s. These timings must not be interpreted as
complete-front running times.

\subsection{Zone-Wise Spectrum and Front Cardinalities}
\label{sec:spectrum-experiments}

We next examine how achievable delays are distributed among the
deficiency band, equality zone, and strict tail, and how this
distribution affects the cardinalities of the exact and budget fronts.
Every achievable delay contributes one point to the exact front, whose
cardinality is therefore $|\mathcal D(a)|$. For the budget
representation, we count only strict decreases of $\sbudget(D)$,
equivalently the points of $\mathcal P(a)$. Consequently, the budget
front can contain substantially fewer points than the exact front.

Table~\ref{tab:spectrum32} distributes the spectrum among the deficiency
band, the equality zone, and the strict tail at $N=32$. These three
zones partition the spectrum, so their entries also give the
zone-wise distribution of exact-front points. The last column gives
the budget-front cardinality.

\begin{table}[!tb]
\centering
\caption{Zone-wise spectrum and budget-front cardinalities at $N=32$.
The three zone entries sum to the spectrum cardinality. The last column
gives the budget-front cardinality.}
\label{tab:spectrum32}
\begin{tabular}{lrrrrr}
\toprule
Profile & Spectrum & Deficiency band & Equality zone & Strict tail & Budget \\
\midrule
\texttt{uniform}    & $27$  & $1$  & $26$  & $0$ & $27$ \\
\texttt{head}       & $30$  & $1$  & $29$  & $0$ & $30$ \\
\texttt{bell}       & $27$  & $1$  & $23$  & $3$ & $24$ \\
\texttt{late}       & $28$  & $0$  & $25$  & $3$ & $25$ \\
\texttt{rand}       & $27$  & $1$  & $26$  & $0$ & $27$ \\
\texttt{uniform\_h} & $27$  & $1$  & $26$  & $0$ & $27$ \\
\texttt{single\_h}  & $53$  & $1$  & $51$  & $1$ & $27$ \\
\texttt{single\_t}  & $53$  & $1$  & $51$  & $1$ & $27$ \\
\texttt{bell\_h}    & $27$  & $1$  & $23$  & $3$ & $24$ \\
\texttt{rand\_h}    & $27$  & $1$  & $26$  & $0$ & $27$ \\
\texttt{first\_h}   & $53$  & $2$  & $51$  & $0$ & $28$ \\
\texttt{early\_h}   & $53$  & $2$  & $51$  & $0$ & $28$ \\
\texttt{bell\_q}    & $30$  & $0$  & $21$  & $9$ & $21$ \\
\bottomrule
\end{tabular}
\end{table}

At $N=32$, two sources of budget-front reduction are visible.
Intermediate equality-zone delays increase the spectrum without adding
budget points. For \texttt{single\_h} and \texttt{single\_t}, the
equality zone accounts for $51$ of the $53$ achievable delays, whereas
the budget front contains only $27$ points.
The \texttt{bell} and \texttt{bell\_q} rows show a further reduction
caused by dominated strict-tail points. A common fractional offset by
itself need not enlarge the spectrum, as illustrated by \texttt{bell\_h}
and \texttt{rand\_h}.

The separation between the two fronts becomes substantial at larger
widths. For \texttt{rand\_q} at $N=128$, $5{,}536$ of the $5{,}818$
exact-front points correspond to intermediate equality-zone delays.
By Proposition~\ref{prop:intermediate-delay}, none of these delays adds
a budget-front point. Thus, our budget-front construction skips all
$5{,}536$ intermediate delays, whereas the exact front contains a point
for every one of them.

\subsection{Pointwise Baseline Evaluation}
\label{sec:baseline-point-evaluation}

We next evaluate front points independently, without using the zonal
front formulas. For budget queries, we compare Lin-DP for integer
profiles and the exact integer reduction for real profiles with the
general LP/search method. For exact-delay queries, we evaluate only the
general LP/search method. Table~\ref{tab:lp-compare} reports the median
total running time per profile over the applicable profile families.
The dashes indicate that Lin-DP computes budget fronts rather than
exact-delay fronts. At $N=16$, resource-limited LP queries occur in every
front/profile aggregate.

\begin{table}[!tb]
\centering
\caption{Pointwise evaluation without zonal front formulas, in seconds.
Entries are median total running times per profile, accumulated over
the evaluated delays for that profile. Lin-DP is used only for budget
queries.}
\label{tab:lp-compare}
\begin{tabular}{lrrrr}
\toprule
& \multicolumn{2}{c}{$N{=}8$} &
  \multicolumn{2}{c}{$N{=}16$} \\
\cmidrule(lr){2-3}\cmidrule(lr){4-5}
Front $\times$ Profile & Lin-DP & LP & Lin-DP & LP \\
\midrule
Budget $\times$ integer
  & $<0.01$ & $0.16$ & $6.2$  & $126$ \\
Exact $\times$ integer
  & --- & $0.48$ & --- & $139$ \\
Budget $\times$ real
  & $<0.01$ & $0.11$ & $3.1$  & $131$ \\
Exact $\times$ real
  & --- & $0.46$ & --- & ---\textsuperscript{a} \\
\bottomrule
\end{tabular}

\raggedright
\textsuperscript{a}The LP timing at $N=16$ is not reported because
queries at intermediate real delays exhausted the resource limit.
\end{table}

The running time of a Lin-DP query can grow rapidly with the delay
budget. For the integer \texttt{head} profile at $N=32$, it increases
from $0.01$~s at $D=6$ to $28.5$~s at $D=14$ in the deficiency band.

\subsection{Complete Front Computation with Zonal Algorithms}
\label{sec:quadrant-experiments}

We now compute complete fronts using the specialized algorithms
developed for each zone. The equality boundary
and its witnesses are computed by the direct implementation, while the
equality lattice and strict tail are handled by specialized formulas
and dynamic programs. Only the deficiency band and unresolved
intermediate real delays still require separate query algorithms.

Every returned network is independently replayed to check its validity,
size, and delay. Replay verifies the witness but does not establish its
optimality. Optimality follows from the applicable zonal theorem, the
Lin-DP exactness premise, or the general LP/search certificate.
Unresolved points are not counted as completed fronts.

Table~\ref{tab:quadrants} reports complete-front running times. The
integer exact-delay, integer budget, and real budget fronts are all
completed through $N=128$. Exact real fronts are substantially harder
and remain incomplete at larger widths.

\begin{table*}[!t]
\centering
\caption{Zonal front-computation time in seconds. Entries give the
median and maximum over the completed fronts in each front/profile
category. A dash means that no front without unresolved points was
obtained within the resource limits.}
\label{tab:quadrants}
\begin{tabular}{llrrrrr}
\toprule
Front & Profile & $N{=}8$ & $N{=}16$ & $N{=}32$ & $N{=}64$ &
$N{=}128$ \\
\midrule
Budget & Integer
  & $<0.01$ & $0.01$--$0.02$ & $0.10$--$0.24$ & $0.7$--$5.5$ &
  $5.4$--$54$ \\
Exact & Integer
  & $<0.01$ & $0.02$--$0.03$ & $0.15$--$0.37$ & $1.0$--$8.7$ &
  $8.4$--$113$ \\
Budget & Real
  & $<0.01$ & $0.03$--$0.04$ & $0.24$--$0.39$ & $2.7$--$6.7$ &
  $21$--$63$ \\
Exact & Real
  & $0.2$--$1.5$ & $3$--$76$\ & --- & --- & --- \\
\bottomrule
\end{tabular}
\end{table*}

\paragraph{Integer profiles}
All $25$ budget fronts and all $25$ exact-delay fronts completed with
no unresolved points and without LP calls. In the deficiency band, budget
queries are converted into exact-delay values and witnesses using
strict decrease in~\eqref{eq:integer-deficiency-monotonicity} and
identity~\eqref{eq:integer-deficiency-budget}.

\paragraph{Budget front, real profiles}
All $35$ fronts completed with no unresolved points and without LP calls.
Deficiency-band queries are transformed by the exact integer reduction
of Theorem~\ref{thm:budget-level-rounding} and then evaluated by the
same integer Lin-DP implementation.

\paragraph{Exact front, real profiles}
All seven fronts completed at $N=8$, and five completed at $N=16$.
No front without unresolved points was obtained for $N\ge32$.
Consequently, real exact-delay computation retains the LP bottleneck
observed in the pointwise baseline.

\subsection{Budget Fronts with Heterogeneous Fractional Arrivals}
\label{sec:stress-experiments}

We next evaluate the complete budget-front construction on profiles
whose inputs have different fractional arrival times. The goal is to
test whether the zonal computation remains practical when the delay
spectrum is less structured. Table~\ref{tab:stress} reports running
times and the numbers of unresolved points. These points occur only in
the deficiency band, where a Lin-DP query exhausts its resource budget.
A time associated with unresolved points is not a completed-front
running time.

\begin{table}[!tb]
\centering
\caption{Budget-front computation for heterogeneous-fraction profiles,
in seconds. Parentheses give the number of unresolved deficiency-band
points.}
\label{tab:stress}
\begin{tabular}{lrrrrr}
\toprule
Profile & $N{=}8$ & $N{=}16$ & $N{=}32$ & $N{=}64$ & $N{=}128$ \\
\midrule
\texttt{rand\_q}
  & $0.01$ & $0.09$ & $506$ ($18$) & $6.5$ & $2095$ ($91$) \\
\texttt{bell\_q}
  & $0.01$ & $0.89$ & $1.05$ & $172$ & $1370$ ($55$) \\
\bottomrule
\end{tabular}
\end{table}

The running time is not determined by arrival-time span alone. For
\texttt{rand\_q} at $N=64$, the largest arrival time is $63.50$, but
$\Deq=65.50$ leaves an empty deficiency band and the budget computation
takes $6.5$~s with no unresolved points. At $N=128$, the largest arrival time
is only $28.67$, but the deficiency band contains $91$ points. The run
takes $2095$~s and leaves all $91$ points unresolved.

The real exact fronts show the same dependence on the deficiency
band. The runs with a nonempty band, namely \texttt{rand\_q} at
$N=16,32$ and \texttt{bell\_q} at $N=16$, exceeded the $420$-s limit.
The runs with an empty band, namely \texttt{rand\_q} at $N=64$ and
\texttt{bell\_q} at $N=32$, completed within seconds without LP calls.

A zone-wise breakdown further localizes the cost. For the integer
\texttt{bell} profile at $N=64$, the strict-tail dynamic program and
the deficiency-band Lin-DP queries account for approximately $7.7$~s
of the $8.3$~s total. Recovering the equality-lattice witness chain
takes approximately $0.3$~s. These results show that heterogeneous
fractions alone do not determine practicality. The decisive factor is
the difficulty of deficiency-band queries. Empty or easy bands lead to
fast completion, while difficult queries dominate running time and can
leave the front incomplete.

Overall, the zonal construction makes integer exact-delay, integer
budget, and real budget front computation practical through $N=64$.
The remaining bottleneck is exact real computation, especially
deficiency-band and intermediate queries.

\section{Post-Route Evaluation of Front-Derived Networks}
\label{sec:postroute}

The preceding experiments evaluate computation in the unit-delay model.
We now examine how the resulting networks behave after technology mapping
and place-and-route. The goal is not to establish physical optimality
but to assess whether the structural fronts provide useful
profile-dependent candidates and how they compare with classical prefix
networks. We pay particular attention to intermediate points in the
equality zone and strict-tail points, which are dominated in the
unit-delay size--delay model but may offer useful post-route area--delay
trade-offs.

\subsection{Flow and Profile Set}
\label{sec:postroute-setup}

We consider \texttt{uniform} and five nonuniform profile families. The
\texttt{ramp-up} and \texttt{ramp-down} profiles are defined by
$a_i=\lfloor i/2\rfloor$ and $a_i=\lfloor(N-1-i)/2\rfloor$, respectively.
They contain the same arrival-time values in opposite bit orders. In
\texttt{block}, the central $\lfloor N/3\rfloor$ inputs have arrival time
$\max(5,\lfloor N/4\rfloor)$ and the remaining inputs arrive at zero. In
\texttt{spike-first}, input $a_0$ arrives at $\max(6,N-2)$ and all other
inputs arrive at zero. Finally, \texttt{PR-random} consists of independent
uniform draws from $[0,2N/3)$ rounded to four decimal places, with a fixed
seed for each width. We use the label \texttt{PR-random} to distinguish this
profile from \texttt{rand\_q} in Table~\ref{tab:profiles}.

We evaluate networks produced by the front constructions developed above.
For integer profiles, we use both exact-delay and budget fronts. For
\texttt{PR-random}, we compute the complete exact-delay front at $N=16$
using the general LP/search method. At $N=32$, we use the real budget-front
construction from Section~\ref{sec:bounded-span}. Because of the
computational resource limits, \texttt{PR-random} is excluded at $N=64$,
giving $34$ profile--width--PDK cases in total. A
network shared by the exact-delay and budget representations undergoes only
one physical evaluation.

Each witness is emitted as structural Verilog and checked for functional
equivalence to a behavioral adder using Yosys SAT. Technology mapping uses
ABC with the command sequence \texttt{strash; dch; map}. The mapper itself
is static and does not receive the arrival profile. Per-input arrival
constraints are then applied with a scale of $0.1$~ns per unit-delay tick,
and the resulting SDC constraints drive the full OpenROAD flow, including
timing repair, placement, and routing. We use Nangate45 and ASAP7 and report
post-route area and critical-path delay. Only networks passing mapping,
functional equivalence, and the complete physical flow are included.

The same flow and a $10$-ns clock period are used for every network. No
input driving cell or output load is specified, and die dimensions are
chosen to keep utilization comparable within a given width. Consequently,
the experiment isolates topology effects under a deliberately simple
physical setup rather than reproducing a production timing-closure flow.
Absolute delays are compared only within a PDK. All Pareto statements in
this section mean nondomination \emph{within the evaluated set}.

\subsection{Classical Networks Under Nonuniform Arrivals}
\label{sec:postroute-classical}

We first compare the front-derived networks with standard topologies,
particularly the commonly used ripple and Brent--Kung (BK). Ripple has
the minimum possible cell count, so it is naturally Pareto-nondominated
in the uniform case because of its small area, despite being the
slowest standard topology. Its post-route nondomination in all $34$ cases
at $N=16,32,64$ is therefore not surprising by itself. More interesting is that it remains competitive on
critical-path delay under nonuniform arrivals.

\begin{figure}[!t]
\centering
\includegraphics[width=\textwidth]{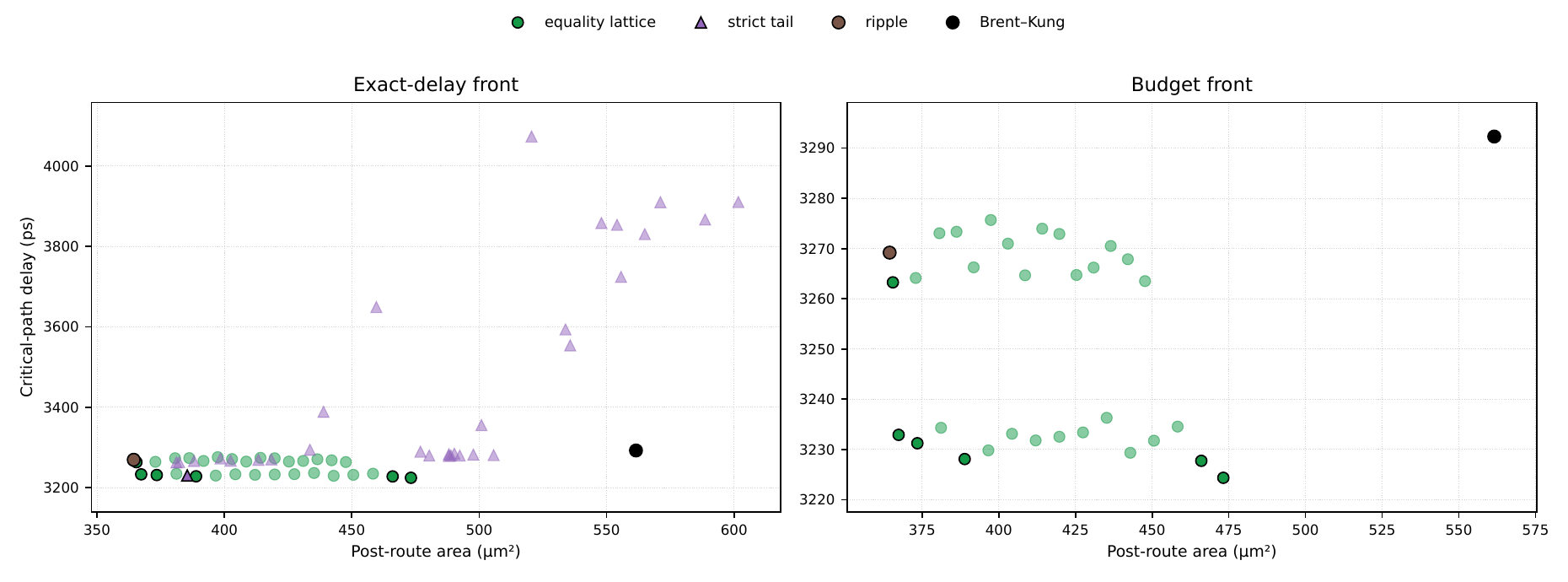}
\caption{Post-route area--delay points for \texttt{ramp-up} at $N=64$ in
Nangate45. The left panel contains
the exact-front networks and the right panel the budget-front
networks. The panels use independent axis scales. Green circles denote
equality-lattice points and purple
triangles strict-tail points. Dominated points are faded. Black outlines
identify post-route nondominated points computed separately within each
panel. Ripple has both smaller area and smaller delay than BK, while other
front-derived networks provide additional trade-offs. Sklansky
($857.05$~$\mu$m$^2$, $3418.64$~ps) and Kogge--Stone
($1331.06$~$\mu$m$^2$, $3408.25$~ps) lie outside the displayed area
range.}
\label{fig:postroute-rampup}
\end{figure}

The mirror pair \texttt{ramp-up}/\texttt{ramp-down} makes this delay
behavior particularly clear. Although the two profiles contain the same
arrival values in opposite bit orders, they favor different topologies.
On \texttt{ramp-up}, late higher-index inputs traverse only the
remaining part of the ripple cascade, so ripple improves both area and
critical-path delay relative to BK in both PDKs. On \texttt{ramp-down},
late lower-index inputs can influence almost the entire cascade, and
ripple fails to dominate BK in all six width--PDK cases. This asymmetry
follows directly from the ripple delay formula
\eqref{eq:ripple-delay}--\eqref{eq:emin}.
Figure~\ref{fig:postroute-rampup} illustrates these trade-offs on
\texttt{ramp-up} at $N=64$.

BK is often used as a default topology because it offers a balanced
trade-off between depth and area. Under nonuniform arrivals, however,
it was post-route nondominated in only $21$ of the $34$ cases.
Table~\ref{tab:postroute-bk} compares ripple and front-derived networks
relative to BK and shows where each improves area or delay.
Front-derived networks also dominate BK in cases where ripple does not.
On \texttt{ramp-down} at $N=64$, however, no front-derived network
dominated BK. Thus, no topology is uniformly preferable: the useful
choice depends on the arrival profile, PDK, and width.

The \texttt{PR-random} example at $N=16$ further illustrates the
technology dependence of this comparison. BK was nondominated in Nangate45
but was dominated by seven front-derived networks in ASAP7.
Figure~\ref{fig:postroute-pr-random} compares the two cases.

\begin{table}[!t]
\centering
\small
\setlength{\tabcolsep}{4pt}
\caption{Post-route area and delay changes relative to Brent--Kung at
$N=32$ and $N=64$. Positive values indicate improvement. For each case,
the front-derived network is the non-reference candidate with
the smallest post-route area--delay product. Both front-derived changes
refer to the same network.}
\label{tab:postroute-bk}
\begin{tabular}{lllrrrr}
\toprule
& & & \multicolumn{2}{c}{Ripple change vs. BK, \%} &
\multicolumn{2}{c}{Front change vs. BK, \%}\\
\cmidrule(lr){4-5}\cmidrule(lr){6-7}
$N$ & Profile & PDK & Area & Delay & Area & Delay\\
\midrule
$32$ & \texttt{ramp-up} & Nangate45
  & $+32.1$ & $+1.7$ & $+31.1$ & $+3.0$\\
$32$ & \texttt{ramp-up} & ASAP7
  & $+20.5$ & $+0.1$ & $+20.3$ & $0.0$\\
$32$ & \texttt{ramp-down} & Nangate45
  & $+32.1$ & $-34.7$ & $+11.8$ & $-3.6$\\
$32$ & \texttt{ramp-down} & ASAP7
  & $+20.5$ & $-27.5$ & $+7.0$ & $-3.7$\\
$32$ & \texttt{PR-random} & Nangate45
  & $+32.1$ & $-8.9$ & $+30.7$ & $-8.6$\\
$32$ & \texttt{PR-random} & ASAP7
  & $+20.5$ & $-7.1$ & $+18.0$ & $-4.2$\\
\midrule
$64$ & \texttt{ramp-up} & Nangate45
  & $+35.1$ & $+0.7$ & $+34.6$ & $+1.8$\\
$64$ & \texttt{ramp-up} & ASAP7
  & $+31.2$ & $+2.0$ & $+31.0$ & $+1.9$\\
$64$ & \texttt{ramp-down} & Nangate45
  & $+35.1$ & $-50.9$ & $+33.8$ & $-49.7$\\
$64$ & \texttt{ramp-down} & ASAP7
  & $+31.2$ & $-43.6$ & $+9.4$ & $-6.4$\\
\bottomrule
\end{tabular}
\end{table}

\subsection{Post-Route Relevance of Exact-Delay Points Outside the
Structural Pareto Front}
\label{sec:postroute-intermediate}

\begin{figure}[!t]
\centering
\includegraphics[width=\textwidth]{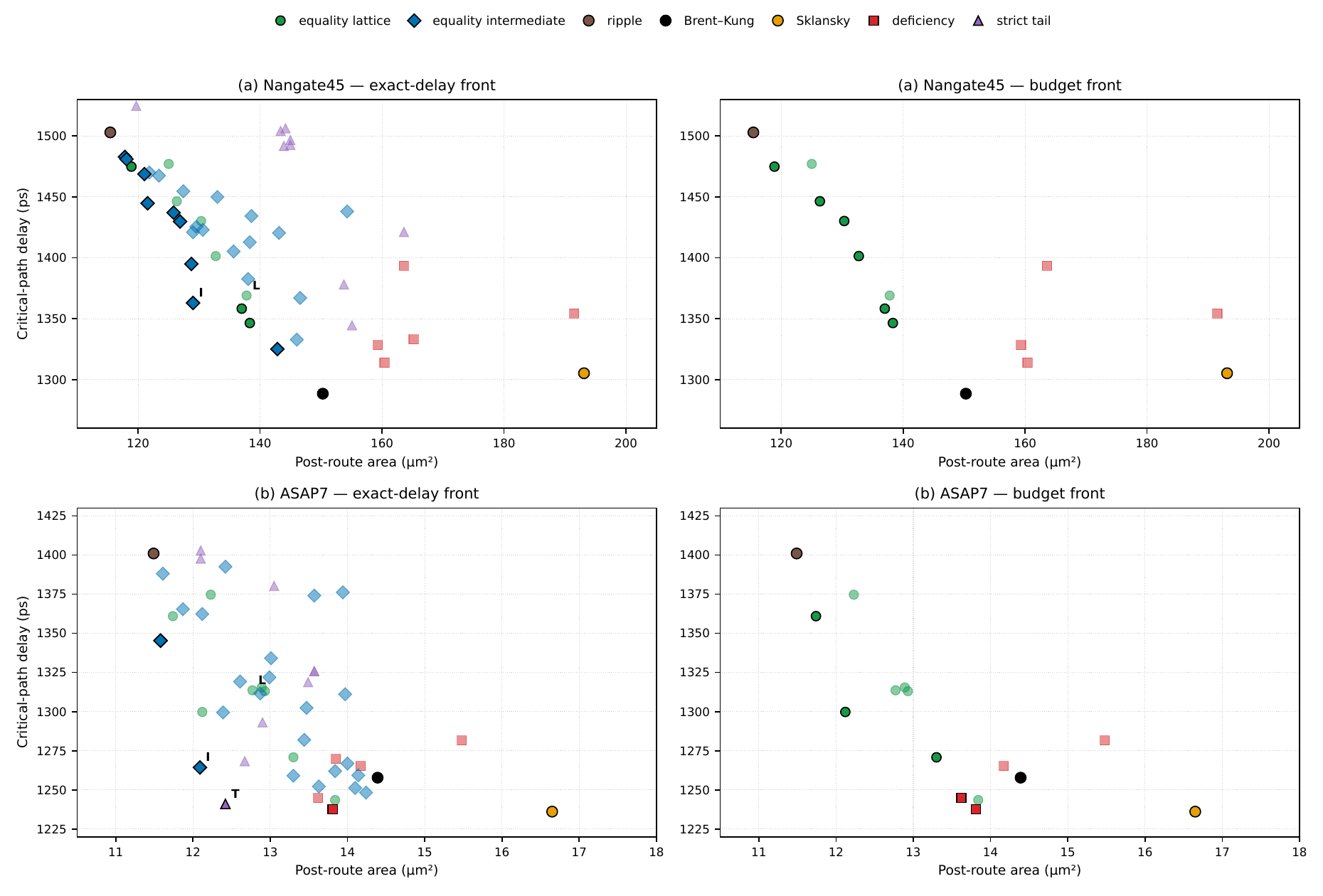}
\caption{Post-route area--delay points for \texttt{PR-random} at $N=16$.
(a) Nangate45. (b) ASAP7. Each row shows the exact-delay front on the
left and the budget front on the right. Dominated points are faded.
Black outlines identify post-route nondominated points computed
separately within each panel. The markers $L$ and $I$ identify the
lattice/intermediate pair described in the text.
The marker $T$ denotes the strict-tail network at $D=23.0914$ in ASAP7.
Kogge--Stone lies outside the displayed area range in both PDKs:
$242.59$~$\mu$m$^2$, $1275.31$~ps in Nangate45 and
$21.49$~$\mu$m$^2$, $1219.16$~ps in ASAP7.}
\label{fig:postroute-pr-random}
\end{figure}

The exact real front also supplies candidates that cannot be recovered
from the budget representation alone. For \texttt{PR-random} at $N=16$,
the exact front has $47$ points: five in the deficiency band,
nine on the equality lattice, $24$ at intermediate equality-zone delays,
and nine in the strict tail. The budget front has only $13$
points. Every exact and budget witness was independently replayed in the
unit-delay model before physical evaluation.
Figure~\ref{fig:postroute-pr-random} contrasts the two fronts after
place-and-route in Nangate45 and ASAP7.

Intermediate points are dominated for the structural budget objective by
the preceding equality-lattice point. This structural dominance does not
necessarily survive technology mapping and routing. Among the $24$
intermediate networks, nine were post-route Pareto-nondominated in
Nangate45 and three were nondominated in ASAP7. Thus, the exact front
provides a richer candidate pool for physical design-space exploration,
even where the budget front is a complete representation of the
structural objective.

The lattice network $L$ has delay $16.3942$, while the intermediate
network $I$ has delay $17.0914$. Both contain $21$ cells, so $L$
strictly dominates $I$ in the unit-delay model. After place-and-route,
however, $I$ has both smaller area and smaller delay in each PDK, as
shown in Figure~\ref{fig:postroute-pr-random}. This reversal motivates
retaining intermediate exact-delay points when the resulting networks
are intended for subsequent technology-dependent optimization.

The strict tail is necessary for a complete exact-delay spectrum, but its
points are dominated by ripple for the structural budget objective. The
physical results support using these two objectives differently. Across
the cases at $N=16,32,64$, only five of the $180$ exact-front strict-tail
network evaluations remained post-route Pareto-nondominated. Two occurred at $N=16$ and three
at $N=64$. No strict-tail network was nondominated at $N=32$. The three
exceptions at $N=64$ occurred on \texttt{ramp-up}, at $D=67$ in Nangate45
and at $D=71$ and $D=82$ in ASAP7. The strict tail therefore remains
primarily relevant to exact-delay characterization in these experiments,
whereas the equality lattice and intermediate points supply most of the
useful physical trade-offs. The network marked $T$ in
Figure~\ref{fig:postroute-pr-random} is one exception at $N=16$: at
$D=23.0914$, it reduces area by $13.7\%$ and delay by $1.3\%$ relative to
BK in ASAP7.

Overall, structural dominance alone is not a reliable filter for
post-route design-space exploration.

Additional per-profile results, tool settings, arrival-profile plots,
all exact and budget post-route figures, and the equivalence/replay logs
are provided in the code repository.

\section{Conclusion}
\label{sec:conclusion}

This work proposed a zonal decomposition of exact-delay and budget
fronts for prefix networks with nonuniform real arrival profiles.
The decomposition accounts for two features absent from the zero-arrival
setting: nonuniform arrivals can create a strict tail beyond the ripple
delay, while real-valued arrivals can introduce intermediate delays
within the equality zone. We developed a polynomial-time algorithm for
the equality-zone boundary and explicit formulas for equality-lattice
fronts and their optimal attaining networks. Dedicated constructions
handle the integer and real strict tails, while deficiency-band queries
use Lin-DP.

When the arrival-time span is fixed or grows at most logarithmically
with $N$, the complete exact-delay and budget fronts for integer
profiles and the complete budget front for real profiles can be computed
in polynomial time. These polynomial-time results assume the exactness
of Lin-DP for nonuniform integer profiles. On the benchmark set of five
integer and seven shared-offset real profile families from
Table~\ref{tab:profiles}, complete integer exact-delay, integer budget,
and real budget fronts
were computed through $N=64$, with a worst observed running time of
less than nine seconds. The resulting fronts allow designers to explore
profile-specific size--delay trade-offs and select structurally optimal
attaining networks.

Future work will focus on extending these guarantees. Proving the
nonuniform integer exactness premise for Lin-DP would make the
bounded-span results unconditional. Specialized algorithms for real
deficiency-band and intermediate exact-delay points could replace the
general LP/search fallback and remove this bottleneck from the
computation of complete real exact-delay fronts. A further goal is to
establish polynomial-time guarantees for arbitrary arrival-time spans.

Post-route experiments in two PDKs show that the dependence of
prefix-network performance on the arrival profile largely persists after
technology mapping and place-and-route. For some nonuniform profiles,
the ripple cascade was among the fastest evaluated networks, whereas
multiple front-derived networks dominated BK. Together with fast
structural-front computation, these findings support a two-stage design
flow: compute the structural fronts, physically evaluate their attaining
networks, and construct empirical post-route area--delay fronts for
profile-specific topology selection.

\section*{Content Generated by AI}
The authors used Kimi Code (Moonshot AI) to assist with developing
mathematical results and proofs in Sections~IV--VIII and the associated
appendices, as well as with LaTeX formatting and bibliographic editing.
All technical content and final wording were reviewed by the authors, who
take full responsibility for the paper.

\bibliographystyle{plainnat}
\bibliography{main}

\clearpage
\section*{Appendices}
\addcontentsline{toc}{section}{Appendices}
\appendix
\newcommand{\mainref}[1]{\ref{#1}}
\newcommand{\maineqref}[1]{\eqref{#1}}
% Full appendix shared by the arXiv and supplementary versions.
% Insert after \appendix. The wrapper must define \mainref and \maineqref.

\section{Structural Lemmas for the Equality Class}
\label{app:z-structure}

Throughout the appendix, profiles may have arbitrary nonnegative real
entries unless stated otherwise. For a profile $p$, write
$\Lambda(p):=\Drip(p)$. Let $o_x:=L(x,0)$ be the level of output $x$,
and let $d_T(v)$ be the depth of leaf $v$ in an ordered full binary tree
$T$, where the root has depth zero.

\subsection{Last-Output Tree and the Ladder Inequality}

Unrolling the level recurrence for a cell $(x,y)$ gives its cascade
tree $T$. The root is $(x,y)$, and the children of a node $(u,v)$ are
$(u,z)$ and $(z-1,v)$, where $z=\last(u,v)$. The leaves are diagonal
cells. Since the intervals of the two children partition the interval
of their parent, the tree of $(x,y)$ has exactly $x-y+1$ leaves, counted
with multiplicity, and
\begin{equation}
L(x,y)=\max_{y\le v\le x}\bigl(a_v+d_T(v)\bigr).
\label{eq:app-z-path-tree}
\end{equation}

\begin{lemma}[Last-output tree]
\label{lem:app-z-lasttree}
Let $T$ be the cascade tree of the last output $(N-1,0)$ of a network
$M$. Then
\[
\begin{gathered}
o_{N-1}=\max_{0\le v<N}\bigl(a_v+d_T(v)\bigr)\le\D(M,a),\\
\cells(M)\ge 2N-2-d_T(0).
\end{gathered}
\]
\end{lemma}

\begin{proof}
The first assertion is a special case of~\eqref{eq:app-z-path-tree}.
Internal nodes of $T$ correspond to pairwise distinct cells: their
intervals are either disjoint or nested, and the interval strictly
shrinks along every edge. A full binary tree with $N$ leaves has $N-1$
internal nodes.

All $d_T(0)$ internal nodes on the path from the root to leaf $0$ are
output cells $(x,0)$ in pairwise distinct rows. The remaining
$N-1-d_T(0)$ mandatory output cells of the network do not occur in the
tree. Hence the network contains at least
$(N-1)+(N-1-d_T(0))$ cells.
\end{proof}

\begin{lemma}[Depth of the leftmost leaf]
\label{lem:app-z-leftleaf}
For every ordered full binary tree $T$ with $N$ leaves,
\[
d_T(v)+v\ge d_T(0)+1\qquad(1\le v<N).
\]
Consequently, for the last-output tree,
\begin{equation}
o_{N-1}\ge d_T(0)+\emin(a).
\label{eq:app-z-leftleaf-delay}
\end{equation}
\end{lemma}

\begin{proof}
We induct on the tree. If $v$ belongs to the left subtree $T_0$, the
claim follows directly from the induction hypothesis, since all depths
increase by one. If $v$ belongs to the right subtree and the left
subtree has $k$ leaves, then $v\ge k$ and $d_{T_0}(0)\le k-1$.
Therefore,
\[
d_T(v)+v\ge1+k\ge d_{T_0}(0)+2=d_T(0)+1.
\]
For~\eqref{eq:app-z-leftleaf-delay}, use leaf $0$ separately and the
proved inequality for $v\ge1$:
\[
o_{N-1}\ge a_v+d_T(v)
\ge d_T(0)+a_v-v+1.
\]
Taking the maximum over $v$ completes the proof.
\end{proof}

\begin{theorem}[Generalized Snir bound and ladder inequality]
\label{thm:app-z-snir-l1s}
For every valid network $M$ and every profile
$a\in\mathbb R_{\ge0}^N$,
\begin{equation}
\begin{gathered}
\cells(M)+\D(M,a)\ge f(a),\\
\D(M,a)-o_{N-1}\le\defm(M,a).
\end{gathered}
\label{eq:app-z-snir-l1s}
\end{equation}
\end{theorem}

\begin{proof}
Adding the bounds of Lemmas~\ref{lem:app-z-lasttree}
and~\ref{lem:app-z-leftleaf} gives
\[
\cells(M)+o_{N-1}
\ge2N-2+\emin(a)=f(a).
\]
Since $\D(M,a)\ge o_{N-1}$, this implies the generalized Snir bound.
Moreover,
\[
\begin{aligned}
&\defm(M,a)-\bigl(\D(M,a)-o_{N-1}\bigr)\\
&={}\cells(M)+o_{N-1}-f(a)\ge0,
\end{aligned}
\]
which is the second inequality.
\end{proof}

In particular, the last output of an equality-class network has level
equal to the overall delay. We define the \emph{slack} of a network by
\begin{equation}
\begin{aligned}
\operatorname{slack}(M,a)
&:={}\defm(M,a)-\bigl(\D(M,a)-o_{N-1}\bigr)\\
&={}\cells(M)+o_{N-1}-f(a)\ge0.
\end{aligned}
\label{eq:app-z-slack}
\end{equation}
We also write $\operatorname{gap}(M,a):=\D(M,a)-o_{N-1}$, so that
$\operatorname{slack}(M,a)
=\defm(M,a)-\operatorname{gap}(M,a)$.

\subsection{Appending the Last Row}

Let $M$ have width $N\ge2$, let $M'$ be its residual network of width
$N-1$, let $a'$ be the truncated profile, and let $t$ be the number of
internal cells in the last row. Set
\[
\begin{gathered}
d':=\D(M',a'),\qquad \ell:=\Lambda(a'),\\
g:=\Drip(a)-\Lambda(a')\ge1,
\end{gathered}
\]
\[
\Delta\D:=\D(M,a)-d',\qquad O:=o_{N-1}.
\]
The ripple recurrence gives
\begin{equation}
g=1+\max\{a_{N-1}-\ell,0\}.
\label{eq:app-z-ripple-jump}
\end{equation}

\begin{lemma}[Attachment identity]
\label{lem:app-z-attach}
In the above notation,
\[
\defm(M,a)=\defm(M',a')+t+\Delta\D-g.
\]
\end{lemma}

\begin{proof}
We have $\cells(M)=\cells(M')+t+1$ and $f(a)=f(a')+1+g$. Substitution
into the definition of deficiency proves the identity.
\end{proof}

\begin{lemma}[Counting bounds]
\label{lem:app-z-cellcount}
The following statements hold.
\begin{enumerate}
\item $\cells(M)\ge N-1+t$ and $\D(M,a)=\max\{d',O\}$.
\item If $\defm(M,a)\le1$, then $\D(M,a)\le\Drip(a)$.
\item If $\defm(M,a)=s\ge1$, then
$\D(M,a)\le\Drip(a)+s-1$.
\end{enumerate}
\end{lemma}

\begin{proof}
The size bound follows from the output cell in each row
$1,\ldots,N-1$; the delay identity follows because the last row adds
only the output $O$.

For part 3, write
\[
\D(M,a)=(N-1)+\Drip(a)+s-\cells(M).
\]
If $\D(M,a)\ge\Drip(a)+s$, then $\cells(M)\le N-1$. Thus $M$ is the
ripple network and has delay $\Drip(a)$, a contradiction. Part 2 follows
by the same calculation: $\D(M,a)\ge\Drip(a)+1$ would imply
$\cells(M)\le N-1$.
\end{proof}

\begin{lemma}[Last row of an equality-class network]
\label{lem:app-z-eqlastrow}
If $\defm(M,a)=0$ and $t\ge1$, then
\[
g=t=1,\qquad \defm(M',a')=0,\qquad \Delta\D=0.
\]
The unique internal cell of the last row has an active companion in the
residual network.
\end{lemma}

\begin{proof}
If $g>1$, then $a_{N-1}=\ell+g-1$, and the chain in the last row gives
$O\ge t+1+a_{N-1}=t+\ell+g$. Consequently,
\[
\begin{aligned}
\defm(M,a)
&\ge(N-1+t)+(t+\ell+g)-\bigl((N-1)+\ell+g\bigr)\\
&=2t>0.
\end{aligned}
\]
Hence $g=1$. The attachment identity becomes
$0=\defm(M',a')+t+\Delta\D-1$. Since $\defm(M',a')$, $t-1$, and
$\Delta\D$ are nonnegative, all three equalities follow. The companion
is active by validity of the matrix.
\end{proof}

\subsection{Slabs, Companions, and the Boundary Window}

Suppose that the last row contains internal cells in columns
$y_1<\cdots<y_t$, and set $y_{t+1}:=N-1$. Define
\[
c_j:=L(N-1,y_j),\qquad h_j:=o_{y_j-1},
\]
\[
p_j:=L(y_{j+1}-1,y_j)\quad(1\le j<t),\qquad
q:=L(N-2,y_t).
\]
Then
\begin{equation}
\begin{gathered}
c_j=1+\max\{c_{j+1},p_j\}\quad(1\le j<t),\\
c_t=1+\max\{a_{N-1},q\},
\end{gathered}
\label{eq:app-z-chain-levels}
\end{equation}
\begin{equation}
O=1+\max\{c_1,h_1\}.
\label{eq:app-z-last-chain}
\end{equation}

\begin{lemma}[Slab law]
\label{lem:app-z-slab}
Let $t\ge1$. For every $1\le j\le t$ and $1\le w<y_j$, the number $k$
of internal cells of $M$ in the rectangle
$[y_{j+1}-1,N-2]\times[1,w]$ satisfies
\[
k\le\operatorname{slack}(M,a).
\]
\end{lemma}

\begin{proof}
Set $R:=y_{j+1}-1$ and delete from $M$ all $k$ cells in the slab
\[
S:=\{(x,v)\in M:R\le x\le N-2,\ 1\le v\le w\}.
\]
Denote the result by $X$. To check validity, consider a remaining cell
$(x,v)$ and let $u$ be its next source in $X$. If $v=0$, its companion
$(u-1,0)$ is an output and hence remains active. If $v\ge1$ and $x<R$,
neither its row nor the companion row has changed. If $v\ge1$ and
$R\le x\le N-2$, then $v>w$; the next source is unchanged, and the
companion has column $v>w$, so it has not been deleted. The last row is
unchanged. For its cell $(N-1,y_i)$, the companion row is smaller than
$R$ when $i<j$, whereas the companion column is at least $y_j>w$ when
$i\ge j$. Thus all required companions remain active.

The last-output level is also unchanged. Indeed, $h_1$ is computed in
rows smaller than $R$. The recurrence for $c_1$ uses the last row and
the pocket trees $T(y_{i+1}-1,y_i)$. For $i<j$, all rows of such a tree
are smaller than $R$; for $i\ge j$, all its columns are at least
$y_i\ge y_j>w$. Therefore no node of these trees was deleted, and
$c_1(X)=c_1(M)$. Equation~\eqref{eq:app-z-last-chain} now gives
$O(X)=O(M)$.

Apply the ladder inequality to $X$ and use~\eqref{eq:app-z-slack}:
\[
O(X)\ge f(a)-\cells(X)=f(a)-\cells(M)+k.
\]
On the other hand,
$O(M)=f(a)-\cells(M)+\operatorname{slack}(M,a)$. Since $O(X)=O(M)$, we
obtain $k\le\operatorname{slack}(M,a)$.
\end{proof}

\begin{theorem}[Extremality of companions]
\label{thm:app-z-companion}
If $\operatorname{slack}(M,a)=0$ and $t\ge1$, then for every
$1\le j\le t$, row $y_{j+1}-1$ has no internal cells to the left of
$y_j$. Thus, if $y_{j+1}\ge y_j+2$, the companion
$(y_{j+1}-1,y_j)$ is the leftmost internal cell of its row; if
$y_{j+1}=y_j+1$, row $y_j$ has no internal cells.
\end{theorem}

\begin{proof}
For $y_j\ge2$, apply the slab law with $w=y_j-1$: the specified
rectangle is empty. The case $y_j=1$ is immediate. Validity of
$(N-1,y_j)$ makes the companion $(y_{j+1}-1,y_j)$ active; for an empty
pocket, the companion row is $y_j$.
\end{proof}

A network with
$\defm(M,a)=\operatorname{gap}(M,a)=\delta>0$ is called
\emph{$\delta$-boundary}. At this point $\delta$ need not be an integer.
For such a network, define
\begin{equation}
K:=d'-\delta-1.
\label{eq:app-z-window-anchor}
\end{equation}

\begin{lemma}[Arithmetic of a boundary network]
\label{lem:app-z-boundary-arithmetic}
Every $\delta$-boundary network with $\delta>0$ satisfies the following.
\begin{enumerate}
\item $\D(M,a)=d'$ and $g=1$;
\item $\defm(M',a')=\delta-t+1$, and in particular $t\le\delta+1$;
\item $\max\{c_1,h_1\}=K$, together with
\[
h_1\le K,\qquad c_j\le K-j+1,\qquad p_j\le K-j,
\]
\[
\max\{a_{N-1},q\}\le K-t;
\]
\item $h_j\ge K+j-1$ for $2\le j\le t$, and $o_{N-2}\ge K+t$.
\end{enumerate}
\end{lemma}

\begin{proof}
1. Since $\operatorname{gap}(M,a)=\delta>0$, we have $O<\D(M,a)$ and
therefore $\D(M,a)=d'$. Suppose that $a_{N-1}>\ell$. Then
$O\ge1+a_{N-1}$. If $\delta\le1$, Lemma~\ref{lem:app-z-cellcount}
gives $\D(M,a)\le\Drip(a)=1+a_{N-1}$, and hence
$O=\D(M,a)-\delta<1+a_{N-1}$, a contradiction. If $\delta>1$, the same
lemma gives
$\D(M,a)\le\Drip(a)+\delta-1=a_{N-1}+\delta$, so $O\le a_{N-1}$, again
contradicting $O\ge1+a_{N-1}$. Thus $a_{N-1}\le\ell$ and $g=1$.

2. Substitute $\Delta\D=0$ and $g=1$ into the attachment identity.
Nonnegativity of the residual deficiency gives $t\le\delta+1$.

3. Zero slack means $O=f(a)-\cells(M)$. Using $g=1$,
$\cells(M)=\cells(M')+t+1$, and part 2 yields $O=d'-\delta$. Therefore
$\max\{c_1,h_1\}=O-1=K$. The upper bounds for $c_j,p_j,q$ follow from
the recurrences~\eqref{eq:app-z-chain-levels} and the strict decrease of
levels along the source chain.

4. For $1\le j\le t$, delete the first $j$ internal cells of the last
row; the resulting network $M^{(j)}$ remains valid. Zero slack of the
original network and the ladder inequality for $M^{(j)}$ give
\[
o_{N-1}(M^{(j)})\ge K+1+j.
\]
If $j<t$, the new last output is $1+\max\{c_{j+1},h_{j+1}\}$, and
$c_{j+1}\le K-j<K+j$. Hence $h_{j+1}\ge K+j$. If $j=t$, the last row is
bare, and $a_{N-1}\le K-t<K+t$ implies $o_{N-2}\ge K+t$.
\end{proof}

\begin{theorem}[Exact boundary window]
\label{thm:app-z-window}
For every $\delta$-boundary network with $\delta>0$ and $t\ge1$,
\[
h_j=K+j-1\qquad(1\le j\le t),
\qquad o_{N-2}=K+t.
\]
Moreover, the residual network $M'$ has zero slack: it is
$(\delta-t+1)$-boundary if $\delta-t+1>0$, and belongs to the equality
class if $\delta-t+1=0$.
\end{theorem}

\begin{proof}
Set $h_{t+1}:=o_{N-2}$, $R_j:=y_{j+1}-1$, and $b_j:=L(R_j,y_j)$, so
that $b_j=p_j$ for $j<t$ and $b_t=q$. By
Theorem~\ref{thm:app-z-companion}, the next source of the output cell
$(R_j,0)$ is $y_j$. Consequently,
\begin{equation}
h_{j+1}=1+\max\{b_j,h_j\},
\qquad b_j\le K-j
\qquad(1\le j\le t).
\label{eq:app-z-anchor-rec}
\end{equation}
Induction on $j$, starting with $h_1\le K$, gives $h_{j+1}\le K+j$.
The reverse inequalities were proved in
Lemma~\ref{lem:app-z-boundary-arithmetic}. Thus $h_j=K+j-1$ for
$j\ge2$, and $o_{N-2}=K+t$.

For $j=1$, equation~\eqref{eq:app-z-anchor-rec}, the proved equality
$h_2=K+1$, and $b_1\le K-1$ imply $h_1=K$. Finally,
\[
\begin{aligned}
\operatorname{gap}(M',a')
&=d'-o_{N-2}=d'-K-t\\
&=\delta-t+1=\defm(M',a'),
\end{aligned}
\]
which proves the last assertion.
\end{proof}

\subsection{Generation of Boundary Networks}

\begin{lemma}[Bare last row]
\label{lem:app-z-b0}
A network $M$ is $\delta$-boundary with $\delta>0$ and $t=0$ if and
only if its residual network has zero slack and parameter $\delta+1$,
and
\[
a_{N-1}\le o_{N-2}=d'-\delta-1.
\]
\end{lemma}

\begin{proof}
For the forward direction, Lemma~\ref{lem:app-z-boundary-arithmetic}
gives $\D(M,a)=d'$, $g=1$, and $\defm(M',a')=\delta+1$. Moreover,
\[
1+\max\{a_{N-1},o_{N-2}\}=O=d'-\delta.
\]
The ladder inequality for the residual network gives
$o_{N-2}\ge d'-\delta-1$. Hence the maximum equals
$o_{N-2}=d'-\delta-1$, and the residual network is
$(\delta+1)$-boundary.

Conversely, suppose that the residual network is $(\delta+1)$-boundary
and $a_{N-1}\le o_{N-2}=d'-\delta-1$. The bounds of
Lemma~\ref{lem:app-z-cellcount} imply $a_{N-1}\le\ell$, hence $g=1$.
Then $O=d'-\delta\le d'$ and $\Delta\D=0$, so the attachment identity
gives $\defm(M,a)=\delta$. Finally,
$\operatorname{gap}(M,a)=d'-O=\delta$.
\end{proof}

\begin{theorem}[Generation of boundary networks]
\label{thm:app-z-boundary-generation}
A network $M$ is $\delta$-boundary with $\delta>0$ if and only if
exactly one of the following two conditions holds.
\begin{itemize}
\item[\textup{(B0)}] $t=0$, the residual network is
$(\delta+1)$-boundary, and $a_{N-1}\le o_{N-2}$.
\item[\textup{(Bt)}] $1\le t\le\delta+1$, the residual network has zero
slack and parameter $\delta-t+1$ (an equality-class network when this
parameter is zero), and
\[
h_1\le K,\qquad h_{j+1}=h_j+1\quad(1\le j<t),
\]
\[
p_j\le K-j\quad(1\le j<t),\qquad
\max\{a_{N-1},q\}\le K-t.
\]
\end{itemize}
In branch \textup{(Bt)}, necessarily $h_1=K$, $o_{N-2}=K+t$, and
$O=K+1$.
\end{theorem}

\begin{proof}
Case (B0) is Lemma~\ref{lem:app-z-b0}. The forward direction for (Bt)
follows from Lemma~\ref{lem:app-z-boundary-arithmetic} and
Theorem~\ref{thm:app-z-window}.

For the converse in (Bt), we first show that $g=1$.
Lemma~\ref{lem:app-z-cellcount}, applied to the residual network, gives
$d'\le\ell+\max\{\delta-t,0\}$. Therefore,
\[
a_{N-1}\le K-t=d'-\delta-t-1<\ell.
\]
The chain recurrences imply $c_1\le K$, and hence
\[
O=1+\max\{c_1,h_1\}\le K+1=d'-\delta\le d'.
\]
Thus $\Delta\D=0$, and the attachment identity gives
$\defm(M,a)=\delta$. Moreover,
$\operatorname{gap}(M,a)=d'-O\ge\delta$; the reverse inequality follows
from the ladder inequality. Therefore $M$ is $\delta$-boundary and
$O=K+1$. The equalities $h_1=K$ and $o_{N-2}=K+t$ follow from
Theorem~\ref{thm:app-z-window}.
\end{proof}

\begin{lemma}[Integrality of the boundary parameter]
\label{lem:app-z-boundary-integer}
The parameter of every $\delta$-boundary network is an integer.
\end{lemma}

\begin{proof}
We induct on the width. For $N\le2$, the unique network has zero gap,
so the base is vacuous. Let $N\ge3$ and apply the forward direction of
Theorem~\ref{thm:app-z-boundary-generation}. In branch (B0), the
residual network is $(\delta+1)$-boundary; by induction, $\delta+1$,
and therefore $\delta$, is an integer. In branch (Bt), the residual
parameter is $\delta-t+1\ge0$. If it is positive, it is integral by
induction; if it is zero, then $\delta=t-1\in\mathbb Z$.
\end{proof}

\subsection{Generation of the Equality Class}

\begin{theorem}[Classification of last-row attachments]
\label{thm:app-z-equality-generation}
Let $M$ be an equality-class network of width $N\ge2$. Then exactly one
of the following conditions holds.
\begin{itemize}
\item[\textup{(E0a)}] $t=0$, the residual network belongs to the
equality class, $a_{N-1}\le d'$, and $\D(M,a)=d'+1$.
\item[\textup{(E0b)}] $t=0$, the residual network is $1$-boundary,
$a_{N-1}\le\min\{\ell,d'-1\}$, and $\D(M,a)=d'$.
\item[\textup{(E0c)}] $t=0$, the residual network is the ripple network,
$a_{N-1}>\ell$, and $M$ itself is the ripple network.
\item[\textup{(E1)}] $t=1$, the residual network belongs to the equality
class, $a_{N-1}\le\ell$, and the unique internal cell $(N-1,y_1)$ has
an active companion $(N-2,y_1)$ and satisfies
\[
\begin{gathered}
a_{N-1}\le d'-2,\qquad L(N-2,y_1)\le d'-2,\\
L(y_1-1,0)\le d'-1.
\end{gathered}
\]
In this case, $\D(M,a)=d'$.
\end{itemize}
Conversely, every attachment of one of these four types to a residual
network with the stated properties produces a valid equality-class
network.
\end{theorem}

\begin{proof}
Set $A:=a_{N-1}$, $\sigma:=\defm(M',a')$, and
$\rho:=\operatorname{gap}(M',a')$. Then $0\le\rho\le\sigma$ and
$o_{N-2}=d'-\rho$.

The case $t\ge1$ is determined by Lemma~\ref{lem:app-z-eqlastrow}:
$g=t=1$ and $\sigma=\Delta\D=0$. The condition $\Delta\D=0$ is
equivalent to $O\le d'$. For the unique internal cell,
\[
O=1+\max\Bigl\{1+\max\{A,L(N-2,y_1)\},\ L(y_1-1,0)\Bigr\},
\]
which gives precisely the three inequalities in (E1).

Now let $t=0$. Since the last output of an equality-class network has
level equal to the overall delay,
\[
\D(M,a)=O=1+\max\{A,d'-\rho\},
\]
and the attachment identity gives $\Delta\D=g-\sigma$.

If $g=1$, then $A\le\ell$ and
\begin{equation}
\max\{A,d'-\rho\}=d'-\sigma.
\label{eq:app-z-e0-naked}
\end{equation}
Since $\rho\le\sigma$, the right-hand side does not exceed $d'-\rho$.
Equality is possible only when $\rho=\sigma$ and $A\le d'-\sigma$.
Moreover, $\Delta\D=1-\sigma\ge0$, so $\sigma\le1$.
Lemma~\ref{lem:app-z-boundary-integer} leaves only $\sigma=0$ and
$\sigma=1$, which give (E0a) and (E0b), respectively.

Let $g>1$, so that $A>\ell$. If $A\ge d'-\rho$, then $\D(M,a)=1+A$,
and $\Delta\D=g-\sigma$ simplifies to $d'=\ell+\sigma$. But
\[
d'=(N-2)+\ell+\sigma-\cells(M'),
\]
so $\cells(M')=N-2$. Thus the residual network is the ripple network,
$\sigma=0$, and we obtain (E0c). If $A<d'-\rho$, the attachment identity
gives
\[
A-\ell=\sigma-\rho>0.
\]
Consequently, $\ell+\sigma-\rho=A<d'-\rho$, that is,
$d'>\ell+\sigma$. This contradicts $d'\le\ell+\sigma$, which follows
from $\cells(M')\ge N-2$.

The converse is immediate. In (E0a), $d'\le\ell$ and $o_{N-2}=d'$;
hence $g=1$, $\D(M,a)=d'+1$, and the deficiency is $0+0+1-1=0$. In
(E0b), $o_{N-2}=d'-1$, so $O=d'$ and the deficiency is $1+0+0-1=0$.
In (E0c), $M$ is the ripple network, whose deficiency is zero. In (E1),
the pocket conditions give $O\le d'$, while $a_{N-1}\le\ell$ gives
$g=1$; hence the deficiency is $0+1+0-1=0$. The active companion ensures
validity. The four types are mutually exclusive by $t$, the residual
deficiency, and the condition $A\le\ell$ or $A>\ell$.
\end{proof}

\begin{lemma}[Removal from a boundary network]
\label{lem:app-z-downremoval}
Every $\delta$-boundary network with integral $\delta\ge1$ has an
internal cell whose deletion preserves validity and the overall delay.
For $\delta>1$, the resulting network is $(\delta-1)$-boundary; for
$\delta=1$, it belongs to the equality class.
\end{lemma}

\begin{proof}
We induct on the width; the base $N=2$ is vacuous. Apply
Theorem~\ref{thm:app-z-boundary-generation}.

In case (B0), the residual network is $(\delta+1)$-boundary. By the
induction hypothesis, delete a cell $c$ from it, obtaining a
$\delta$-boundary residual network with the same delay $d'$. Its last
output has level $d'-\delta$. Since the original (B0) condition gives
$a_{N-1}\le d'-\delta-1$, the new last output of the full network has
level $d'-\delta+1\le d'$. Hence the overall delay is unchanged, the
size decreases by one, and both deficiency and gap become $\delta-1$.

In case (Bt), delete the first internal cell $(N-1,y_1)$. Validity is
preserved because the companions of last-row cells lie in the residual
network. Set
\[
\delta_{\mathrm{new}}=\delta-1,\qquad t_{\mathrm{new}}=t-1,\qquad
K_{\mathrm{new}}=K+1.
\]
If $t\ge2$, the new network satisfies (Bt): the residual network is
unchanged, the output ladder is shifted by one index, and all upper
bounds are only relaxed when $K$ is replaced by $K+1$. If $t=1$, the
last row becomes bare and (B0) applies. The original residual network
has parameter $\delta=\delta_{\mathrm{new}}+1$, and
Theorem~\ref{thm:app-z-window} gives
\[
o_{N-2}=K+1=d'-\delta=d'-\delta_{\mathrm{new}}-1.
\]
The condition $a_{N-1}\le K-1<o_{N-2}$ also holds. If $\delta>1$, the
converse direction of Theorem~\ref{thm:app-z-boundary-generation} shows
that the result is $(\delta-1)$-boundary and has delay $d'$. If
$\delta=1$, then $t\le2$. For $t=1$, the new network satisfies (E0b);
for $t=2$, the residual network is in the equality class and the new
network satisfies (E1), with $h_2=K+1=d'-1$. In both subcases,
Theorem~\ref{thm:app-z-equality-generation} gives an equality-class
network of delay $d'$.
\end{proof}

\subsection{Proofs of Deletion and the Equality Lattice}

\begin{proof}[Proof of Lemma~\mainref{lem:equality-deletion}]
We prove the existence of a deletion by induction on the width $N$.
The delay assertion then follows from
$\D(M,a)=f(a)-\cells(M)$ for equality-class networks. The base $N=2$
is vacuous, since the unique network is the ripple network. Let $N\ge3$
and suppose that $M$ is not the ripple network. Apply
Theorem~\ref{thm:app-z-equality-generation}.

In type (E1), delete the unique internal cell $c=(N-1,y_1)$ of the last
row. The last row becomes bare and remains valid. The residual network
has delay $d'$ and zero gap. Since $a_{N-1}<d'$, the new last output of
the full network has level $d'+1$, which becomes the overall delay. The
size decreases by one, so the result remains in the equality class and
has type (E0a).

In type (E0a), the residual network belongs to the equality class. If
it were the ripple network, so would be $M$. By induction, delete a
suitable cell $c$ from the residual network. The new residual delay is
$d'+1$. The same deletion is valid in $M$, whose last row is bare.
Since $a_{N-1}\le d'<d'+1$, the result again has type (E0a).

In type (E0b), apply Lemma~\ref{lem:app-z-downremoval} to the
$1$-boundary residual network. The new residual network belongs to the
equality class and has the same delay $d'$. The same deletion is valid
in $M$. Its last output now has level
$1+\max\{a_{N-1},d'\}=d'+1$, because $a_{N-1}\le d'-1$. Hence the full
network after deletion has type (E0a) over the new residual network.

Type (E0c) is impossible, since then $M$ would be the ripple network.
In every case the size decreases by one and the delay increases by one.
\end{proof}

\begin{proof}[Proof of Theorem~\mainref{thm:equality-lattice}]
Choose an equality-class network $M_0$ of maximum size $\Cmax(a)$ and
repeatedly apply Lemma~\mainref{lem:equality-deletion}. After $K$ deletions,
the size is $N-1$, so the final network is the ripple network. At step
$j$, the size is $\Cmax(a)-j$, and the equality identity gives
\[
\D(M_j,a)=f(a)-\cells(M_j)=\Deq(a)+j=D_j.
\]
Thus every listed delay is achievable. Conversely, the delay of any
equality-class network is $f(a)-C$ for an integer
$C\in[N-1,\Cmax(a)]$, and therefore equals one of the points $D_j$.
This proves~\maineqref{eq:equality-lattice}, including $D_0=\Deq(a)$ and
$D_K=\Drip(a)$.
\end{proof}

\section{Bounded-Jump Deletion}
\label{app:bounded-jump}

This section proves the one-sided deletion step used in the deficiency band.
All levels refer to the unit-cell-delay model of
Section~\mainref{sec:preliminaries}. The construction changes neither input arrival
times nor the lower-triangular form of a matrix.

For a row $r$ with internal cells, let $0<y_1<y_2$ be its first two
sources, where $y_2=r$ if $r$ has only one internal source. The
\emph{leftmost deletion} removes $(r,y_1)$. Its companion is
$(y_2-1,y_1)$. Write $q=y_2-1$. The companion is always active, because
either $y_1<q$ and it is a companion-valid internal cell, or $y_1=q$ and it
is an input. When rows need to be distinguished, write $y_1(u)$ for the
first positive source of a nonbare row $u$. Use primes for levels after
deletion, and put $\Delta_x=o_x'-o_x$ for $x\ge r$.

\begin{lemma}[Validity criterion]
  \label{lem:app-left-deletion-validity}
  Leftmost deletion in row $r$ yields a valid matrix if and only if no
  row $x>r$ contains $(x,y_1)$ with next source $r+1$.
\end{lemma}

\begin{proof}
  The rows below $r$ are unchanged. In row $r$, the output now has next
  source $y_2$, and its companion $(q,0)$ is present because the zero
  column is full. Every other cell in row $r$ keeps its next source and
  companion. In a different row, a companion relation can break only
  when the required companion is the removed cell. This happens
  precisely for a cell $(x,y_1)$ whose next source is $r+1$. Thus the
  absence of such cells is necessary and sufficient for validity.
\end{proof}

\begin{lemma}[Output propagation]
  \label{lem:app-output-propagation}
  After a valid leftmost deletion in row $r$, the level of every
  unchanged internal cell keeps its old value. For every $x\ge r$,
  \begin{equation}
    \label{eq:app-output-propagation}
    \Delta_x\le\max\{0,\Delta_r\}.
  \end{equation}
  Furthermore,
  \begin{equation}
    \label{eq:app-output-shift}
    \Delta_r\le \max\{0,1+o_q-o_r\}.
  \end{equation}
  Consequently, the upward shifts of the total delay and of the last
  output level are at most $\max\{0,\Delta_r\}$. The signed shifts may
  be negative.
\end{lemma}

\begin{proof}
  An unchanged internal cell reads one cell with a larger source in its
  own row and one cell with the same source in a lower row. The removed
  cell cannot be its same-row operand, since the deleted source is
  leftmost in row $r$. It cannot be its lower-row operand either, since
  this would be precisely the witness excluded by
  Lemma~\ref{lem:app-left-deletion-validity}. Induction on the cells
  proves the first claim.

  For an output above row $r$, write its recurrence before and after
  deletion as $1+\max\{A,B\}$ and $1+\max\{A,B+\Delta\}$, respectively.
  Here $A$ is unchanged, $B$ is an earlier output, and $\Delta$ is its
  signed shift. Monotonicity gives
  $\Delta_x\le\max\{0,\Delta\}$. Induction on $x$
  proves~\eqref{eq:app-output-propagation}. No lower bound on a signed
  shift is needed.

  For row $r$ itself,
  $o_r'=1+\max\{L(r,y_2),o_q\}$. Before deletion,
  $L(r,y_1)=1+\max\{L(r,y_2),L(q,y_1)\}$ and
  $o_r\ge1+L(r,y_1)$. Thus $L(r,y_2)\le o_r-2$, which
  gives~\eqref{eq:app-output-shift}. The final assertion follows by
  taking the maximum over output rows.
\end{proof}

A row $r$ is said to \emph{leak} if $o_q>o_r$. Otherwise
\eqref{eq:app-output-shift} gives $\Delta_r\le1$.

\begin{lemma}[Leakage structure]
  \label{lem:app-leak-structure}
  If row $r$ leaks, then $q$ has internal cells and
  $y_1(q)\ne y_1(r)$.
\end{lemma}

\begin{proof}
  Put $v=y_1(r)$ and $A=L(r,v)$. Since $y_2=q+1$ and
  $o_r=1+\max\{A,o_{v-1}\}$, leakage gives
  \begin{equation}
    \label{eq:app-leak-lower}
    o_q>o_r\ge1+A,
    \qquad
    A\ge1+a_q.
  \end{equation}
  Suppose first that $q$ is bare. If $v<q$, then $(q,v)$ is an active
  internal cell, a contradiction. Thus $v=q$. The bare-row recurrence
  gives $o_q=1+\max\{a_q,o_{q-1}\}$. Since $o_q>a_q+2$, the output term
  must dominate and $o_q=1+o_{q-1}$. But
  $o_r=1+\max\{A,o_{q-1}\}\ge1+o_{q-1}=o_q$, contrary to leakage. Hence
  $q$ has internal cells.

  Now suppose that $y_1(q)=v$. In this case
  $A=1+\max\{L(r,q+1),L(q,v)\}\ge1+L(q,v)$. Together with
  \eqref{eq:app-leak-lower}, this gives $o_q>L(q,v)+2$. The output
  recurrence for row $q$ is $o_q=1+\max\{L(q,v),o_{v-1}\}$, so again
  $o_q=1+o_{v-1}$. Since $o_r=1+\max\{A,o_{v-1}\}\ge1+o_{v-1}=o_q$, this
  contradicts leakage.
\end{proof}

\begin{lemma}[Existence of a good row]
  \label{lem:app-good-row}
  Every network with internal cells has a row whose leftmost deletion is
  valid and whose leakage is absent.
\end{lemma}

\begin{proof}
  Start with the last row and repeatedly apply one of two steps. If the
  current row is valid and does not leak, stop. If it leaks, move from
  $r$ to the internal row $q=y_2-1$. Call this an L-step. If it does not
  leak but is invalid, choose a largest witness $x>r$ supplied by
  Lemma~\ref{lem:app-left-deletion-validity} and move to $x$. Call this an
  I-step. Such a witness is an internal cell $(x,v)$ with $v=y_1(r)$
  whose next source is $r+1$.

  The parameter $r$ strictly increases on an I-step and strictly decreases
  on an L-step. More importantly, $y_1(r)$ strictly decreases on every
  L-step. Indeed, let $v=y_1(r)$. The active companion is $(q,v)$. If
  $v=q$, Lemma~\ref{lem:app-leak-structure} implies that $q$ is not bare,
  hence $y_1(q)<q=v$. If $v<q$, then $(q,v)$ is internal and
  $y_1(q)\le v$. Equality is excluded by
  Lemma~\ref{lem:app-leak-structure}. During an I-step, the witness
  contains $(x,v)$, so $y_1(x)\le v$ and the parameter does not increase.

  Thus an I-step strictly increases $r$ without increasing $y_1(r)$, while
  an L-step strictly decreases the positive integer $y_1(r)$. The chain
  cannot cycle and must terminate at a valid non-leaking row.
\end{proof}

\begin{lemma}[Bounded jump]
  \label{lem:app-bounded-jump}
  For every network $M\ne\Rp$, some internal cell can be deleted so that
  the resulting matrix is valid and the upward shifts of both the total
  delay and the last output level are at most one.
\end{lemma}

\begin{proof}
  Induct on $N$. The base $N=2$ is vacuous, since the unique network is
  the ripple network. If the last row has an internal cell,
  Lemmas~\ref{lem:app-good-row} and~\ref{lem:app-output-propagation} give
  the required deletion directly. Otherwise the residual prefix on inputs
  $0,\ldots,N-2$ is not the ripple. Apply the induction hypothesis there.
  The same deletion is valid in the full network because a bare last row
  creates no witnesses. The last row itself is unchanged, and its output
  is $1+\max\{o_{N-2},a_{N-1}\}$. The positive part of its signed shift
  is at most the positive part of the shift of $o_{N-2}$. Taking
  positive parts and then the maximum with the delay shift of the
  residual prefix proves both bounds.
\end{proof}

\begin{proof}[Proof of Theorem~\mainref{thm:real-deficiency-monotonicity}]
  Choose a budget-optimal network $M$ at $D$. Thus
  $\D(M,a)\le D$ and $\cells(M)=\sbudget(D)$. Since
  $D<\Deq(a)\le\Drip(a)$, this network is not the ripple. Delete the
  cell supplied by Lemma~\ref{lem:app-bounded-jump}, and let $D_1$ be the
  delay of the resulting network $M'$. Budget optimality gives $D_1>D$,
  while the bounded-jump estimate gives
  $D_1\le\D(M,a)+1\le D+1$. Moreover,
  \[
  \sexact(D_1)\le\cells(M')=\sbudget(D)-1\le\sexact(D)-1.
  \]
  The deficiency estimate follows from $D_1\le D+1$.
\end{proof}

\section{Exact Spectral Recursions}
\label{app:z-spectral}

For a profile $p$ of length $m$ and a number $x\ge0$, let $p{\cdot}x$
denote the profile of length $m+1$ obtained by appending the last arrival
$x$. For $S\subseteq\mathbb R$ and $u\in\mathbb R$, define
\[
S^{[u]}:=\{d\in S:d\ge u\},\qquad 1+S:=\{1+d:d\in S\}.
\]
The \emph{spectrum} of a family of networks is its set of achievable
overall delays.

\subsection{Auxiliary Families}

Let $\mathsf D(p)$ denote the equality class, and let
$\mathsf B_\delta(p)$, for $\delta\in\mathbb Z_{\ge1}$, denote the
family of $\delta$-boundary networks. Their spectra are denoted by
$\mathcal S_D(p)$ and $\mathcal S_{B_\delta}(p)$, respectively.

For an integer $s\ge1$, the family $\mathsf e_s(p)$ consists of
equality-class networks with a marked last-row cell $(m-1,y)$, $y\ge1$,
such that
\[
q:=L(m-1,y)\le d-s,\qquad o_{y-1}\le d-1,
\]
where $d=\D(M,p)$. The family $\mathsf h_s(p)$ differs only by the exact
condition $o_{y-1}=d-1$. Their spectra are denoted by
$\mathcal S_{e_s}(p)$ and $\mathcal S_{h_s}(p)$.

\begin{definition}[Exact terminal chains]
\label{def:app-z-exact-chain}
Let $\varepsilon\in\mathbb Z_{\ge0}$ and $t\ge1$. An integer vector
$\mathbf s=(s_1,\ldots,s_t)$ is called \emph{admissible} when it is
nondecreasing and
\begin{equation}
s_j\ge\varepsilon+t+j\qquad(1\le j\le t).
\label{eq:app-z-admissible-chain}
\end{equation}
In particular, its components are positive. Nondecreasing components
are essential for the gap representation; repeated components are
allowed. The family $\mathsf F_{\varepsilon,t}^{\mathbf s}(p)$, defined
for admissible vectors, consists of networks $M$ with the following
properties.
\begin{enumerate}
\item If $\varepsilon=0$, then $M$ belongs to the equality class; if
$\varepsilon\ge1$, then $M$ is $\varepsilon$-boundary.
\item With $d:=\D(M,p)$, there is a chain $y_1<\cdots<y_t$ such that
the cells
\[
(y_{j+1}-1,y_j)\quad(1\le j<t),\qquad(m-1,y_t)
\]
are active.
\item For $h_j:=o_{y_j-1}$,
\[
h_1=d-\varepsilon-t,\qquad h_{j+1}=h_j+1\quad(1\le j<t).
\]
\item The following upper bounds hold:
\[
\begin{gathered}
L(y_{j+1}-1,y_j)\le d-s_j\quad(1\le j<t),\\
L(m-1,y_t)\le d-s_t.
\end{gathered}
\]
\end{enumerate}
Its spectrum is denoted by $\mathcal S_{\varepsilon,t}^{\mathbf s}(p)$.
\end{definition}

For a vector $\mathbf s$ of length $t$, define
\[
\begin{aligned}
\mathbf s_{-1}&:=(s_1,\ldots,s_{t-1}),\\
\tau(\mathbf s)&:=(s_1,\ldots,s_{t-1},s_t+1,s_t+1).
\end{aligned}
\]
We write $\mathbf s^{(i)}:=\tau^i(\mathbf s)$ and denote the last
component of $\mathbf s^{(i)}$ by $r_i=s_t+i$. Direct substitution into
\eqref{eq:app-z-admissible-chain} shows that $\tau$ preserves the bounds
after $\varepsilon$ is replaced by $\varepsilon-1$ and $t$ by $t+1$.
Monotonicity is also preserved, with two equal last components. The same
calculation verifies admissibility of every residual chain used in
Theorem~\ref{thm:app-z-spectrum-rec}. In particular, the
initial vector in branch (Bt) satisfies
$s_j=\delta+j+1=\varepsilon+t+j$.

\begin{lemma}[Internal vertex of a chain]
\label{lem:app-z-chain-internal}
Let $\varepsilon\ge1$, and suppose that the top cell of a chain in
$\mathsf F_{\varepsilon,t}^{\mathbf s}(p)$ is internal. Then it is the
first internal source of the last row. Deleting it produces a network in
$\mathsf F_{\varepsilon-1,t+1}^{\tau(\mathbf s)}(p)$ with the same
delay. Conversely, restoring this cell recovers the original network,
provided that the new chain bounds hold.
\end{lemma}

\begin{proof}
Set $K:=d-\varepsilon-1$. By Theorem~\ref{thm:app-z-window}, the output
preceding the $j$-th internal source of the last row has level $K+j-1$.
For the top cell of the chain, this output has level
\[
h_t=h_1+t-1=d-\varepsilon-1=K.
\]
Hence $j=1$. Deleting the first internal cell is valid and preserves
delay by Lemma~\ref{lem:app-z-downremoval}. The next source, or the
diagonal, adds one link to the chain. If the deleted vertex has level
\[
c_1=1+\max\{c_2,p_t\}\le d-s_t,
\]
then $c_2,p_t\le d-s_t-1$. These are exactly the two new bounds in
$\tau(\mathbf s)$. The exact output ladder and the new value
$\varepsilon-1$ follow directly.

For the converse, admissibility is essential. The restored cell has
level at most
\[
d-s_t\le d-\varepsilon-2t\le d-\varepsilon-2,
\]
and the new first output in the ladder is $h_1=d-\varepsilon-t$.
Consequently, the restored last output is at most $d-\varepsilon$.
Substitution into the converse part of
Theorem~\ref{thm:app-z-boundary-generation}, with $K=d-\varepsilon-1$,
shows that the restored network is $\varepsilon$-boundary and has delay
$d$. The chain conditions follow by reversing the displayed bounds.
\end{proof}

\subsection{Recursions over Real Profiles}

\begin{theorem}[Exact spectral recursions]
\label{thm:app-z-spectrum-rec}
Let $p\in\mathbb R_{\ge0}^m$, $x\in\mathbb R_{\ge0}$, $q=p{\cdot}x$,
and $\ell:=\Lambda(p)$. The spectra satisfy the following formulas.

For the equality class,
\begin{align}
\mathcal S_D(q)={}&
\bigl(1+\mathcal S_D(p)^{[x]}\bigr)
\cup\mathcal S_{B_1}(p)^{[x+1]}
\notag\\
&{}\cup\mathcal R(q)
\cup\mathcal S_{e_2}(p)^{[x+2]},
\label{eq:app-z-rec-D}
\end{align}
where
\[
\mathcal R(q)=
\begin{cases}
\{1+x\},&x>\ell,\\
\varnothing,&x\le\ell.
\end{cases}
\]
For $\mathsf e_s$,
\begin{align}
\mathcal S_{e_s}(q)={}&
\bigl(1+\mathcal S_D(p)^{[x+s-1]}\bigr)
\notag\\
&{}\cup\mathcal S_{B_1}(p)^{[x+s]}
\cup\mathcal R_s(q)
\notag\\
&{}\cup\mathcal S_{e_{s+1}}(p)^{[x+s+1]},
\label{eq:app-z-rec-e}
\end{align}
where $\mathcal R_s(q)=\{1+x\}$ if $s=1$ and $x>\ell$, and is empty
otherwise.

For the scalar family $\mathsf B_\delta$, define
$\mathbf b_{\delta,t}:=(\delta+2,\ldots,\delta+t+1)$. Then
\begin{align}
\mathcal S_{B_\delta}(q)
={}&\mathcal S_{B_{\delta+1}}(p)^{[x+\delta+1]}
\notag\\
&{}\cup\bigcup_{t=1}^{\delta+1}
\mathcal S_{\delta-t+1,t}^{\mathbf b_{\delta,t}}(p)^{
[x+\delta+t+1]}.
\label{eq:app-z-rec-B}
\end{align}

Finally, the spectrum of an exact chain
$\mathsf F_{\varepsilon,t}^{\mathbf s}$ is the union of the following
three parts.
\begin{enumerate}
\item The \textup{(E0a)} part, present only for $\varepsilon=0$.
For $t\ge2$, set $\bar{\mathbf s}:=\mathbf s_{-1}-\mathbf1$. Then
\begin{equation}
\mathcal A=
\begin{cases}
1+\mathcal S_D(p)^{[x+s_1-1]},&t=1,\\[2mm]
1+\mathcal S_{0,t-1}^{\bar{\mathbf s}}(p)^{[x+s_t-1]},&t\ge2.
\end{cases}
\label{eq:app-z-rec-F-A}
\end{equation}
\item The bare branches with indices $0\le i\le\varepsilon$. If
$t+i=1$, the branch is
\begin{equation}
\mathcal S_{B_{\varepsilon+1}}(p)^{[x+r_0]};
\label{eq:app-z-rec-F-bare-scalar}
\end{equation}
otherwise, it is
\begin{equation}
\mathcal S_{\varepsilon-i+1,t+i-1}^{\mathbf s^{(i)}_{-1}}(p)^{
[x+r_i]}.
\label{eq:app-z-rec-F-bare-chain}
\end{equation}
\item The last nonbare branch. Let
$\mathbf u_\varepsilon:=
(\mathbf s^{(\varepsilon)}_{-1},r_\varepsilon+1)$. This branch is
\begin{equation}
\mathcal S_{0,t+\varepsilon}^{\mathbf u_\varepsilon}(p)^{
[x+r_\varepsilon+1]}.
\label{eq:app-z-rec-F-last}
\end{equation}
\end{enumerate}
On a profile $p$ of length $1$, $\mathcal S_D(p)=\{p_0\}$, and all
other spectra are empty.
\end{theorem}

\begin{proof}
The formulas for $\mathsf D$ and $\mathsf e_s$ correspond term by term
to types (E0a), (E0b), (E0c), and (E1) in
Theorem~\ref{thm:app-z-equality-generation}. In (E0a), the delay
increases by one, and $x\le d'$ becomes $d'\ge x$. In (E0b), the delay
is preserved, and the arrival conditions give $d\ge x+1$. In (E1), the
residual network belongs to $\mathsf e_2$ with the same $d$ and
$d\ge x+2$. The remaining condition $x\le\ell$ in (E0b) and (E1) is
automatic: the residual deficiency is at most one, so $d'\le\ell$ by
Lemma~\ref{lem:app-z-cellcount}, whereas the displayed filters give
$x+1\le d'$ and $x+2\le d'$, respectively. For a general $\mathsf e_s$,
all bounds are shifted by $s-2$. The real ripple branch occurs exactly
when $x>\ell$ and has delay $1+x$.

For $\mathsf B_\delta$, apply
Theorem~\ref{thm:app-z-boundary-generation}. Case (B0) gives the first
term. In case (Bt), the residual parameter is
$\varepsilon=\delta-t+1$, and the exact window gives
\[
h_1=K=d-\delta-1=d-\varepsilon-t.
\]
The chain conditions of Definition~\ref{def:app-z-exact-chain} give
the bound vector $\mathbf b_{\delta,t}$, while the condition on the last
arrival gives the filter $d\ge x+\delta+t+1$. Conversely, the
attachments realize every delay in the indicated spectra.

We now prove the chain formula. For $\varepsilon=0$, branch (E0a)
decreases the residual delay by one; hence all remaining bounds also
decrease by one, and for $t=1$ only the class $\mathsf D$ remains.
Branch (E0c) is impossible: for $t>1$, the chain contains an internal
cell, which the ripple network lacks; for $t=1$, the ripple network has
$h_1=\ell$ and $d=1+x$, so the exact condition $h_1=d-1$ would require
$\ell=x$, incompatible with $x>\ell$.

A bare last row gives branch $i=0$. If the top cell is internal,
Lemma~\ref{lem:app-z-chain-internal} transforms
$\mathsf F_{\varepsilon,t}^{\mathbf s}$ into
$\mathsf F_{\varepsilon-1,t+1}^{\tau(\mathbf s)}$ without changing the
delay. Iterate this transformation. After $i$ steps, a bare row gives
the branch indexed by $i$: deleting the diagonal vertex shortens the
chain by one, and the residual parameter is one greater than that of
the current network. After $\varepsilon$ steps, an equality-class
network is reached. Its bare row gives the last branch in part (2),
and its nonbare row gives branch (E1) in part (3); peeling increases
the vertex bound by one more. Branch (E0a) cannot occur during these
iterations, because the residual network of the original boundary
network has positive deficiency. Conversely, the attachments in
Theorems~\ref{thm:app-z-equality-generation}
and~\ref{thm:app-z-boundary-generation} realize every listed delay.
This proves both soundness and completeness.
\end{proof}

\begin{corollary}[Finite exact algorithm]
\label{cor:app-z-finite-spectrum}
The recursions of Theorem~\ref{thm:app-z-spectrum-rec}, evaluated with
memoization, compute the finite spectrum $\mathcal S_D(a)$ and hence
\[
\Deq(a)=\min\mathcal S_D(a),\qquad
\Cmax(a)=f(a)-\min\mathcal S_D(a).
\]
\end{corollary}

\begin{proof}
Every recursive call decreases the width by one, and every state has
finitely many branches. Shift, filtration, and finite union preserve
finiteness. The width-one base terminates the computation. The formulas
for the boundary follow from the definition of the equality class.
\end{proof}

\subsection{Factorization of the Auxiliary Family}

\begin{lemma}[Factorization]
\label{lem:app-z-e-factor}
For every profile $p$ and every integer $s\ge2$,
\begin{equation}
\mathsf e_s(p)=\mathsf h_s(p)=\mathsf F_{0,1}^{(s)}(p).
\label{eq:app-z-e-factor}
\end{equation}
Thus the state $\mathsf e_s$ can be replaced everywhere by
$\mathsf F_{0,1}^{(s)}$ without changing the spectra.
\end{lemma}

\begin{proof}
The equality $\mathsf h_s=\mathsf F_{0,1}^{(s)}$ follows directly from
the definitions: for $\varepsilon=0$ and $t=1$, the exact chain
condition is $o_{y-1}=d-1$, and the only bound is $q\le d-s$. The
inclusion $\mathsf h_s\subseteq\mathsf e_s$ is immediate.

For the reverse inclusion, let $M\in\mathsf e_s(p)$, set
$d:=\D(M,p)$, and let $q$ and $o$ be the levels of the marked cell and
the preceding output. Since $M$ belongs to the equality class, its last
output has level $d$. By Lemma~\ref{lem:app-z-eqlastrow}, the last row
contains at most one internal cell. If the row is nonbare, the residual
network belongs to the equality class and has the same delay $d$. The
diagonal of such a row cannot be marked: otherwise the residual network
would have $o=d$, contradicting $o\le d-1$. Thus the marked cell is
either the diagonal of a bare row or the unique internal cell; in the
latter case, that cell reads the last-row diagonal. In both cases,
\[
d=1+\max\{q,o\}.
\]
But $q\le d-s\le d-2$ and $o\le d-1$, so necessarily $o=d-1$. This
proves~\eqref{eq:app-z-e-factor}.
\end{proof}

\section{Polynomial Pushdown Algorithm}
\label{app:z-pushdown}

We construct an algorithm for a query $d_0\in\mathcal S_D(a)$. Its
bound is independent of the magnitudes and spread of the arrival times.
Polynomiality concerns the equality boundary, not the computation of the
complete spectra of all auxiliary families.

\subsection{Gap Stack and Control States}

Encode a chain $\mathsf F_{\varepsilon,t}^{\mathbf s}$ by its last
bound $L:=s_t$ and the stack
\begin{equation}
\sigma(\mathbf s):=(g_1,\ldots,g_{t-1}),
\qquad g_j:=s_{j+1}-s_j,
\label{eq:app-z-gap-stack}
\end{equation}
with the top on the right. Conversely,
\[
s_j=L-\sum_{r=j}^{t-1}g_r.
\]
From the definition of $\tau$,
\begin{equation}
\begin{gathered}
\mathbf s^{(i)}_{-1}
=(s_1,\ldots,s_{t-1},L+1,\ldots,L+i),\\
r_i=L+i.
\end{gathered}
\label{eq:app-z-tau-stack}
\end{equation}
Thus, for $t\ge2$, the top gap $g$ is replaced by $g+1$, after which
$i-1$ unit gaps are added; for $t=1$, only the $i-1$ unit gaps are
added.

The control states have the forms
\[
\mathsf D(m,d),\qquad \mathsf B(m,d,\delta),\qquad
\mathsf F(m,d,\varepsilon,t,L),
\]
\[
\mathsf X(m,d,\varepsilon,t,L,k).
\]
The state $\mathsf X$ means that, after the auxiliary operations, the
system must enter $\mathsf F(m,d,\varepsilon,t,L)$ and add $k$ further
unit gaps. In the transitions below, the stack top is written on the
left: $p,g\hookrightarrow q$ pops $g$; $p,g\hookrightarrow q,h$
replaces $g$ by $h$; $p,g\hookrightarrow q,hg$ pushes a new top symbol
$h$; and $p\hookrightarrow q$ leaves the stack unchanged.

For a query $d_0$, all arising delays belong to the finite set
\begin{equation}
\Delta(d_0):=\{d_0-r:0\le r\le N\}.
\label{eq:app-z-delay-set}
\end{equation}
Indeed, delay decreases only in branch (E0a), by at most one per profile
level.

\subsection{Complete List of Transitions}

Let the current width be $m\ge2$, and set $x:=a_{m-1}$ and
$\ell:=\Lambda(a_0,\ldots,a_{m-2})$. A transition is enabled only when
its guard holds; absence of a guard means that it is unconditional.

\paragraph{State $\mathsf D(m,d)$.}
Branches (E0a), (E0b), and (E1) give, respectively,
\[
\mathsf D(m,d)\hookrightarrow\mathsf D(m-1,d-1),
\qquad d-1\ge x,
\]
\[
\mathsf D(m,d)\hookrightarrow\mathsf B(m-1,d,1),
\qquad d\ge x+1,
\]
\[
\mathsf D(m,d)\hookrightarrow\mathsf F(m-1,d,0,1,2),
\qquad d\ge x+2.
\]
All three transitions leave the stack unchanged. The ripple branch is
accepted when $d=x+1$ and $x>\ell$: for every top symbol $g$,
\[
\mathsf D(m,x+1),g\hookrightarrow\mathsf{FIN},
\qquad x>\ell.
\]
Finally, the width-one base is accepted by
\[
\mathsf D(1,a_0),g\hookrightarrow\mathsf{FIN}.
\]
Accepting rules pop the top symbol because they finish the current
recursive call and return control to the calling summary.

\paragraph{State $\mathsf B(m,d,\delta)$.}
The bare branch (B0) is
\[
\mathsf B(m,d,\delta)\hookrightarrow
\mathsf B(m-1,d,\delta+1),
\qquad d\ge x+\delta+1.
\]
For every $1\le t\le\delta+1$, branch (Bt) has guard
$d\ge x+\delta+t+1$ and target parameters
\[
\varepsilon:=\delta-t+1,\qquad L:=\delta+t+1.
\]
For $t=1$, it is a stack-neutral transition
\[
\mathsf B(m,d,\delta)\hookrightarrow
\mathsf F(m-1,d,\varepsilon,1,L).
\]
For $t\ge2$, we must create $t-1$ unit gaps, so the stack-neutral
transition is
\[
\mathsf B(m,d,\delta)\hookrightarrow
\mathsf X(m-1,d,\varepsilon,t,L,t-1).
\]

\paragraph{State $\mathsf F(m,d,\varepsilon,t,L)$.}
Branch (E0a) exists only for $\varepsilon=0$. Its guard is $d\ge x+L$.
For $t=1$, it gives the stack-neutral transition
\[
\mathsf F(m,d,0,1,L)\hookrightarrow\mathsf D(m-1,d-1).
\]
For $t\ge2$, it pops the top gap:
\[
\begin{aligned}
\mathsf F(m,d,0,t,L),g
&\hookrightarrow\\
&\quad\mathsf F(m-1,d-1,0,t-1,L-g-1).
\end{aligned}
\]

The bare branch $i=0$ has guard $d\ge x+L$. For $t=1$, it is the
stack-neutral transition
\[
\mathsf F(m,d,\varepsilon,1,L)\hookrightarrow
\mathsf B(m-1,d,\varepsilon+1).
\]
For $t\ge2$, it pops the top gap:
\[
\begin{aligned}
\mathsf F(m,d,\varepsilon,t,L),g
&\hookrightarrow\\
&\quad\mathsf F(m-1,d,\varepsilon+1,t-1,L-g).
\end{aligned}
\]

The remaining branches are parameterized by $1\le i\le\varepsilon+1$;
the value $i=\varepsilon+1$ corresponds to the last nonbare branch.
The guard is
\begin{equation}
d\ge x+L+i,
\label{eq:app-z-F-guard-i}
\end{equation}
and the target parameters are
\begin{equation}
\varepsilon':=\varepsilon-i+1,\qquad
t':=t+i-1,\qquad L':=L+i.
\label{eq:app-z-F-target-i}
\end{equation}
For $t\ge2$, first replace the top gap:
\[
\begin{aligned}
\mathsf F(m,d,\varepsilon,t,L),g
&\hookrightarrow\\
&\quad\mathsf X(m-1,d,\varepsilon',t',L',i-1),\;g+1.
\end{aligned}
\]
For $t=1$, the chain's own stack is empty, so enter
\[
\mathsf X(m-1,d,\varepsilon',t',L',i-1)
\]
without changing the stack.

\paragraph{Auxiliary state $\mathsf X$.}
For $k=0$, the stack-neutral transition is
\[
\mathsf X(m,d,\varepsilon,t,L,0)\hookrightarrow
\mathsf F(m,d,\varepsilon,t,L).
\]
For $k\ge1$ and every top symbol $g$, push one unit gap:
\[
\begin{aligned}
\mathsf X(m,d,\varepsilon,t,L,k),g
&\hookrightarrow\\
&\quad\mathsf X(m,d,\varepsilon,t,L,k-1),\;1g.
\end{aligned}
\]
These are exactly the branches of the recursions in
Theorem~\ref{thm:app-z-spectrum-rec} after the factorization
\eqref{eq:app-z-e-factor}, including all filters on the last arrival.

\begin{lemma}[Equivalence of the pushdown system]
\label{lem:app-z-pushdown-equivalence}
The initial configuration $\mathsf D(N,d_0)$, with the stack containing
only the bottom symbol $\bot$, is accepted if and only if
$d_0\in\mathcal S_D(a)$.
\end{lemma}

\begin{proof}
Every transition reverses exactly one branch of the spectral recursion.
The guards are obtained by substituting the current delay $d$ into the
filters of Theorem~\ref{thm:app-z-spectrum-rec}. The stack operations
implement identity~\eqref{eq:app-z-tau-stack}; states $\mathsf X$ merely
split the addition of several unit gaps into elementary steps. The
ripple and base rules correspond to $\mathcal R(q)$ and the width-one
base. No separate ripple branch is needed for $\mathsf F$: the proof of
Theorem~\ref{thm:app-z-spectrum-rec} shows that it is incompatible with
the exact chain condition.

Conversely, every accepting transition sequence unpacks into a sequence
of reverse attachments and produces a network in the corresponding
family. Formally, soundness and completeness follow by induction on $m$,
with an additional induction on $k$ for auxiliary states $\mathsf X_k$.
The decrease of delay by at most one per level shows that the
restriction~\eqref{eq:app-z-delay-set} discards no reachable state.
\end{proof}

\subsection{Reachability Summaries and Saturation}

A summary $\mathsf{Pop}(p,g,q)$, abbreviated $R(p,g,q)$, means that
configuration $(q,w)$ is reachable from configuration $(p,wg)$: the top
symbol $g$ is removed, the lower part $w$ is preserved, and control
changes from $p$ to $q$. The least set of summaries is generated by the
four rules
\begin{gather}
p,g\hookrightarrow q
\quad\Longrightarrow\quad R(p,g,q),
\label{eq:app-z-summary-pop}\\
p,g\hookrightarrow q,h,\quad R(q,h,r)
\quad\Longrightarrow\quad R(p,g,r),
\label{eq:app-z-summary-replace}\\
\begin{gathered}
p,g\hookrightarrow q,hg,\quad R(q,h,s),\quad R(s,g,r)\\
\Longrightarrow\quad R(p,g,r),
\end{gathered}
\label{eq:app-z-summary-push}\\
p\hookrightarrow q,\quad R(q,g,r)
\quad\Longrightarrow\quad R(p,g,r).
\label{eq:app-z-summary-neutral}
\end{gather}
Acceptance of the initial configuration is equivalent to
\begin{equation}
R\bigl(\mathsf D(N,d_0),\bot,\mathsf{FIN}\bigr).
\label{eq:app-z-accept-summary}
\end{equation}

\begin{lemma}[Soundness and completeness of saturation]
\label{lem:app-z-summary-correct}
Rules~\eqref{eq:app-z-summary-pop}--\eqref{eq:app-z-summary-neutral}
generate exactly the true summaries.
\end{lemma}

\begin{proof}
Soundness follows by induction on the derivation. A base pop gives a
one-step summary. For replacement of $g$ by $h$, first apply the summary
$R(q,h,r)$. For a push of $h$ above $g$, first remove $h$ using
$R(q,h,s)$, then remove the exposed $g$ using $R(s,g,r)$. A
stack-neutral transition simply inherits a summary of its target.

For completeness, consider a shortest path from $(p,wg)$ to $(q,w)$.
If the first transition pops $g$, the path consists of one step. If it
replaces $g$ by $h$, the remaining path gives $R(q,h,r)$. If it pushes
$h$, split the path at the first removal of $h$ and the subsequent
removal of $g$; this yields the two summaries in
rule~\eqref{eq:app-z-summary-push}. If the first transition leaves the
stack unchanged, apply the induction hypothesis to the remaining path.
\end{proof}

\subsection{Witness Backpointers}

\begin{lemma}[Witness reconstruction from summaries]
\label{lem:app-z-summary-witness}
Store a constant-size derivation record with every summary when it is
first inserted. For a base pop, store its transition. For rules
\eqref{eq:app-z-summary-replace}--\eqref{eq:app-z-summary-neutral},
store the applied transition and the one or two summaries used as
premises. Then an accepting summary
$R(\mathsf D(N,d),\bot,\mathsf{FIN})$ yields an equality-class network
of delay $d$ and size $f(a)-d$. Reconstruction takes $O(N^2)$ time and
$O(N^2)$ additional working space, including a dense matrix output.
The derivation records do not change the asymptotic saturation cost.
\end{lemma}

\begin{proof}
Expand the derivation record recursively. A replacement record expands
to its transition followed by the expansion of its premise. A push
record expands to its transition followed by the expansions of its two
premises in the order stated in~\eqref{eq:app-z-summary-push}. A
stack-neutral record expands to its transition followed by the expansion
of its premise. Soundness in Lemma~\ref{lem:app-z-summary-correct}
shows that the result is an accepting transition sequence.

There are at most $N-1$ reverse last-row attachments. Between two
consecutive attachments, only auxiliary states $\mathsf X$ can add
transitions without decreasing the width. Their counter decreases at
every step and is at most $N$. Hence the accepting sequence has length
$O(N^2)$. Its stack depth has the same bound. Recursive expansion and
collection of the last-row options therefore take $O(N^2)$ time and
space.

Reversing these options and applying the attachments reconstructs a
network by the converse part of
Lemma~\ref{lem:app-z-pushdown-equivalence}. It belongs to the equality
class and has delay $d$, so the equality identity gives its size. A
dense matrix has $O(N^2)$ entries. One derivation record per summary
adds only a constant factor to the saturation time and memory.
\end{proof}

\subsection{Finite Bounds and Work-List Saturation Cost}

\begin{lemma}[Size of the finite system]
\label{lem:app-z-pushdown-bounds}
All parameters of reachable configurations can be restricted by bounds
linear in $N$. If $Q$ is the number of control states, $\Gamma$ the
number of stack symbols including $\bot$, and $T$ the number of
instantiated transitions, then
\begin{equation}
Q=O(N^6),\qquad \Gamma=O(N),\qquad T=O(N^7).
\label{eq:app-z-QGT}
\end{equation}
\end{lemma}

\begin{proof}
We have $1\le m\le N$ and $|\Delta(d_0)|=O(N)$. For scalar states, it
suffices to take $\delta\le N+1$; for chains,
$\varepsilon+t\le N+1$. Indeed, upon creation and subsequent
transitions, the quantities $\delta+m$ and $\varepsilon+t+m$,
respectively, do not increase. The number $k$ of remaining unit gaps is
at most $N$.

When a scalar branch creates a chain, $L+\varepsilon=2\delta+2$.
Afterwards, $L+\varepsilon+m$ does not increase: a branch with $i\ge1$
increases $L+\varepsilon$ by one and decreases $m$ by one, while the
other branches can only decrease it. Hence $L=O(N)$. Gaps are created as
units and increase by one at most once per level, so every gap is
$O(N)$.

The numbers of states of the four types are therefore, respectively,
\[
O(N^2),\qquad O(N^3),\qquad O(N^5),\qquad O(N^6),
\]
since the independent parameters
$m,d,\varepsilon,t,L$ and $m,d,\varepsilon,t,L,k$ in the last two types
each have $O(N)$ values. This gives $Q=O(N^6)$ and $\Gamma=O(N)$. A
chain branch with parameters $i$ and $g$ adds two further linear
parameters to $O(N^5)$ states, and the $\mathsf X$ rules with an
instantiated top symbol give $O(N^7)$ transitions. All other transition
families are smaller, so $T=O(N^7)$.
\end{proof}

\begin{theorem}[Cost of one membership query]
\label{thm:app-z-membership-cost}
For every $a\in\mathbb R_{\ge0}^N$ and $d_0\in\mathbb R$, membership
$d_0\in\mathcal S_D(a)$ can be decided using $O(N^{19})$ exact
arithmetic operations and comparisons, with $O(N^{13})$ memory.
\end{theorem}

\begin{proof}
By Lemma~\ref{lem:app-z-pushdown-bounds}, the number of possible
summaries is
\begin{equation}
O(Q^2\Gamma)=O(N^{13}).
\label{eq:app-z-summary-count}
\end{equation}
Store them together with reverse indices by control states and stack
symbols. Each new summary enters the work list only once.

We count all instantiations of saturation rules over the entire run,
rather than per pass. Base rules contribute $O(T)$. For every
replacement transition $p,g\hookrightarrow q,h$, there are at most $Q$
possible states $r$ in $R(q,h,r)$, giving $O(TQ)$ in total. For every
push transition $p,g\hookrightarrow q,hg$, there are at most $Q$ states
$s$ and $Q$ states $r$. When a new summary $R(q,h,s)$ is added, only
existing summaries $R(s,g,r)$ are examined; when $R(s,g,r)$ is added,
only existing summaries $R(q,h,s)$ are examined. Indices by $(q,h)$ and
$(s,g)$ make these lookups direct, and the total count over all new
summaries is $O(TQ^2)$. Finally, for every stack-neutral transition
$p\hookrightarrow q$, there are $O(\Gamma Q)$ pairs $(g,r)$, giving
$O(T\Gamma Q)$. Thus the total cost is
\[
O(TQ^2+T\Gamma Q)
=O(N^{19}+N^{14})=O(N^{19}).
\]
The summaries and their indices require $O(N^{13})$ memory. Every guard
contains only input arrivals and integer shifts of magnitude $O(N)$, so
the real model uses exact arithmetic and comparisons.
\end{proof}

\subsection{One System for All Candidate Capacities}

\begin{theorem}[Polynomial boundary computation and witness recovery]
\label{thm:app-z-pushdown-poly}
For every $a\in\mathbb R_{\ge0}^N$, one shared pushdown system computes
$\Cmax(a)$ and $\Deq(a)$ using $O(N^{19})$ operations and $O(N^{13})$
memory. The same saturation recovers one equality-class network for
every accepted candidate capacity. In particular, it recovers an
optimal exact-delay witness for every equality-lattice point within the
same asymptotic bounds. The bounds are independent of the spread and
magnitudes of the arrival times. For rational input, the bit complexity
is also polynomial.
\end{theorem}

\begin{proof}
The case $N=1$ is immediate. Let $N\ge2$ and $A:=\max_i a_i$. The
last-output tree contains every input, and each leaf has depth at least
one, so $\Deq(a)\ge A+1\ge\emin(a)+1$. Since the ripple network belongs
to the equality class,
\[
N-1\le\Cmax(a)=f(a)-\Deq(a)\le2N-3.
\]
It therefore suffices to answer the queries
\[
d_C:=f(a)-C\in\mathcal S_D(a),
\qquad N-1\le C\le2N-3,
\]
and select the largest accepted capacity $C$.

Construct one system for all initial states $\mathsf D(N,d_C)$. Every
arising delay has the form $d_C-r=f(a)-(C+r)$, where $0\le r\le N$.
Although there are $O(N^2)$ pairs $(C,r)$, only $O(N)$ distinct values
occur, since they are determined by the single integer sum $C+r$.
Hence the bounds~\eqref{eq:app-z-QGT} and the estimates of
Theorem~\ref{thm:app-z-membership-cost} remain valid for the shared
system. One saturation produces all summaries
\[
R\bigl(\mathsf D(N,d_C),\bot,\mathsf{FIN}\bigr),
\]
after which $\Cmax(a)$ is selected in $O(N)$ time and
$\Deq(a)=f(a)-\Cmax(a)$.

Every equality-class network of size $C$ makes the initial state for
$d_C=f(a)-C$ accepting. Conversely,
Lemma~\ref{lem:app-z-summary-witness} reconstructs an equality-class
network of size $C$ from every accepted initial summary. There are
$O(N)$ candidate capacities, and one reconstruction takes $O(N^2)$
time. Hence all accepted capacities can be decoded in $O(N^3)$ time.
Even dense matrices for all of them occupy $O(N^3)$ space. These costs
are absorbed by the stated saturation bounds. Choosing
$C=\Cmax(a)-j$ for $0\le j\le K$ gives an optimal exact-delay witness
at every lattice point by Theorem~\mainref{thm:equality-exact-front}.
The construction selects one network per accepted capacity and does not
enumerate all networks of that capacity.

For rational input, all values in the guards remain rational. Their
numerators and denominators are obtained from the input by adding
integers of magnitude $O(N)$, so their bit lengths increase by only
$O(\log N)$ bits.
\end{proof}

\section{Proofs for the Strict Tail}
\label{app:strict-tail}

\subsection{Critical Paths and the Integer Tail}

The next lemma counts the cells visited by one critical path. Only its
final assertion uses the strict-tail hypothesis.

\begin{lemma}[Critical-path decomposition]
  \label{lem:app-critical-path}
  Let $B=\cells(M)-(N-1)$ be the number of internal cells, and choose an
  output row $x^*$ of maximum level. Follow the critical path from
  $(x^*,0)$ by moving to the child of larger level at every split. A
  \emph{right move} passes to the same-row child, and a \emph{downward
  move} passes to the companion in a lower row. If the path ends at input
  $b$ and makes
  $r$ right moves and $q$ downward moves, then
  \begin{equation}
    \label{eq:app-critical-path}
    \begin{gathered}
    \D(M,a)=a_b+r+q,\qquad r\le b,\\
    q\le x^*-b,\qquad r\le B+1.
    \end{gathered}
  \end{equation}
  If $\D(M,a)=\Drip(a)+j$ with $j\ge1$, then $b\ge1$ and
  $a_b\ge \emin(a)+j$.
\end{lemma}

\begin{proof}
  Every move reduces the level by exactly one, which proves the delay
  identity. Right moves strictly increase the column, while downward
  moves preserve it. Thus $r\le b$. Downward moves strictly decrease
  the row, while right moves preserve it, so $q\le x^*-b$.

  To bound $r$, consider the targets of the right moves. Within each
  visited row these targets have strictly increasing sources, and targets
  in different rows are distinct cells. Every such target is internal,
  except possibly the final diagonal cell. Thus the path visits at least
  $r-1$ distinct internal cells. Since the network contains $B$ internal
  cells, $B\ge r-1$, which proves $r\le B+1$.

  Finally, \eqref{eq:app-critical-path} gives
  \[
  \D(M,a)\le a_b+b+(x^*-b)\le a_b+N-1.
  \]
  For a tail delay, this implies $a_b\ge \emin(a)+j$. If $b=0$,
  then $r=0$ and $\D(M,a)\le a_0+x^*\le\Drip(a)$, contrary to
  $j\ge1$.
\end{proof}

For the upper bound, write $D_{x,c}=\D(R(x,c),a)$. Let $\ell[i]$ be the
output levels of the ripple network on the same profile.

\begin{lemma}[One-row threshold]
  \label{lem:app-one-row-threshold}
  For fixed $x$, the map $c\mapsto D_{x,c}$ changes by at most one when
  $c$ changes by one. If $x\ge2$, then
  $D_{x,x-1}\le\Drip(a)+1$.
\end{lemma}

\begin{proof}
  Rows below $x$ are ripple rows, and rows above $x$ have only their
  outputs. Consequently,
  \begin{equation}
    \label{eq:app-one-row-total}
    D_{x,c}=\max\left\{C_x,\;o_x(c)+N-1-x\right\},
  \end{equation}
  where $C_x$ collects the terms independent of $c$, and $o_x(c)$ is the
  output level of row $x$ in $R(x,c)$.

  For $x\ge2$, the networks with $c=0$ and $c=1$ are identical. Now let
  $1\le c\le x-2$ and put $W=L(x,c+1)$. This level is the same in the
  networks with parameters $c$ and $c+1$. Expanding only the last-row
  recurrences gives
  \begin{align}
    o_x(c)&=\max\{W+2,\;a_c+2,\;\ell[c-1]+1\},
    \label{eq:app-one-row-c}\\
    o_x(c+1)&=\max\{W+1,\;a_c+2,\;\ell[c-1]+2\}.
    \label{eq:app-one-row-cplus}
  \end{align}
  Each of the three arguments changes by at most one. Hence the same is
  true for $o_x$ and, by \eqref{eq:app-one-row-total}, for $D_{x,c}$.

  At $c=x-1$,
  \[
  o_x(x-1)=
  \max\{a_x+2,\;a_{x-1}+2,\;\ell[x-2]+1\}
  \le\ell[x]+1.
  \]
  Rows below $x$ have their ripple levels, and a row-by-row induction
  above $x$ gives $o_i\le\ell[i]+1$. Thus
  $D_{x,x-1}\le\Drip(a)+1$.
\end{proof}

\begin{proof}[Proof of Theorem~\mainref{thm:integer-tail}]
  Fix $1\le j\le j_{\max}$ and an achievable delay
  $\Drip(a)+j$. Choose a network $M$ with this exact delay and put
  $B=\cells(M)-(N-1)$. Apply Lemma~\ref{lem:app-critical-path}. Since
  $b\in\mathcal I_a(j)$ and $x^*\le N-1$,
  \begin{align*}
  \Drip(a)+j
  &=a_b+r+q\\
  &\le a_b+B+1+N-1-b.
  \end{align*}
  Writing $\psi_a(t):=\emin(a)+t-a_t$, we obtain
  $\psi_a(b)\le B-j+1$. Therefore
  \[
  B\ge j-1+\psi_a(b)\ge\Delta_a(j).
  \]

  To prove attainability of this bound, choose a minimizer
  $t\in\mathcal I_a(j)$ in the definition of $\Delta_a(j)$ and put
  $B=\Delta_a(j)$ and $c=t-B$. Then
  \[
  c=a_t-\emin(a)-j+1\ge1.
  \]
  Also $t\ge2$, because $a_1\le \emin(a)$. Since
  $a_t\le \emin(a)+t-1$, we have $c\le t-j\le t-1$.
  In $R(t,c)$, start at input $t$, follow the row-$t$ cells from column
  $c$ to the output, and then follow the ripple rows above $t$. This
  path has $(t-c+1)+(N-1-t)=N-c$ computational cells, including the
  output cell of row $t$. Its level is
  \begin{align*}
  a_t+N-c
  &=a_t+N-t+\Delta_a(j)\\
  &\ge \emin(a)+N-1+j=\Drip(a)+j.
  \end{align*}
  Thus $D_{t,c}\ge\Drip(a)+j$.

  If $j=1$, then $c=t-1$, and the displayed lower bound together with
  Lemma~\ref{lem:app-one-row-threshold} gives exact delay
  $\Drip(a)+1$. In this case put $c^*=c$. For $j\ge2$,
  increase the parameter successively from $c$ to $t-1$. By
  Lemma~\ref{lem:app-one-row-threshold}, the final delay is at most
  $\Drip(a)+1<\Drip(a)+j$. Let $c^*\ge c$ be the largest parameter for
  which $D_{t,c^*}\ge\Drip(a)+j$. Then $c^*<t-1$ and
  $D_{t,c^*+1}<\Drip(a)+j$. Since all delays belong to
  $\Drip(a)+\mathbb Z$ and consecutive parameters change the delay by at
  most one, $D_{t,c^*}=\Drip(a)+j$. Its size is
  \[
  N-1+t-c^*\le N-1+t-c=N-1+\Delta_a(j).
  \]
  Together with the lower bound, this proves the exact formula and the
  one-row realization.
\end{proof}

\begin{proposition}[Growth and evaluation]
  \label{prop:app-integer-tail-growth}
  For $1\le j<j_{\max}$,
  $\Delta_a(j+1)\ge\Delta_a(j)+1$. The complete integer tail, together
  with optimal networks, can be computed in $O(N^3)$ time and $O(N^2)$
  working space.
\end{proposition}

\begin{proof}
  Let $t$ be a minimizer for $j+1$. Since
  $\mathcal I_a(j+1)\subseteq\mathcal I_a(j)$,
  \[
  \Delta_a(j+1)=j+\psi_a(t)
  \ge j+\min_{s\in\mathcal I_a(j)}\psi_a(s)
  =\Delta_a(j)+1.
  \]
  For the algorithm, enumerate all $O(N^2)$ pairs $(x,c)$. A row-by-row
  evaluation of $R(x,c)$ takes $O(N)$ time and $O(N)$ additional space.
  Keep the smallest size found at every achieved integer tail delay and
  store the corresponding pair. The tail has $O(N)$ points, so the
  retained results occupy $O(N)$ space. Recomputing a stored network
  gives the stated bounds.
\end{proof}

\subsection{Trees and Canonical Networks}

We first count the cells determined by an output tree. Call an internal
vertex \emph{additional} if its interval has a positive left endpoint.
These are precisely the vertices represented by internal cells in the
canonical network.

\begin{lemma}[Canonical tree networks]
  \label{lem:app-canonical-tree-network}
  If $U$ is the output tree at $x$ in a network $M$, then
  \begin{equation}
    \label{eq:app-output-tree-count}
    \cells(M)\ge N-1+x-d_U(0).
  \end{equation}
  For a tree $T$ on all $N$ inputs, its canonical network $M_T$ has
  \begin{equation}
    \label{eq:app-canonical-tree-count}
    \cells(M_T)=2N-2-d_T(0).
  \end{equation}
\end{lemma}

\begin{proof}
  A tree on inputs $0,\ldots,x$ has $x$ internal vertices. Exactly
  $d_U(0)$ of them lie on its left spine and have left endpoint zero.
  The remaining $x-d_U(0)$ internal vertices give internal cells of $M$.
  These cells are distinct from the $N-1$ mandatory outputs, which proves
  \eqref{eq:app-output-tree-count}. For a tree $T$ on all $N$ inputs, the
  canonical network contains precisely the cells at additional internal
  vertices and all mandatory outputs. There are $N-1-d_T(0)$ additional
  vertices, which gives~\eqref{eq:app-canonical-tree-count}.
\end{proof}

For a canonical network $M_T$, let $W_x(v)$ be the maximum number of
computational cells on a path from input $v$ to output $x$. A leaf $v$ is
\emph{critical} if $a_v+d_T(v)=D_T(a)$. A leaf that belongs to every
additional vertex defines a \emph{common trunk}. If the leaf is critical,
the trunk is called \emph{critical}.

\begin{lemma}[Stability of a common trunk]
  \label{lem:app-tree-stability}
  If one leaf $b$ belongs to every additional vertex of $T$, then
  \begin{equation}
    \label{eq:app-tree-stable-weights}
    W_x(v)\le
    \begin{cases}
    \max\{d_T(v),N-v\},&v\ge1,\\
    \max\{d_T(0),N-1\},&v=0.
    \end{cases}
  \end{equation}
  In particular,
  $\D(M_T,a)\le\max\{D_T(a),\Drip(a)\}$. The last output gives delay at
  least $D_T(a)$, so equality holds whenever $D_T(a)>\Drip(a)$.
\end{lemma}

\begin{proof}
  We first justify canonical replay. Let a vertex $u$ occupy $[l,r]$,
  and let its right subtree begin at $k$. The cell $(r,k)$ is active: it
  is either the root of that subtree or a diagonal source. There is no
  active cell $(r,z)$ with $l<z<k$. Indeed, such a cell would correspond
  to an internal vertex with right endpoint $r$. Along the right path to
  leaf $r$, ancestors of $u$ have left endpoint less than $l$, while
  proper descendants of $u$ have left endpoint at least $k$. Hence
  $\last(r,l)=k$, the next source after $l$. The left companion
  $(k-1,l)$ is also active. Induction on the subtree therefore shows
  that replay at every vertex recovers precisely that subtree.

  For the last output, the canonical tree gives $W_{N-1}(v)=d_T(v)$.
  For the other outputs, induct on the root split $T=(L,R)$, where $L$
  contains inputs $0,\ldots,k-1$.

  If $R$ is one leaf and $b\in L$, the claim for the remaining outputs
  follows by induction on $L$. If $b$ is the last leaf, no additional
  vertex can lie in $L$, so $L$ is the ripple. Its weights satisfy
  \eqref{eq:app-tree-stable-weights} directly.

  Now let $R$ be nontrivial. Its root is additional and therefore
  contains $b$. Consequently, $L$ has no additional vertices and is the
  ripple. Paths within $R$ are no longer than in the canonical network
  of $R$ itself, and $d_R(v)\le d_T(v)$, so induction applies to $R$.
  Paths within the ripple $L$ also satisfy the bound directly.

  It remains to consider a path from an input of $L$ to an output
  $x\ge k$, $x<N-1$. It passes through the output of $L$ and then uses
  at most $x-k+1$ cells in rows $k,\ldots,x$. The distance to the output
  of $L$ is $k-v$ for $v\ge1$ and $k-1$ for $v=0$. Hence
  \[
  \begin{gathered}
  W_x(v)\le x-v+1\le N-v\quad(v\ge1),\\
  W_x(0)\le x\le N-1.
  \end{gathered}
  \]
  This proves~\eqref{eq:app-tree-stable-weights}. Adding $a_v$ and taking
  the maximum over all inputs and outputs gives the final delay bound.
\end{proof}

\subsection{Extension, Normalization, and Proof of the Tree Formula}
\label{app:real-tail-proof}

For a tree $S$ on an interval of the profile, write $D_S$ for its delay.
The \emph{ripple tree} $LC_m$ on $m$ ordered leaves is defined by
$LC_1=\bullet$ and $LC_m=(LC_{m-1},\bullet)$. Thus its local depths are
$m-1$ at the leftmost leaf and $m-v$ at the $v$-th leaf for $v\ge1$.
We repeatedly use the following observation. If $LC_m$ is placed with
its root at depth $h$ on an interval having $s$ leaves to its right,
then all its leaf contributions are at most
\begin{equation}
  \label{eq:app-tail-cascade}
  \Drip(a)+h-s.
\end{equation}
Indeed, for a nonleftmost leaf this follows directly from the term
$a_v+N-v$ in the definition of $\Drip(a)$; for the leftmost leaf the
bound is only stronger.

For a profile $p$ and a real $D$, put
\[
\mu(p,D):=\max_{T:D_T(p)=D}d_T(0),
\]
where the maximum over the empty set is $-\infty$.

\begin{lemma}[Joint lowering and extension]
  \label{lem:app-tree-lowering-extension}
  For every width $N$, the following two statements hold.

  \noindent\textbf{(a) Unit lowering.} If $p$ is a profile on $N$
  inputs admitting a tree of exact delay $D$, and $\Drip(p)<D-1$, then
  \begin{equation}
    \label{eq:app-tree-lowering}
    \mu(p,D-1)\ge\mu(p,D)+1.
  \end{equation}

  \noindent\textbf{(b) Extension.} Let $U$ be a tree on inputs
  $0,\ldots,N-1$ such that
  $D_U=D>\Drip(a_0,\ldots,a_N)$ for some new arrival $a_N\ge0$.
  Then there is a tree $V$ on inputs $0,\ldots,N$ with
  \begin{equation}
    \label{eq:app-tree-extension}
    D_V=D,\qquad d_V(0)\ge d_U(0)+2.
  \end{equation}
\end{lemma}

\begin{proof}
  We prove (a) and (b) together by induction on $N$. The base $N=1$ is
  vacuous, since the only tree has delay $a_0=\Drip(a)$.

  For (a), choose a tree $U$ attaining $\mu(p,D)$ and write
  $U=(L,R)$, where $|L|=k$ and $|R|=r=N-k$.

  Suppose first that $R$ contains a critical leaf. Replacing $L$ by
  $LC_k$ preserves this critical contribution. By
  \eqref{eq:app-tail-cascade} with $h=1$ and $s=r$, all contributions in
  the replacement are at most $\Drip(p)+1-r<D-1$. Maximality of $d_U(0)$
  therefore implies that the replacement cannot increase $d(0)$. Since
  $d_L(0)\le k-1$, equality holds only if $L=LC_k$.

  If $r=1$, then $U=LC_N$ and $D_U=\Drip(p)<D-1$, a contradiction.
  Hence $r\ge2$ and $R=(A,B)$. Consider the rotation
  $(L,(A,B))\mapsto((L,A),B)$. It increases $d(0)$ by one, increases
  depths in $L$ by one, leaves depths in $A$ unchanged, and decreases
  depths in $B$ by one. If $A$ contained a critical leaf, the rotated
  tree would still have delay $D$: the cascade estimate with $h=2$ and
  $s=r$ bounds the new contributions from $L$ by
  $\Drip(p)+2-r<D-1$. This would contradict maximality. Thus all
  critical leaves of $R$ lie in $B$.

  The block $B$ is not a single leaf. Otherwise that last leaf would
  have depth two, and its criticality would give
  $a_{N-1}+2=D$, whereas
  $\Drip(p)\ge a_{N-1}+1=D-1$, contrary to the hypothesis. Put
  $\alpha=|A|$ and define
  \[
  W=((LC_k,LC_\alpha),B).
  \]
  The cascade estimate with $h=2$ and $s=r$ bounds contributions from
  the first block by $\Drip(p)+2-r<D-1$. With $h=2$ and $s=|B|$, it
  bounds contributions from $LC_\alpha$ by
  $\Drip(p)+2-|B|\le\Drip(p)<D-1$. Depths in $B$ decrease by one:
  formerly noncritical leaves become strictly smaller than $D-1$, and
  critical leaves have contribution exactly $D-1$. Consequently,
  $D_W=D-1$ and $d_W(0)=d_U(0)+1$, proving this case.

  Now suppose that all critical leaves lie in $L$, so $D_L=D-1$.
  Assume first that $r\ge2$. The ripple threshold of the prefix ending
  at the first leaf $k$ of $R$ is at most $\Drip(p)$, so statement (b)
  for width $k<N$ extends $L$ by that leaf to a tree $L'$ with
  $D_{L'}=D-1$ and $d_{L'}(0)\ge d_L(0)+1$. Delete the first leaf of
  $R$ and suppress the resulting degree-two vertex. This gives a tree
  $Q$ on the remaining leaves whose depths do not exceed their former
  depths in $R$. The tree $V=(L',Q)$ has delay $D$, while
  \[
  d_V(0)\ge d_L(0)+2=d_U(0)+1,
  \]
  contradicting maximality. Thus $r=1$.

  In this remaining case the last leaf is harmless because
  $a_{N-1}+1\le\Drip(p)<D-1$. Moreover,
  $\Drip(p_L)+1\le\Drip(p)<D-1$, so statement (a) for $N-1$ gives a tree
  $L_1$ with $D_{L_1}=D-2$ and $d_{L_1}(0)\ge d_L(0)+1$. The tree
  $W=(L_1,R)$ has delay $D-1$ and $d_W(0)\ge d_U(0)+1$. This completes
  the induction step for (a).

  For (b), let $U_0$ maximize $d(0)$ among trees of delay $D$ on
  $p=(a_0,\ldots,a_{N-1})$. Since
  $\Drip(a_0,\ldots,a_N)\ge\Drip(p)+1$, we have $\Drip(p)<D-1$.
  Statement (a), already proved for width $N$, gives a tree $W$ with
  $D_W=D-1$ and
  $d_W(0)\ge d_{U_0}(0)+1\ge d_U(0)+1$. Set $V=(W,N)$. Old critical
  leaves give delay $D$, while
  $a_N+1\le\Drip(a_0,\ldots,a_N)<D$. Hence $D_V=D$ and
  $d_V(0)=d_W(0)+1\ge d_U(0)+2$.
\end{proof}

We need only the following iterated form of part~(b). If $U$ is a tree
on $[0,u]$ with $D_U=D>\Drip(a_0,\ldots,a_z)$ and $z>u$, then there is
a tree $V$ on $[0,z]$ such that
\begin{equation}
  \label{eq:app-tree-iterated-extension}
  D_V=D,\qquad d_V(0)\ge d_U(0)+(z-u).
\end{equation}
Indeed, at every added leaf the ripple threshold of the current profile
is at most that of the full profile, so part~(b) applies repeatedly.

The right subtrees along the path from the root to leaf $0$ are called
the \emph{side blocks} of the left spine. A \emph{caterpillar} is a tree
in which every internal vertex has at least one leaf child; the side of
that child may vary.

\begin{lemma}[Splitting toward a critical leaf]
  \label{lem:app-critical-leaf-splitting}
  Let $b$ be a critical leaf of depth $d<|I|-1$ in a tree $S$ on an
  interval $I$, so $D_S=a_b+d$. Then there is a tree $S'$ on the same
  interval in which $b$ has depth $d+1$ and
  $D_{S'}=a_b+d+1$.
\end{lemma}

\begin{proof}
  Let $C_1,\ldots,C_d$ be the sibling subtrees along the path to $b$,
  with the root of $C_i$ at depth $i$. Criticality of $b$ gives
  $D_{C_i}\le a_b+d-i$. Since $d<|I|-1$, some $C_i$ has at least two
  leaves. Write $C_i=(X,Y)$; then
  \[
  D_X,D_Y\le D_{C_i}-1\le a_b+d-i-1.
  \]
  Let $P$ be the subtree continuing the path to $b$. If $C_i$ is a left
  sibling, replace
  \[
  ((X,Y),P)\longmapsto(X,(Y,P));
  \]
  if it is a right sibling, replace
  \[
  (P,(X,Y))\longmapsto((P,X),Y).
  \]
  Both replacements preserve leaf order and increase the depth of $P$,
  and hence that of $b$, by exactly one.

  Sibling subtrees before $C_i$ keep their positions and receive a
  target delay larger by one. Those after $C_i$ move down by one, so
  their old bounds remain valid. The new blocks $X,Y$ occupy positions
  $i$ and $i+1$, and the displayed bound is strictly below both new
  allowances $a_b+d+1-i$ and $a_b+d-i$. Thus $b$ supplies exactly
  $a_b+d+1$, and no other leaf exceeds it.
\end{proof}

\begin{proposition}[Normal form of every maximizer]
  \label{prop:app-tail-normalization}
  Let $D>\Drip(a)$, and let $T$ maximize $d_T(0)$ among trees with
  $D_T(a)=D$. Then exactly one side block of its left spine is
  nontrivial, that block is a caterpillar, and every critical leaf lies
  in it.
\end{proposition}

\begin{proof}
  We induct on $N$; the base $N=1$ is vacuous. Write
  $T=(L,R)$, $|L|=\ell$, and $|R|=r$.

  If $r=1$, the last leaf is not critical, since
  $a_{N-1}+1\le\Drip(a)<D$. Hence $D_L=D-1$. Also
  $D-1>\Drip(a_0,\ldots,a_{N-2})$, because the prefix threshold is at
  most the full threshold minus one. The tree $L$ must maximize $d_L(0)$
  at its exact delay: replacing it by a better tree would increase
  $d_T(0)$ without changing $D$. By induction, $L$ has the required
  normal form, and adjoining the singleton right side block preserves
  it.

  Now let $r\ge2$. Suppose first that $L$ contains a critical leaf, so
  $D_L=D-1$. Let $u$ be the first leaf of $R$ and put $L'=(L,u)$.
  Since $u$ has depth at least two in $T$, we have $a_u\le D-2$.
  Therefore $D_{L'}=D$ and $d_{L'}(0)=d_L(0)+1$. Applying
  \eqref{eq:app-tree-iterated-extension} to add the remaining leaves of
  $R$ gives a tree of delay $D$ whose leftmost depth is greater than
  $d_T(0)$, a contradiction. Thus all critical leaves lie in $R$.

  Replace $L$ by $LC_\ell$. The cascade estimate with $h=1$ and $s=r$
  makes all its contributions smaller than $D$. This replacement cannot
  increase $d(0)$, so $d_L(0)=\ell-1$, which means $L=LC_\ell$. All
  critical leaves remain in $R$, and $D_R=D-1=:F$.

  Write $R=(A,B)$. If $A$ contained a critical leaf, the rotation
  $(LC_\ell,(A,B))\mapsto((LC_\ell,A),B)$ would preserve its
  contribution $D$, decrease all depths in $B$, and increase $d(0)$.
  The cascade estimate with $h=2$ and $s=r$ keeps the left block below
  $D$, so this contradicts maximality. Consequently, all critical
  leaves of $R$ lie in $B$ and $D_B=F-1$.

  If $|A|\ge2$, delete its first leaf $\ell$ and suppress the resulting
  degree-two vertex, obtaining $A^-$. Depths in $A^-$ do not increase,
  so $R^-=(A^-,B)$ has delay $F$. Here $r-1\ge2$, because $B$ is
  nonempty. Thus $T^-=(LC_{\ell+1},R^-)$ has delay $D$ by the cascade
  estimate, but $d_{T^-}(0)=\ell+1>d_T(0)$. This contradiction proves
  $|A|=1$, and hence $R=(\ell,B)$.

  Finally, suppose that $B$ is not a caterpillar. Choose a critical leaf
  $b$ of local depth $\delta$ in $B$. If $\delta=|B|-1$, every sibling
  subtree on its path would be a leaf and $B$ would be a caterpillar.
  Hence $\delta\le|B|-2$. Lemma~\ref{lem:app-critical-leaf-splitting}
  gives a tree $B'$ on the same interval with $D_{B'}=F$. Then
  $T'=(LC_{\ell+1},B')$ has delay $D$: the cascade is safe because
  $|B|\ge4$, and $B'$ is attached at depth one. Again
  $d_{T'}(0)=\ell+1>d_T(0)$, a contradiction. Therefore $B$ is a
  caterpillar. Attaching the singleton left child $\ell$ keeps $R$ a
  caterpillar, which is the unique nontrivial side block of $T$.
\end{proof}

\begin{proof}[Proof of Theorem~\mainref{thm:real-tail-tree}]
  Fix $D>\Drip(a)$ and write $\mu=\mu(a,D)$.

  For the lower bound, let $M$ be any network of overall delay $D$, and
  choose an output row $x$ of maximum level. Its output tree $U$ on
  $[0,x]$ has $D_U=D$. Iterated extension
  \eqref{eq:app-tree-iterated-extension} gives a tree $T$ on all $N$
  inputs with $D_T=D$ and
  $d_T(0)\ge d_U(0)+N-1-x$. By
  Lemma~\ref{lem:app-canonical-tree-network},
  \[
  \cells(M)\ge N-1+x-d_U(0)
  \ge2N-2-d_T(0)\ge2N-2-\mu.
  \]
  In particular, a network of delay $D$ cannot exist if there is no tree
  of that delay.

  Conversely, let $T$ attain $\mu$. By
  Proposition~\ref{prop:app-tail-normalization}, its only nontrivial
  side block is a caterpillar. Either leaf of its deepest cherry belongs
  to every internal vertex of that caterpillar, and hence to every
  additional vertex of $T$. Lemma~\ref{lem:app-tree-stability} therefore
  gives $\D(M_T,a)=D$, while
  Lemma~\ref{lem:app-canonical-tree-network} gives
  $\cells(M_T)=2N-2-\mu$. Together with the lower bound, this proves
  achievability exactly when a tree exists, formula
  \maineqref{eq:real-tail-tree}, and optimality of the canonical network of
  every maximizing tree.
\end{proof}

\subsection{Dynamic Programming for the Real Tail}

For a fixed real $D$, define the integer capacities
\[
c_v=\lfloor D-a_v\rfloor\qquad(0\le v<N).
\]
For an interval $[l,r]$, an integer $h\ge0$, and $q\in\{0,1\}$, let
$F_{l,r}(h,q)$ be the maximum local depth of the leftmost leaf over trees
on $[l,r]$ such that every local depth $d(v)$ satisfies
\[
d(v)\le c_v-h.
\]
The flag $q=1$ additionally requires at least one leaf with
$a_v+h+d(v)=D$. The flag $q=0$ imposes no criticality requirement.
Infeasible states have value $-\infty$.

\begin{theorem}[Single-delay tree dynamic program]
  \label{thm:app-real-tail-dp}
  The maximum in formula~\maineqref{eq:real-tail-tree} is
  $F_{0,N-1}(0,1)$. If this value is $-\infty$, delay $D$ is not
  achievable; otherwise,
  \[
  \sexact(D)=2N-2-F_{0,N-1}(0,1).
  \]
  At a leaf,
  \begin{equation}
    \label{eq:app-tail-dp-base}
    F_{l,l}(h,q)=0
  \end{equation}
  exactly when $h\le c_l$ and, for $q=1$, also $a_l+h=D$. For $l<r$,
  \begin{align}
    F_{l,r}(h,q)={}&
    \max_{\substack{l<k\le r\\q_L+q_R=q}}\Bigg\{
    \notag\\
    &\quad 1+F_{l,k-1}(h+1,q_L):
    \notag\\
    &\qquad F_{k,r}(h+1,q_R)>-\infty\Bigg\}.
    \label{eq:app-tail-dp-rec}
  \end{align}
  Here $q_L,q_R\in\{0,1\}$, and an empty maximum is $-\infty$.
  One delay takes $O(N^4)$ time and $O(N^3)$ memory, including
  reconstruction of a maximizing tree and its canonical optimal network.
\end{theorem}

\begin{proof}
  For integer depths, $a_v+d(v)\le D$ is equivalent to
  $d(v)\le c_v$. Equality $a_v+d(v)=D$ is possible only at
  $d(v)=c_v$. In a state with parameter $h$, the global depth is
  $h+d(v)$. This proves the leaf base and the root interpretation.

  A root split $[l,r]=[l,k-1]\sqcup[k,r]$ adds one to the global depth
  parameter of both children. The leftmost leaf of the whole tree is the
  leftmost leaf of the left child, whose local depth therefore increases
  by one. The right child only has to be feasible. When $q=1$, the flag
  is assigned to exactly one child, while the other child remains
  unconstrained. Since $q=0$ does not forbid critical leaves, the same
  recurrence also covers trees with critical leaves in both children.
  Induction on interval length
  proves~\eqref{eq:app-tail-dp-rec}.

  Only $0\le h\le N-1$ is needed. There are $O(N^2)$ intervals, $O(N)$
  values of $h$, and two flags. Thus the table and its backpointers use
  $O(N^3)$ memory. Enumerating all splits and the two possible
  allocations of flag $1$ takes $O(N^4)$ total time. Backpointers recover
  a maximizing tree. By Proposition~\ref{prop:app-tail-normalization}
  and Lemma~\ref{lem:app-tree-stability}, its canonical network has
  delay exactly $D$; by the tree formula, this network is optimal. It
  has $O(N)$ cells and can be written down directly within the stated
  bounds.
\end{proof}

Every achievable tail delay has the form $D=a_v+j$ for some input $v$ and
an integer $1\le j\le N-1$. Group the candidates by their common
fractional part $\varphi\in[0,1)$. For one such class, write
$D=\varphi+H$ with integer $H$ and define
\[
\gamma_v^{(\varphi)}=\lfloor\varphi-a_v\rfloor,
\qquad
\lambda_v^{(\varphi)}=a_v-\varphi.
\]
Let $\widetilde F_{l,r}(\rho,q)$ be the analogue of $F_{l,r}(h,q)$ with the depth
bound and criticality condition replaced by
\[
\begin{gathered}
d(v)\le\gamma_v^{(\varphi)}-\rho,\\
\lambda_v^{(\varphi)}+\rho+d(v)=0
\quad\text{when }q=1.
\end{gathered}
\]

\begin{theorem}[Grouped dynamic program]
  \label{thm:app-grouped-tail-dp}
  For every $D=\varphi+H$ in one fractional class,
  \begin{equation}
    \label{eq:app-grouped-root}
    F_{0,N-1}(0,1)=\widetilde F_{0,N-1}(-H,1).
  \end{equation}
  The leaf base is $\rho\le\gamma_l^{(\varphi)}$, with the additional
  condition $\lambda_l^{(\varphi)}+\rho=0$ when $q=1$. For $l<r$,
  \begin{align}
    \widetilde F_{l,r}(\rho,q)={}&
    \max_{\substack{l<k\le r\\q_L+q_R=q}}\Bigg\{
    \notag\\
    &\quad 1+\widetilde F_{l,k-1}(\rho+1,q_L):
    \notag\\
    &\qquad\widetilde F_{k,r}(\rho+1,q_R)>-\infty\Bigg\}.
    \label{eq:app-grouped-rec}
  \end{align}
  One class takes $O(N^4)$ time and $O(N^3)$ memory. Consequently, the
  exact real-tail sizes for all candidates, their maximizing trees, and
  their canonical optimal networks take $O(N^5)$ total time and
  $O(N^3)$ working memory when classes are processed and the witnesses
  are output sequentially.
\end{theorem}

\begin{proof}
  For $D=\varphi+H$,
  \[
  c_v=\lfloor D-a_v\rfloor=H+\gamma_v^{(\varphi)}.
  \]
  Put $\rho=h-H$. Then
  \[
  c_v-h=\gamma_v^{(\varphi)}-\rho
  \]
  and
  \[
  a_v+h+d(v)=D
  \quad\Longleftrightarrow\quad
  \lambda_v^{(\varphi)}+\rho+d(v)=0.
  \]
  Thus the leaf bases of $F$ and $\widetilde F$ coincide. A root split
  increments both $h$ and $\rho$ by one. Induction on intervals proves
  $F_{l,r}(h,q)=\widetilde F_{l,r}(h-H,q)$, which gives~\eqref{eq:app-grouped-root}
  and~\eqref{eq:app-grouped-rec}.

  It remains to bound the number of values of $\rho$ needed for all tail
  candidates in the class. If $D=a_v+j>\Drip(a)$ and $j\le N-1$, then
  $a_v>\emin(a)$. Hence $v\ge1$, and the definition of
  $\emin(a)$ gives
  \[
  a_v\le \emin(a)+v-1\le \emin(a)+N-2.
  \]
  Every tail candidate therefore satisfies
  \[
  N-1+\emin(a)<D\le \emin(a)+2N-3.
  \]
  These candidates lie in an interval of length at most $N-2$, so their
  integer parameters $H$ take $O(N)$ values. A root call uses
  $\rho=-H$, and a descent through a tree adds $h\le N-1$. Thus $O(N)$
  values of $\rho$ suffice for the whole class.

  The class therefore has $O(N^3)$ states and backpointers, and all its
  split transitions cost $O(N^4)$. There are at most $N$ fractional
  classes. Reconstruction proceeds as in the single-delay algorithm.
  Keeping only the current class table gives the stated memory bound.

\end{proof}

\section{Proofs for Bounded-Span Front Computation}
\label{app:bounded-span-proofs}

\subsection{Exact Budget Rounding}

\begin{proof}[Proof of Theorem~\mainref{thm:budget-level-rounding}]
For an input $v$, identity~\maineqref{eq:level-rounding} is the definition
of $b_v$. Let a cell $c$ combine signals $u$ and $v$, and assume the
identity for both operands. Then
\begin{align*}
\ell_c(M,b)
&=1+\max\{\ell_u(M,b),\ell_v(M,b)\}\\
&=H+1+\max\Bigl\{
  \left\lceil\ell_u(M,a)-D\right\rceil,\\
&\qquad \left\lceil\ell_v(M,a)-D\right\rceil
\Bigr\}\\
&=H+\left\lceil
  1+\max\{\ell_u(M,a),\ell_v(M,a)\}-D
\right\rceil\\
&=H+\left\lceil\ell_c(M,a)-D\right\rceil .
\end{align*}
The third equality uses $\lceil x+1\rceil=\lceil x\rceil+1$ and the
commutation of the ceiling with a finite maximum. Induction over the
network cells proves the claim.

For output $x$, the proved identity gives
\begin{align*}
o_x(M,b)\le H
&\Longleftrightarrow
\left\lceil o_x(M,a)-D\right\rceil\le0\\
&\Longleftrightarrow
o_x(M,a)\le D .
\end{align*}
Taking the maximum over all outputs shows that $(a,D)$ and $(b,H)$ have
exactly the same budget-feasible networks. Since rounding does not
change network size,
\[
\sbudget(a,D)=\sbudget(b,H).
\]
Thus every optimal network returned for $(b,H)$ is also optimal for
$(a,D)$.
\end{proof}

If nonnegative arrival times are required, choose an integer
$K\ge-\min_v b_v$ and replace $(b,H)$ by $(b+K\mathbf1,H+K)$. This common
shift preserves feasibility, optimality, and the optimal networks.

The reduction preserves budget inequalities, but not exact delay. In
particular,
\[
o_x(M,b)=H
\quad\Longleftrightarrow\quad
D-1<o_x(M,a)\le D .
\]
Consequently, exact-delay optimization on the rounded instance does not
solve exact-delay optimization on the original real instance.

\subsection{Proof of the Boundary Horizon}

For a classical zero-deficiency network $M$, the primal fan-in tree is its
last-output tree $T$. The primal fan-out tree propagates input $0$ to all
outputs. By the classical characterization in Corollary~2.3
of~\cite{zhu2006}, $M$ consists of these two trees, the last output is
latest at the zero profile, and their common path contains $d$ vertices,
one at each depth. We also use the resulting profile-independent domination
of output trees: if $T_x$ is the tree of output $x$, then
$D_{T_x}(p)\le D_T(p)$ for every real profile $p$.

\begin{lemma}[Canonical clean deletion]
\label{lem:app-deq-clean-deletion}
Let $M$ be a classical zero-deficiency network of zero-profile depth $d$,
other than the ripple network, and let $T$ be its last-output tree. Then
\begin{equation}
\cells(M)=2N-2-d,
\qquad d_T(0)=d.
\label{eq:app-deq-zd-tree}
\end{equation}
Moreover, for every real profile $p$,
\begin{equation}
\D(M,p)=D_T(p)=\max_v\bigl(p_v+d_T(v)\bigr).
\label{eq:app-deq-last-output}
\end{equation}
Delete the bottom cell of the leftmost nonempty internal column. The
resulting network $M'$ is valid and zero-deficiency, has one fewer cell,
and has zero-profile depth $d+1$. On the last-output tree, this deletion is
the left rotation
\begin{equation}
(A,(B_1,B_2))\longmapsto((A,B_1),B_2)
\label{eq:app-deq-rotation}
\end{equation}
at a node of the left spine, where $A$ is a ripple tree.
\end{lemma}

\begin{proof}
Equality in Snir's fan-in/fan-out argument identifies the cells outside
column zero with the internal vertices of $T$ and gives
\eqref{eq:app-deq-zd-tree}. The output-tree domination stated above gives
$\D(M,p)=\max_x D_{T_x}(p)=D_T(p)$, which
proves~\eqref{eq:app-deq-last-output}.

For the deletion, let $y$ be the smallest positive column containing an
internal cell, and choose the largest row $r$ containing $(r,y)$. No
higher row contains a cell in column $y$, so validity follows from
Lemma~\ref{lem:app-left-deletion-validity}. Put
$q=\last(r,y)-1$. The primal fan-out structure places outputs $q$ and $r$
on the same output chain, with $q$ preceding $r$, and hence gives
$o_q\le o_r$ for the zero profile.
Thus the deletion does not leak. Lemma~\ref{lem:app-output-propagation}
gives $\D(M',0)\le d+1$. On the other hand, the generalized Snir bound
and $\cells(M')=2N-2-d-1$ give $\D(M',0)\ge d+1$. Hence $M'$ is
zero-deficiency of depth $d+1$.

In the tree representation, the deleted cell is the root of the first
nontrivial side block of the left spine. Its parent therefore has the
form on the left of~\eqref{eq:app-deq-rotation}. Minimality of $y$
implies that $A$ has no additional internal vertices and hence is a
ripple tree. The rotation removes precisely the selected cell and
increases the left-spine depth by one.
\end{proof}

\begin{proof}[Proof of Theorem~\mainref{thm:deq-span}]
Let $M$ be a classical zero-deficiency network of depth $d$, and write
$A=\max_v a_v$ and $e=\emin(a)$. By
Lemma~\ref{lem:app-deq-clean-deletion}, the overall delay under every
profile is the delay of the last-output tree. Hence the slack defined
in~\eqref{eq:app-z-slack} equals the deficiency:
\begin{equation}
\operatorname{slack}(M,a)
=\cells(M)+\D(M,a)-f(a)
=\defm(M,a).
\label{eq:app-deq-slack-deficiency}
\end{equation}
Moreover, $\D(M,a)\le d+A$, and therefore
\begin{equation}
0\le\operatorname{slack}(M,a)
=\D(M,a)-d-e\le A-e.
\label{eq:app-deq-initial-slack}
\end{equation}
If the slack is positive, $M$ is not the ripple network, because the
ripple network belongs to the equality class for every profile.

Put
\[
t:=N-1-d,\qquad H_R:=N-1+e=\Drip(a),
\]
and define
\[
q_v:=a_v+d_T(v)+t,\qquad
P:=\max_v q_v=\D(M,a)+t.
\]
Since $\cells(M)=N-1+t$,
\begin{equation}
\operatorname{slack}(M,a)=P-H_R.
\label{eq:app-deq-potential}
\end{equation}

Apply the canonical deletion of
Lemma~\ref{lem:app-deq-clean-deletion}. The new zero-profile depth is $d+1$,
so $t$ decreases by one. Suppose that the rotation node has depth $k$
and that its ripple subtree $A$ has $j$ leaves. Since the leftmost leaf
of $T$ has depth $d$, we have $k+j=d$. For leaves of $A$,
\begin{equation}
d_T(v)+t=
\begin{cases}
d+t=N-1,&v=0,\\
k+j+1-v+t=N-v,&1\le v<j .
\end{cases}
\label{eq:app-deq-ripple-potential}
\end{equation}
The definition of $e$ therefore gives $q_v\le H_R$ throughout $A$.
Under the rotation, depths in $A$ increase by one, depths in $B_1$
remain unchanged, depths in $B_2$ decrease by one, and all other depths
remain unchanged. Simultaneously, $t$ decreases by one. Thus the new
values $q_v'$ are unchanged on $A$, decrease by one on $B_1$ and outside
the rotation, and decrease by two on $B_2$. Consequently,
\[
P'\le\max\{H_R,P-1\}.
\]
Using~\eqref{eq:app-deq-potential}, nonnegativity of slack, and
\eqref{eq:app-deq-last-output} for the resulting zero-deficiency network
gives
\begin{equation}
0\le\operatorname{slack}(M',a)
\le\max\{0,\operatorname{slack}(M,a)-1\}.
\label{eq:app-deq-slack-drop}
\end{equation}
By~\eqref{eq:app-deq-slack-deficiency}, the first network of zero slack
belongs to the equality class under $a$.

Starting with slack $\delta$, at most $\lceil\delta\rceil$ deletions are
required. If $r\le\lceil\delta\rceil$ deletions are made, the resulting
network has size $2N-2-d-r$ and equality-class delay
\[
f(a)-\cells(M^{(r)})=d+r+e
\le d+e+\lceil\delta\rceil .
\]
Therefore
\[
\Deq(a)\le d+e+\lceil\delta\rceil
\le d+e+\lceil A-e\rceil .
\]
Choosing $d=d_{\min}(N)$ proves the real bound. The second estimate
follows from $e+\lceil A-e\rceil\le A+1$. For an integer profile, $A$
and $e$ are integers, so the ceiling disappears and
$\Deq(a)\le d_{\min}(N)+A$.
\end{proof}

After subtracting $\min_v a_v$ from every arrival time, additive-shift
invariance gives $A=R(a)$. Thus the normalized forms are
\[
\Deq(a)\le d_{\min}(N)+e+\lceil R(a)-e\rceil
\le d_{\min}(N)+R(a)+1
\]
for a real profile and $\Deq(a)\le d_{\min}(N)+R(a)$ for an integer
profile. Every input-to-last-output path contains at least one cell, so
a normalized profile also satisfies $\Dmin(a)\ge R(a)+1$. In the integer
case, the deficiency band consequently contains at most
$d_{\min}(N)-1=O(\log N)$ integer delays.

\subsection{State Complexity of the Integer Dynamic Program}

The following bound concerns only the size of the explicit AP2 state
graph and its evaluation. It does not assume or establish completeness
of the pruning rule.

For completeness, we recall the state format used by
AP2~\cite{lindac2024}. A state consists of an input interval, a
remaining depth bound $d$, and an integer context
$(p_0,\ldots,p_m)$. Here $p_0$ is the deadline of the output under
consideration, while $p_1,\ldots,p_m$ are depth parameters of the
already available context signals. Under a global depth cap $D$, the
reachable states satisfy
\[
D\ge p_0>p_1>\cdots>p_m\ge d.
\]
These ordering and range invariants are the only properties of AP2
needed for the state count below; its recurrence and pruning rule are
not otherwise used.

\begin{lemma}[Depth-capped state count]
\label{lem:app-lin-state-count}
For an integer profile, the interval AP2 dynamic program with depth cap
$D$ has
\[
O\!\left(N^2(D+1)2^D\right)
\]
states. With explicit profiles and backpointers, full split enumeration
takes
\begin{equation}
T_{\mathrm{Lin}}(N,D)
=O\!\left(N^3(D+1)^2 2^D\right)
\label{eq:app-lin-time}
\end{equation}
operations and
\begin{equation}
M_{\mathrm{Lin}}(N,D)
=O\!\left(N^2(D+1)^2 2^D\right)
\label{eq:app-lin-memory}
\end{equation}
memory. Backpointers recover an attaining network for every computed
state.
\end{lemma}

\begin{proof}
For a fixed interval and remaining depth $d$, the shifted context
components $p_i-d$ are distinct integers in
$\{0,\ldots,D-d\}$. The map
\[
(p_0,\ldots,p_m)\longmapsto\{p_i-d:0\le i\le m\}
\]
is injective into the subsets of this set. Hence there are at most
$2^{D-d+1}=O(2^D)$ contexts per interval and remaining depth. There are
$O(N^2)$ interval indices and $D+1$ depth values, which proves the state
bound.

A state has $O(ND)$ split and context transitions, and its explicit
profile and backpointer record contains $O(D+1)$ entries. Multiplying
the state count by these factors gives~\eqref{eq:app-lin-time}
and~\eqref{eq:app-lin-memory}. Following backpointers from a root state
recovers its attaining network within the same asymptotic bounds.
These are state-count and reconstruction statements only. Optimality of
the returned root value is a separate exactness assertion.
\end{proof}

\subsection{Assembly of the Complete Fronts}

\begin{lemma}[Profiles produced by bounded-span rounding]
\label{lem:app-rounded-span}
Let $a$ be normalized so that $\min_v a_v=0$ and $\max_v a_v=R$, and let
$D$ satisfy $\Dmin(a)\le D\le U$, where
\[
U:=\lceil R\rceil+d_{\min}(N)+1.
\]
For $H=\lfloor D\rfloor$ and
$b_v^{(D)}=H+\lceil a_v-D\rceil$, the profile $b^{(D)}$ is nonnegative,
has zero minimum, and satisfies
\begin{equation}
\max_v b_v^{(D)}\le\lceil R\rceil,
\qquad
\Deq\!\left(b^{(D)}\right)
\le\lceil R\rceil+d_{\min}(N)<U.
\label{eq:app-rounded-span}
\end{equation}
Moreover, $H\le U$.
\end{lemma}

\begin{proof}
Since $\lceil-D\rceil=-H$,
\[
b_v^{(D)}\ge H+\lceil-D\rceil=0.
\]
At an index with $a_v=0$, equality holds, so the minimum is zero. Write
$D=H+\theta$ with $0\le\theta<1$. Then
\[
b_v^{(D)}=\left\lceil a_v-\theta\right\rceil
\le\lceil a_v\rceil\le\lceil R\rceil .
\]
Theorem~\mainref{thm:deq-span}, applied to the integer profile $b^{(D)}$,
gives the boundary estimate in~\eqref{eq:app-rounded-span}. Finally,
$D\le U$ implies $H=\lfloor D\rfloor\le U$.
\end{proof}

\begin{proof}[Proof of Theorem~\mainref{thm:bounded-span-budget}]
Normalize the profile by subtracting its minimum arrival time. This
shifts all delays and budgets by the same constant and leaves every
optimal network unchanged. Compute $\Dmin$ by interval dynamic
programming. The shared pushdown algorithm computes $\Deq$ and recovers
the equality-lattice witnesses by Theorem~\ref{thm:app-z-pushdown-poly}.

Consider first an integer profile of span $R$, and put
$U=R+d_{\min}(N)$. Theorem~\mainref{thm:deq-span} gives $\Deq\le U$. Query
Lin-DP at every integer delay in
$[\Dmin,\Deq)$. There are only $O(d_{\min}(N))=O(\log N)$ such queries,
because $\Dmin\ge R+1$. Under the stated exactness premise, these queries
return all budget-optimal sizes and attaining networks in the deficiency
band. By~\maineqref{eq:integer-deficiency-budget}, these values also give
the exact-delay front there. Moreover, strict decrease
in~\maineqref{eq:integer-deficiency-monotonicity} forces every returned
budget-optimal network to have actual delay exactly $D$. A smaller
achievable delay would give a strictly smaller budget-optimal size.
Thus the same networks are optimal exact-delay witnesses.

Theorem~\mainref{thm:equality-exact-front} and
Theorem~\mainref{thm:equality-budget-front} give the equality-zone fronts,
and the pushdown derivation records supply their optimal witnesses. Theorem~\mainref{thm:integer-tail} and its constructive enumeration
cover the strict tail. Thus the complete exact-delay and budget fronts
and their optimal networks are obtained.

By Lemma~\ref{lem:app-lin-state-count}, the dynamic-programming queries
take
\[
O\!\left(N^3(U+1)^2 2^U\log N\right)
\]
total time and $O(N^2(U+1)^2 2^U)$ working memory, apart from the
stored witnesses. Adding the boundary algorithm gives total bounds
\[
O\!\left(N^{19}+N^3(U+1)^2 2^U\log N\right)
\]
for time and
\[
O\!\left(N^{13}+N^2(U+1)^2 2^U\right)
\]
for working memory. The tail computation and pushdown witness recovery
do not increase these bounds.

Now consider a normalized real profile of span $R$, and put
$U=\lceil R\rceil+d_{\min}(N)+1$. By Theorem~\mainref{thm:deq-span},
$\Deq\le d_{\min}(N)+R+1\le U$. Every change of the budget function
before $\Deq$ occurs at an achievable delay. By Lemma~\mainref{lem:delay-lattice},
all candidates belong to
\[
\mathcal C:=
\{a_v+r:\ r\in\mathbb Z,\ 0\le r\le N-1,
\ \Dmin\le a_v+r<\Deq\}.
\]
Since $\Deq\le U$, this set has $O(NU)$ elements.

For each $D\in\mathcal C$, construct the rounded instance of
Theorem~\mainref{thm:budget-level-rounding}.
Lemma~\ref{lem:app-rounded-span} shows that it is nonnegative, has zero
minimum, has maximum at most $\lceil R\rceil$, and has integer budget
$H\le U$. Theorem~\mainref{thm:deq-span} also shows that its complete
deficiency band lies below the horizon $U$. Under the exactness premise,
the integer query therefore returns the exact budget optimum and an
optimal network for the original real query. Processing candidates
sequentially takes
\[
O\!\left(N^4(U+1)^3 2^U\right)
\]
dynamic-programming operations and
\[
O\!\left(N^2(U+1)^2 2^U\right)
\]
working memory. Including boundary computation adds $O(N^{19})$ time
and $O(N^{13})$ memory.

The sorted candidate values determine the budget function throughout
the deficiency band, because it is constant between consecutive
candidate delays. Their backpointer networks provide optimal witnesses
on every such interval. The pushdown derivation records supply the
equality-lattice witnesses directly. The equality-interval formula and
the ripple network then complete the real budget front and all its
optimal witnesses. No real exact-delay query is used or implied.

Finally, $d_{\min}(N)=O(\log N)$. If $R$ is fixed, or uniformly if
$R=O(\log N)$, then $U=O(\log N)$. Therefore $2^U$ and every remaining
factor are polynomial in $N$, which proves the stated polynomial-time
bounds. The argument gives no such conclusion when
$R=\omega(\log N)$.
\end{proof}

\end{document}